\documentclass[11pt,a4paper]{article}
\usepackage[a4paper,margin=25mm]{geometry}
\usepackage[numbers,sort&compress]{natbib}
\usepackage[T1]{fontenc}
\usepackage{lmodern,amsmath,amssymb,amsthm,mathtools}
\usepackage{booktabs,array,longtable,tabularx,graphicx,tikz,xcolor,adjustbox}
\usepackage{enumitem,microtype,needspace,float}
\usepackage[hidelinks,linktocpage=true,bookmarksnumbered=true]{hyperref}
\numberwithin{equation}{section}
\usetikzlibrary{shapes.geometric,positioning,arrows.meta,calc,decorations.markings}
\definecolor{ink}{HTML}{183D50}
\definecolor{teal}{HTML}{007C83}
\definecolor{navy}{HTML}{173D58}
\renewcommand{\arraystretch}{1.12}
\setlist{topsep=4pt,itemsep=2pt,parsep=0pt,leftmargin=*}
\theoremstyle{definition}

\theoremstyle{remark}

\newcommand{\C}{\mathbb C}
\newcommand{\Hh}{\mathbb H}
\newcommand{\Z}{\mathbb Z}

\newcommand{\SO}{\mathrm{SO}}
\newcommand{\USp}{\mathrm{USp}}
\newcommand{\SU}{\mathrm{SU}}

\newcommand{\tr}{\operatorname{tr}}

\newcommand{\Sym}{\operatorname{Sym}}

\newcommand{\cC}{\mathcal C}
\newcommand{\proposediso}{\simeq}
\newcommand{\ancillary}[1]{{\small\nolinkurl{#1}}}

\makeatletter
\newcommand{\smoverviewparagraph}[1]{\par
  \Needspace{5\baselineskip}\@startsection
    {paragraph}{4}{\z@}{\baselineskip}{-0.5em}{\normalfont\normalsize\bfseries}*{#1}}
\makeatother

\newcommand{\appparagraph}[1]{\par
  \addvspace{.75\baselineskip}\Needspace{4\baselineskip}\noindent\textbf{#1}\quad\ignorespaces}

\hypersetup{pdftitle={Bifundamental and Trifundamental Quivers with trivial Higgs branches and nontrivial Coulomb branches},pdfsubject={Quiver gauge theories with trivial Higgs branch and nontrivial Coulomb branch},pdfauthor={Zhenghao Zhong},pdfcreator={LaTeX}}

\title{\LARGE\bfseries Bifundamental and Trifundamental Quivers\\
with trivial Higgs branches\\
and nontrivial Coulomb branches}
\author{Zhenghao Zhong\\[4pt]
  \normalsize Shanghai Institute for Mathematics and Interdisciplinary Sciences (SIMIS),\\
  \normalsize 657 Songhu Road, Shanghai 200433, China\\[2pt]
  \small\href{mailto:zhong@simis.cn}{\texttt{zhong@simis.cn}}}
\date{}

\begin{document}
\maketitle
\begin{abstract}
We study 3d $\mathcal N=4$ quiver gauge theories whose Higgs branch is trivial but the Coulomb branch is non-trivial. We look for theories that are not free theories nor are they discrete gaugings of free theories. By imposing balance conditions on the quivers, we scan through all quivers containing unitary, special unitary, special orthogonal, symplectic and exceptional gauge groups along with various types of matter fields. We also expand the search beyond traditional quiver gauge theories and found candidate quivers with trifundamental hypermultiplets. Surprisingly, we find only a few families and isolated theories that satisfy these conditions. 

\end{abstract}
\clearpage
\tableofcontents
\clearpage
\definecolor{smcink}{HTML}{000000}
\definecolor{smcteal}{HTML}{007C83}
\definecolor{smclight}{HTML}{E7F4F1}
\definecolor{smcblue}{HTML}{E6F0FA}
\definecolor{smcgold}{HTML}{FFF0D3}
\definecolor{smcrose}{HTML}{FCE7E7}
\definecolor{smcgray}{HTML}{52646D}
\definecolor{smcSOred}{HTML}{E60000}
\definecolor{smcSpblue}{HTML}{0000FF}
\definecolor{smcSUgray}{HTML}{B4BAC2}
\newif\ifsmcshowlabels
\newcommand{\smclabelled}[1]{{\smcshowlabelstrue#1}}
\tikzset{smcletter/.code 2 args={\ifsmcshowlabels
 \pgfkeysalso{label={[font=\footnotesize]#1:$#2$}}\fi}}
\tikzset{smcbase/.style={circle,draw=smcink,line width=1.05pt,minimum size=14mm,inner sep=2pt,font=\large},
 smcu/.style={smcbase,fill=white,text=smcink},
 smcsu/.style={smcbase,fill=smcSUgray,text=smcink},
 smco/.style={smcbase,draw=smcSOred,fill=smcSOred,text=white},
 smcc/.style={smcbase,draw=smcSpblue,fill=smcSpblue,text=white},
 smcfull/.style={draw=smcink,line width=1.1pt},
 smchalf/.style={smcfull},
 smcfl/.style={rectangle,draw=smcink,line width=1pt,fill=white,minimum size=9mm,inner sep=1.5pt,font=\normalsize}}
\newcommand{\smcchain}[1]{\begin{tikzpicture}[x=2.2cm,y=2.2cm]#1\end{tikzpicture}}
\newcommand{\smcfit}[1]{#1}
\newcommand{\smcQthree}{\smcchain{\node[smcu](a)at(0,0){$U_1$};\node[smcu](b)at(1,0){$U_2$};\node[smco](c)at(2,0){$\mathrm{SO}(3)$};\draw[smcfull](a)--(b)--(c);}}
\newcommand{\smcQfour}{\smcchain{\node[smcu](a)at(0,0){$U_1$};\node[smcu](b)at(1,0){$U_2$};\node[smcu](c)at(2,0){$U_3$};\node[smco](d)at(3,0){$\mathrm{SO}(4)$};\draw[smcfull](a)--(b)--(c)--(d);}}
\newcommand{\smcRtwo}{\smcchain{\node[smcu](a)at(0,0){$U_2$};\node[smco](b)at(1,0){$\mathrm{SO}(4)$};\node[smcc](c)at(2,0){$C_1$};\node[smco](d)at(3,0){$\mathrm{SO}(2)$};\draw[smcfull](a)--(b);\draw[smchalf](b)--(c)--(d);}}
\newcommand{\smcsymloop}[1]{\draw[smcfull](#1.140)
 .. controls +(-0.75cm,1.25cm) and +(0.75cm,1.25cm) ..
 node[pos=.5,above=3pt,font=\small]{$\mathrm{Sym}^2$}(#1.40);}
\newcommand{\smcSym}[1]{\begin{tikzpicture}[x=2.2cm,y=2cm]
 \foreach \i in {1,...,#1}{\node[smcu](n\i)at(\i,0){$U_{\i}$};}
 \foreach \i [evaluate=\i as \j using int(\i+1)] in {1,...,\numexpr#1-1\relax}{\draw[smcfull](n\i)--(n\j);}
 \smcsymloop{n#1}
 \end{tikzpicture}}
\newcommand{\smcF}{\begin{tikzpicture}[x=1cm,y=1cm]
\node[smcc](c)at(2.8,0){$C_3$};\node[smco](a)at(0,1.5){$\mathrm{SO}(4)$};\node[smco](b)at(0,-1.5){$\mathrm{SO}(4)$};
\node[smco](d)at(5.2,0){$\mathrm{SO}(6)$};\node[smcc](e)at(7.6,0){$C_2$};\node[smco](f)at(10,0){$\mathrm{SO}(4)$};\node[smcc](g)at(12.4,0){$C_1$};\node[smco](h)at(14.8,0){$\mathrm{SO}(2)$};
\draw[smchalf](a)--(c)--(b);\draw[smchalf](c)--(d)--(e)--(f)--(g)--(h);\end{tikzpicture}}
\newcommand{\smctensorleg}[3]{\draw[#1,line cap=round,line join=round](#2)--(#3);}
\newcommand{\smcFull}[3]{\begin{tikzpicture}[x=1cm,y=1cm]
 \node[smcu](a)at(0,2.2){$U_#1$};\node[smcu](b)at(1.385640646,0){$U_#2$};\node[smcu](c)at(-1.385640646,0){$U_#3$};
 \coordinate(h)at(0,0.8);
 \smctensorleg{smcfull}{h}{a}
 \smctensorleg{smcfull}{h}{b}
 \smctensorleg{smcfull}{h}{c}}
\newcommand{\smcFullEnd}{\end{tikzpicture}}
\newcommand{\smcOOC}{\begin{tikzpicture}[x=1cm,y=1cm]
\node[smcc](a)at(0,2.2){$C_1$};\node[smco](b)at(-1.385640646,0){$\mathrm{SO}(3)$};\node[smco](c)at(1.385640646,0){$\mathrm{SO}(4)$};
\coordinate(h)at(0,0.8);
\smctensorleg{smchalf}{h}{a}
\smctensorleg{smchalf}{h}{b}
\smctensorleg{smchalf}{h}{c}
\end{tikzpicture}}
\newcommand{\smcSpinOOC}{\begin{tikzpicture}[x=1.8cm,y=1.8cm]
\node[smcc](a)at(-1,1){$C_1$};\node[smcc](b)at(1,1){$C_1$};\node[smcc](c)at(-1,-1){$C_1$};\node[smco](d)at(1,-1){$\mathrm{SO}(3)$};
\coordinate(h)at(0,0);
\smctensorleg{smchalf}{h}{a}
\smctensorleg{smchalf}{h}{b}
\smctensorleg{smchalf}{h}{c}
\smctensorleg{smchalf}{h}{d}
\end{tikzpicture}}
\newcommand{\smcPR}{\begin{tikzpicture}[x=1cm,y=1cm]
\node[smcc](c)at(2.8,0){$C_R$};\node[smco](a)at(0,1.5){$\mathrm{SO}(R+1)$};\node[smco](b)at(0,-1.5){$\mathrm{SO}(R+1)$};\node[smco](d)at(5.2,0){$\mathrm{SO}(2R)$};\node[smcc](e)at(7.6,0){$C_{R-1}$};\node(f)at(9.8,0){$\cdots$};\node[smcc](g)at(12.2,0){$C_1$};\node[smco](h)at(14.6,0){$\mathrm{SO}(2)$};
\draw[smchalf](a)--(c)--(b);\draw[smchalf](c)--(d)--(e)--(f)--(g)--(h);\end{tikzpicture}}
\newcommand{\smcQN}{\begin{tikzpicture}[x=2.2cm]
\node[smcu](a)at(0,0){$U_1$};\node[smcu](b)at(1,0){$U_2$};\node(c)at(2,0){$\cdots$};\node[smcu](d)at(3,0){$U_{N-1}$};\node[smco](e)at(4,0){$\mathrm{SO}(N)$};\draw[smcfull](a)--(b)--(c)--(d)--(e);\end{tikzpicture}}
\newcommand{\smcRN}{\begin{tikzpicture}[x=2.2cm]
\node[smcu](a)at(0,0){$U_n$};\node[smco](b)at(1,0){$\mathrm{SO}(2n)$};\node[smcc](c)at(2,0){$C_{n-1}$};\node(d)at(3,0){$\cdots$};\node[smcc](e)at(4,0){$C_1$};\node[smco](f)at(5,0){$\mathrm{SO}(2)$};\draw[smcfull](a)--(b);\draw[smchalf](b)--(c)--(d)--(e)--(f);\end{tikzpicture}}
\newcommand{\smcSN}{\begin{tikzpicture}[x=2.2cm]
\node[smcu](a)at(0,0){$U_1$};\node[smcu](b)at(1,0){$U_2$};\node(c)at(2,0){$\cdots$};\node[smcu](d)at(3,0){$U_n$};\draw[smcfull](a)--(b)--(c)--(d);\smcsymloop{d}\end{tikzpicture}}
\newcommand{\smcSUtwoFork}{\begin{tikzpicture}[x=2.2cm,y=1cm]
\node[smcu](u1)at(0,0){$U_1$};\node[smcu](u2)at(1,0){$U_2$};\node[smcu](u3)at(2,0){$U_3$};
\node[smcsu](s1)at(3,1){$SU(2)$};\node[smcsu](s2)at(3,-1){$SU(2)$};
\draw[smcfull](u1)--(u2)--(u3)--(s1);\draw[smcfull](u3)--(s2);\end{tikzpicture}}
\newcommand{\smcMixedE}{\smcchain{\node[smcu](a)at(0,0){$U_2$};\node[smcu](b)at(1,0){$U_4$};\node[smco](c)at(2,0){$\mathrm{SO}(6)$};\node[smcc](d)at(3,0){$C_1$};\draw[smcfull](a)--(b)--(c);\draw[smchalf](c)--(d);}}
\newcommand{\smcEse}{\begin{tikzpicture}[x=1cm,y=1cm]
\node[smcc](b)at(0,0){$C_1$};\node[smco](a)at(2.8,0){$\mathrm{SO}(6)$};\node[smcc](c)at(5.6,0){$C_4$};\node[smco](u)at(5.6,2.4){$\mathrm{SO}(5)$};\node[smco](d)at(8.4,0){$\mathrm{SO}(7)$};\node[smcc](e)at(11.2,0){$C_2$};\node[smco](f)at(14,0){$\mathrm{SO}(3)$};
\draw[smchalf](b)--(a)--(c)--(d)--(e)--(f);\draw[smchalf](c)--(u);\end{tikzpicture}}
\newcommand{\smcEei}{\begin{tikzpicture}[x=1cm,y=1cm]
\node[smcc](b)at(0,0){$C_2$};\node[smco](a)at(2.4,0){$\mathrm{SO}(10)$};\node[smcc](c)at(4.8,0){$C_7$};\node[smco](u)at(4.8,2.4){$\mathrm{SO}(8)$};\node[smco](d)at(7.2,0){$\mathrm{SO}(12)$};\node[smcc](e)at(9.6,0){$C_4$};\node[smco](f)at(12,0){$\mathrm{SO}(6)$};\node[smcc](g)at(14.4,0){$C_1$};
\draw[smchalf](b)--(a)--(c)--(d)--(e)--(f)--(g);\draw[smchalf](c)--(u);\end{tikzpicture}}

\newcommand{\smcH}{\mathbb H}
\newcommand{\smcC}{\mathcal C}
\newcommand{\smcZ}{\mathbb Z}
\newcommand{\smcpage}[1]{\clearpage\subsection*{#1}}
\newcommand{\smctitle}[2]{\par\addvspace{8pt}\noindent{\large\bfseries #1}\hfill{\small #2}\par\vspace{3pt}}
\newsavebox{\smcdiagramBox}
\NewDocumentCommand{\smcdiagram}{O{3.0cm} m O{}}{\sbox
  {\smcdiagramBox}{\begin{adjustbox}{max width=\dimexpr\linewidth-1.8cm\relax,max totalheight=#1}#2\end{adjustbox}}\par
  \Needspace{\dimexpr\ht\smcdiagramBox+\dp\smcdiagramBox+5\baselineskip\relax}\begin{equation}\if
    \relax\detokenize{#3}\relax\label{eq:quiver:\theequation}\else
    \label{#3}\fi
\vcenter{\hbox{\usebox{\smcdiagramBox}}}
\end{equation}\nopagebreak[4]}
\newcommand{\smcdim}[2]{$n_h=n_v=#1$, $d=#2$}
\newcommand{\smcseries}[2]{\begin{equation}\label{#2}\begin{aligned}#1\end{aligned}\end{equation}}

\newcommand{\smcK}{\begin{tikzpicture}[x=1cm,y=1cm,smcbase/.append style={minimum size=12mm,font=\normalsize},every label/.append style={text=smcink}]
\node[smcc,smcletter={above}{A}](A)at(3.4,2.2){$C_1$};
\node[smcc,smcletter={above}{B}](B)at(1.8,0){$C_2$};
\node[smcc,smcletter={above}{C}](C)at(5,0){$C_2$};
\node[smco,smcletter={above}{X}](X)at(0,0){$\mathrm{SO}(2)$};
\node[smco,smcletter={above}{D}](D)at(6.8,0){$\mathrm{SO}(4)$};
\node[smcc,smcletter={above}{E}](E)at(8.6,0){$C_1$};
\node[smco,smcletter={above}{Y}](Y)at(10.4,0){$\mathrm{SO}(2)$};
\coordinate(j0)at(3.4,0.923760431);
\smctensorleg{smchalf}{j0}{A}
\smctensorleg{smchalf}{j0}{B}
\smctensorleg{smchalf}{j0}{C}
\draw[smchalf](B)--(X);
\draw[smchalf](C)--(D);
\draw[smchalf](D)--(E);
\draw[smchalf](E)--(Y);
\end{tikzpicture}}

\newcommand{\smcQtwelve}{\begin{tikzpicture}[x=1cm,y=1cm,smcbase/.append style={minimum size=12mm,font=\normalsize},every label/.append style={text=smcink}]
\node[smcc,smcletter={above}{C}](C)at(5.2,0){$C_2$};
\coordinate(j0)at($(C.west)+({-1.13/tan(40)},1.13)$);
\coordinate(j1)at($(C.west)+({-1.13/tan(40)},-1.13)$);
\node[smcc,smcletter={above}{A}](A)at($(j0)+(80:1.25cm)$){$C_1$};
\node[smcc,smcletter={above}{B}](B)at($(j0)+(200:1.25cm)$){$C_1$};
\node[smco,smcletter={above}{X}](X)at($(B)+(-1.75,0)$){$\mathrm{SO}(2)$};
\node[smcc,smcletter={below}{A_2}](A2)at($(j1)+(280:1.25cm)$){$C_1$};
\node[smcc,smcletter={below}{B_2}](B2)at($(j1)+(160:1.25cm)$){$C_1$};
\node[smco,smcletter={below}{X_2}](X2)at($(B2)+(-1.75,0)$){$\mathrm{SO}(2)$};
\node[smco,smcletter={above}{D}](D)at(7.4,0){$\mathrm{SO}(4)$};
\node[smcc,smcletter={above}{E}](E)at(9.6,0){$C_1$};
\node[smco,smcletter={above}{Y}](Y)at(11.8,0){$\mathrm{SO}(2)$};
\smctensorleg{smchalf}{j0}{A}
\smctensorleg{smchalf}{j0}{B}
\smctensorleg{smchalf}{j0}{C.west}
\smctensorleg{smchalf}{j1}{A2}
\smctensorleg{smchalf}{j1}{B2}
\smctensorleg{smchalf}{j1}{C.west}
\draw[smchalf](B)--(X);
\draw[smchalf](B2)--(X2);
\draw[smchalf](C)--(D);
\draw[smchalf](D)--(E);
\draw[smchalf](E)--(Y);
\end{tikzpicture}}

\newcommand{\smcTtwelve}{\begin{tikzpicture}[x=1cm,y=1cm,smcbase/.append style={minimum size=12mm,font=\normalsize},every label/.append style={text=smcink}]
\node[smcc,smcletter={above}{A}](A)at(6.6,2.2){$C_1$};
\node[smcc,smcletter={above}{B}](B)at(5,0){$C_2$};
\node[smcc,smcletter={above}{C}](C)at(8.2,0){$C_2$};
\node[smcc,smcletter={above}{D}](D)at(1.8,0){$C_1$};
\node[smcc,smcletter={above}{E}](E)at(3.4,2.2){$C_1$};
\node[smcc,smcletter={above}{F}](F)at(11.4,0){$C_1$};
\node[smcc,smcletter={above}{G}](G)at(9.8,2.2){$C_1$};
\node[smco,smcletter={above}{X}](X)at(0,0){$\mathrm{SO}(2)$};
\node[smco,smcletter={above}{Y}](Y)at(13.2,0){$\mathrm{SO}(2)$};
\node[smco,smcletter={above}{Z}](Z)at(11.8,2.2){$\mathrm{SO}(2)$};
\coordinate(j0)at(6.6,0.923760431);
\smctensorleg{smchalf}{j0}{A}
\smctensorleg{smchalf}{j0}{B}
\smctensorleg{smchalf}{j0}{C}
\coordinate(j1)at(3.4,0.923760431);
\smctensorleg{smchalf}{j1}{B}
\smctensorleg{smchalf}{j1}{D}
\smctensorleg{smchalf}{j1}{E}
\coordinate(j2)at(9.8,0.923760431);
\smctensorleg{smchalf}{j2}{C}
\smctensorleg{smchalf}{j2}{F}
\smctensorleg{smchalf}{j2}{G}
\draw[smchalf](D)--(X);
\draw[smchalf](F)--(Y);
\draw[smchalf](G)--(Z);
\end{tikzpicture}}

\newcommand{\smcTsixteen}{\begin{tikzpicture}[x=1cm,y=1cm,smcbase/.append style={minimum size=12mm,font=\normalsize},every label/.append style={text=smcink}]
\node[smcc,smcletter={above}{D_R}](DR)at(4.9,0){$C_2$};
\node[smcc,smcletter={above}{D_P}](DP)at(3.275,2.2){$C_1$};
\node[smcc,smcletter={above}{D_Q}](DQ)at(1.65,0){$C_1$};
\node[smco,smcletter={above}{D_U}](DU)at(0,0){$\mathrm{SO}(2)$};
\node[smco,smcletter={above}{X}](X)at(6.55,0){$\mathrm{SO}(6)$};
\node[smcc,smcletter={above}{H}](H)at(8.2,0){$C_3$};
\node[smcc,smcletter={above}{A}](A)at(9.85,2.2){$C_1$};
\node[smcc,smcletter={above}{B}](B)at(11.5,0){$C_1$};
\node[smco,smcletter={above}{U}](U)at(13.15,0){$\mathrm{SO}(2)$};
\node[smco,smcletter={above}{Y}](Y)at(7,2){$\mathrm{SO}(4)$};
\coordinate(j0)at(3.275,0.938194187);
\smctensorleg{smchalf}{j0}{DR}
\smctensorleg{smchalf}{j0}{DP}
\smctensorleg{smchalf}{j0}{DQ}
\coordinate(j1)at(9.85,0.952627944);
\smctensorleg{smchalf}{j1}{H}
\smctensorleg{smchalf}{j1}{A}
\smctensorleg{smchalf}{j1}{B}
\draw[smchalf](DQ)--(DU);
\draw[smchalf](DR)--(X);
\draw[smchalf](X)--(H);
\draw[smchalf](H)--(Y);
\draw[smchalf](B)--(U);
\end{tikzpicture}}

\section{Introduction}\label{sm:intro}

Moduli spaces are central to the study of supersymmetric theories with
eight supercharges. Organizing superconformal field theories
(SCFTs) by the dimension of the Coulomb branch gives a natural notion of
rank and a useful starting point for classification~\cite{ArgyresMartoneReview}.
The limiting case of rank zero raises a basic question: can a theory with
no Coulomb branch moduli be interacting, rather than free or a discrete
quotient of a free theory? So far, the lack of rank-zero 4d $\mathcal{N}=2$ SCFT in the literature propagates this myth that they do not exist. This prompts the search in different spacetime dimensions in hope that more readily available tools in other dimensions would allow one to find a rank-zero theory and compactify or uplift it to 4d. For example, in five dimensions, M-theory on terminal Calabi--Yau threefold singularities
engineers candidate 5d $\mathcal{N}=1$ theories of rank zero~\cite{ClossetSchaferNamekiWang}.

 Three dimensions allow a richer set of possibilities with a substantial body
of work developed for interacting 3d $\mathcal N=4$ SCFTs of rank zero with both Higgs and Coulomb branches trivial~\cite{GangYamazaki,GangRankZero,ChoiGangKimClassR,GangKimHaagerup,GangKimStubbs,GangKimLeeHaagerup,FerrariGarnerKimBoundary,DedushenkoSCFTVOA,BaekGangMinimalModels,GangKangKimNonhyperbolic,CreutzigGarnerKimMirror,ArabiDedushenkoGangLitvinov,GaiottoKimBPS,GangKimParkStubbsNahm,GoJiaKimKimBPS,KimKimBPSVOAs,ClossetKeyesKim3d3d,YoshidaRankZeroMirror,KimPuncturedLens,OkazakiSmithRankZero}. However, such theories seem to uplift to free theories or discrete gaugings of free theories in 4d. Therefore, our aim is to find theories with a trivial Coulomb branch and non-trivial Higgs branch which is much rarer in the literature. An interactive Higgs branch (thats not a discrete gauging of free hypers) makes it much less likely to descend from a free theory in 4d.

Tackling a rank zero theory inadvertedly means looking at non-Lagrangian/non-quiver theories (in the UV description). Thus, the absence of a starting point make such a search nigh impossible. Luckily, in 3d, we can use mirror symmetry to circumvent this difficulty. We study quivers with a point Higgs branch and a nontrivial Coulomb branch.
3d mirror symmetry exchanges the Higgs and Coulomb
branches~\cite{IntriligatorSeibergMirror}. The mirror of such a quiver has a trivial Coulomb branch and a nontrivial
Higgs branch. This lets us use a
Lagrangian description on one side to study a theory that need not have
a conventional quiver description on the other. In
orthosymplectic examples, such mirrors can be constructed by gauging
topological symmetries of Lagrangian theories. The hope is to use this as a starting point for 4d uplifts in the future to explore rank-zero theories. This paper serves as a first step: to find all such quivers with a trivial Higgs branch but non-trivial Coulomb. The scan done in this paper is very thorough and includes alomst all the different kinds of gauge groups and matter fields that exist in the literature of 3d $\mathcal{N}=4$ theories, including those that are almost never used such as trifundamentals and exceptional gauge groups.

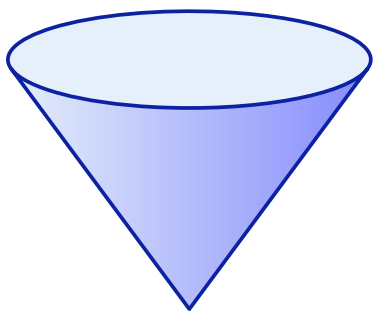
\begin{equation*}
\begin{gathered}
  \vcenter{\hbox{\begin{tikzpicture}[line width=.7pt,line join=round,line cap=round]
      \coordinate (rim) at ({1.2*cos(11)},{1.65-.32*sin(11)});
      \fill[smcblue] (0,1.65) ellipse [x radius=1.2cm,y radius=.32cm];
      \shade[left color=smcblue,right color=smcblue!58!blue,draw=navy!55!blue]
        (0,0) -- (rim)
        arc[start angle=-11,end angle=-169,x radius=1.2cm,y radius=.32cm]
        -- cycle;
      \draw[navy!55!blue] (rim)
        arc[start angle=-11,end angle=191,x radius=1.2cm,y radius=.32cm];
    \end{tikzpicture}}}\\[.5em]
  \text{\small For all quivers in this paper, the \text{full} moduli space is just the Coulomb branch which is a hyperK\"ahler cone.}
\end{gathered}
\end{equation*}

Readers familiar with supersymmetric theories may immediately point out that it is very easy to come up with 3d $\mathcal{N}=4$ theories with a trivial Higgs branch. However, such constructions are almost entirely those with incomplete Higgsings. The issues with such theories is that the quivers are \emph{bad} with a  Coulomb branch impossibly hard to study with tools known in the literature. It requires a herculean effort even to understand the Coulomb branch of the simplest of such theories \cite{AsselCremonesi}. Furthermore, since the main motivation for our search is to use 3d mirror to identify rank-zero 3d theories and uplift to 4d, having a bad theory makes it difficult to even \emph{define} 3d mirror duality \cite{2021SUquiver}. Therefore, in order to realistically study the Coulomb branch and find a mirror dual, we set a second condition that the Coulomb branch Hilbert series must be convergent, which is akin to the quiver being \emph{good} in the sense of \cite{GW}. This allows us to use powerful tools such as the monopole formula \cite{CHZ} to study even large quivers efficiently, extracting their algebraic variety. The first family of quivers that satisfy these conditions  appears in the work of
Gaiotto and Witten, who gauge an $SO(n)$ subgroup of the flavor symmetry
of $T[SU(n)]$~\cite{GW}. More recently, balanced orthosymplectic
families with product Coulomb branches were studied in~\cite{SZ,Zhong}. To the knowledge of the author, these are the only three papers that contain such theories.

  An interesting outcome of this paper is an in-depth study of a long neglected family of quivers: those with trifundamental hypers. We look at such theories for unitary quivers as well as orthosymplectic quivers.  

Building on these examples, we use the balance of gauge nodes as an organizing principle, along with
exact tests on the Higgs ring and magnetic charges of the monopole operators. We begin with unitary quivers, then include quivers with orthogonal
and symplectic gauge nodes. We next consider trifundamentals and
higher fundamentals of unitary and other gauge groups.   We conclude with tests for exceptional
gauge groups. The appendices provide worked Hilbert series calculations,
explicit Higgs ring checks and classification arguments.

\subsection{Scope}
 For classical gauge groups we consider
fundamental and bifundamental matter, the specified local tensors of
rank two, and trifundamentals and higher fundamental matter fields. The matter must
satisfy gauge anomaly cancellation. We also
treat exceptional gauge groups. We exclude nonzero Chern--Simons levels and we do not look at all possible discrete gaugings of the candidates (such as O/Spin/Pin variants of an orthosymplectic quiver. Naturally these does not change the dimension of the Higgs branch, so finding one of the global forms is sufficient).

\Needspace{10\baselineskip}
\subsection{Reading the quivers and the results}

Circles denote gauge groups and squares denote flavors. We write
$U_r=U(r)$ and $C_r=USp(2r)$. The color convention is
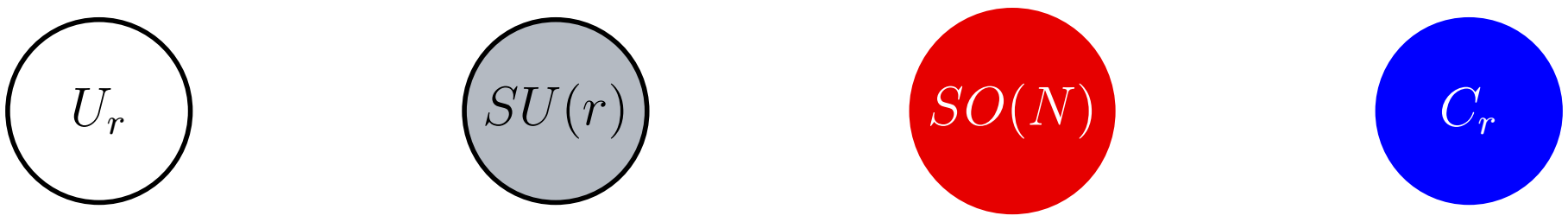
\begin{center}\begin{tikzpicture}[x=3.5cm]
\node[smcu](u)at(0,0){$U_r$};
\node[smcsu](s)at(1,0){$SU(r)$};
\node[smco](o)at(2,0){$SO(N)$};
\node[smcc](c)at(3,0){$C_r$};
\end{tikzpicture}\end{center}
White, grey,  red and blue denote unitary, special unitary,
special orthogonal and symplectic groups, respectively. All bonds are solid.
The conventions for full and half hypermultiplets are given
\hyperref[sm:matter-conventions]{below}. Three or four straight legs meeting at an
unmarked junction represent a single trifundamental or higher fundamental
hypermultiplet. 

$G$ denotes the displayed product group. The faithful gauge group is
$G_f=G/\ker\rho$, where $\rho$ is the action on the hypermultiplet
representation. The dimension count uses
$\dim G_f=\dim G-\dim(\ker\rho)$, subtracting the dimension of the
continuous kernel. The main text
reports Coulomb computations only for the faithful form, with Hilbert
series $H_f$ and Coulomb branch $\mathcal C_f$. When $G$ already acts
faithfully, $G_f=G$. Appendix~\ref{app:product-series} collects the Hilbert
series for the unquotiented $G$, with a reference to each numbered quiver.
Magnetic sectors are combined before any free factor is extracted.

We compute the Coulomb Hilbert series with the monopole
formula~\cite[Sec.~2]{CHZ}, using the grading $t^{2\Delta}$.
Operators of dimension
$\tfrac12$ form free twisted hypermultiplets~\cite{GW}, each with series
$(1-t)^{-2}$. If $H_f=1+2ft+\cdots$, removing the $f$ free twisted
hypermultiplets gives $H_{\rm int}=(1-t)^{2f}H_f$. The letter $d$ denotes
quaternionic Coulomb dimension, and $H_V$ denotes the Hilbert series of the moduli space. 

For ordinary quivers, we successively apply Seiberg dualities that reduce the rank until no ugly
unitary node remains, recording each free twisted hyper factor. We call the result the \emph{remaining quiver}.
The basic step is the standard duality for an ugly node
\cite{GW,AsselCremonesi}:
\begin{equation}\label{eq:auto:main-intro:2}
\underbrace{U(r)}_{N_f=2r-1}
 \quad\overset{\mathrm{Seiberg}}{\longleftrightarrow}\quad
 \underbrace{U(r-1)}_{N_f=2r-1}
 \times\text{ one free twisted hyper}.
\end{equation}

We write $a_2$, $b_3$ and $f_4$ for the minimal nilpotent orbit closures
of $\mathfrak{sl}_3$, $\mathfrak{so}_7$ and $\mathfrak f_4$, respectively.
Their quaternionic dimensions are $2$, $4$ and $8$.

Let $X_N$ and $Z_r$ denote the maximal square-zero nilpotent orbit closures
in $\mathfrak{sl}_N$ and $\mathfrak{so}_{2r+1}$, respectively.
For even indices, let $Y_{2k}\to X_{2k}$ and $W_{2k}\to Z_{2k}$ be the
connected normal double covers that are unramified over the dense orbits.
For small values of $N$ and $r$, we have
\begin{equation}\label{eq:auto:main-intro:3}
\begin{alignedat}{4}
 X_2 &\simeq \Hh/\Z_2, &\qquad Y_2 &\simeq \Hh, &\qquad
 Z_2 &\simeq \Hh^2/\Z_2, &\qquad W_2 &\simeq \Hh^2,\\
 X_3 &\simeq a_2, & Y_4 &\simeq b_3, & Z_3 &\simeq b_3, &
 W_4 &\simeq f_4.
\end{alignedat}
\end{equation}
Appendix~\ref{sm:geometry} gives the orbit partitions and records which
Hilbert series comparisons with the quiver Coulomb branches hold to all
orders.

\smoverviewparagraph{Hypermultiplet conventions.}\label{sm:matter-conventions}
All quiver bonds are solid lines. In the displayed quivers, an ordinary edge
with a $U(n)$ or $SU(n)$ endpoint is a full bifundamental, while an
$\SO(N)$--$\USp(2r)$ edge is a half bifundamental. The $\Sym^2$ loop
and trifundamentals with only unitary nodes are full hypers. The
$\USp\times\USp\times\USp$ and $\USp\times\SO\times\SO$ junctions,
and the junction of four factors $\USp(2)^3\times\SO(3)$ are half hypers
in the tensor product of defining representations. Each junction
represents one trifundamental or higher fundamental hypermultiplet.

\clearpage
\section{Unitary quivers}\label{sm:main:unitary}
\subsection*{Fully balanced quivers vs trivial Higgs branch }\label{sm:overview:unitary}

Let $n_i$ be the rank of node $U(n_i)$.
The hypermultiplet count $n_h$ includes representation dimensions,
and $n_v=\dim G$ counts one vector multiplet per gauge generator.
For an unframed quiver, $F_i=\sum_{j\sim i}n_j$ is the effective
number of fundamental flavours at node $i$, and $e_i=F_i-2n_i$ is its
excess. With bifundamental edges $E$,
\begin{equation}
n_h-n_v
=\sum_{\{i,j\}\in E}n_i n_j-\sum_i n_i^2
=\frac12\sum_i n_i e_i.
\label{sm:unitary:balance-count}
\end{equation}
With all nodes good ($e_i\ge0$), any overbalanced node gives
$n_h-n_v>0$ and excludes a point Higgs branch. Fully balanced quiver gives zero.

However, a connected, unframed unitary quiver with bifundamentals has a diagonal central $U(1)$
acting trivially on every bifundamental. Removing it raises the dimension
count by one, $n_h-\dim G_f=(n_h-n_v)+1$,
so even full balance cannot give a trivial Higgs branch.
Furthermore, with all nodes good, any flavour node makes the dimension
count positive and excludes a point Higgs branch. Thus a connected good
unitary quiver with only bifundamentals has a nontrivial Higgs branch.

\smoverviewparagraph{Allowing matter loops.}
Adjoint, antisymmetric and symmetric hypers are drawn as loops attached
to a single gauge node. Allowing this matter can change the conclusion
above. Write $zI_n$ for a central matrix in $U(n)$,
where $|z|=1$ and $I_n$ is the identity matrix.
The adjoint is neutral under the diagonal $U(1)$ and leaves nonzero
Higgs invariants, thus excluding a point Higgs branch.
A symmetric transforms as $S\mapsto z^2S$ and
$\widetilde S\mapsto z^{-2}\widetilde S$.
Only $z^2=1$ acts trivially, so no continuous $U(1)$ is removed.
The symmetric contributes $n(n+1)/2$ to $n_h$, modifying endpoint
balance to $F+(n+1)=2n$ and restoring $n_h-n_v=0$.
Balance and monopole positivity select the $S_n$ family:
$U(1)-\cdots-U(n)$ with a symmetric at $U(n)$. Without removing an overall $U(1)$, the monopole formula is still
convergent.

An antisymmetric also charges the diagonal $U(1)$, so it must be
tested separately. For each nonbad possibility, the faithful form has
enough dimension-$\tfrac12$ monopoles to account for its entire Coulomb
branch as free twisted hypermultiplets. The exhaustive classification
in Appendix~\ref{app:classification:unitary}, including the unbounded family, shows
that every nonbad antisymmetric candidate with a point Higgs branch
is free or a finite discrete quotient of free hypermultiplets.
These cases are therefore excluded by our criteria.

\label{sm:overview:unitary:end}

\clearpage
\subsection{The symmetric family $S_n$}

The symmetric family $S_n$, $n\ge2$, is the only  interacting
unitary family in our ordinary matter class. Its matter kernel is
$\mathbb Z_2^{\mathrm{diag}}$ and the Higgs branch is a point/trivial.
Following~\cite{Lattices}, we always use the faithful group
\begin{equation}\label{eq:faithful:Sn}
 G_f=\left(\prod_{j=1}^nU(j)\right)/\mathbb Z_2^{\mathrm{diag}}.
\end{equation}
Its magnetic lattice consists of the integral product sector and the
sector in which all charges are half integers.
All results in the main text use the faithful form of the gauge theory. The Hilbert series for the
unquotiented product $G$ are collected in Appendix~\ref{app:product-series}.
Appendix~\ref{sm:geom:audit} summarizes the exact Hilbert series
comparisons for $S_2$, $S_3$ and $S_4$.

The smallest interacting example is $S_2$, with a full symmetric hyper at
the last node:
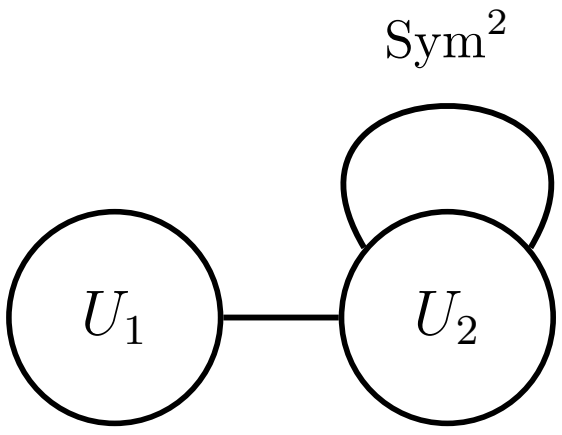
\phantomsection\label{sm:cat:S2}
\smcdiagram[3.1cm]{\smcSym{2}}[eq:quiver:S2]
There is no continuous kernel to remove. The Coulomb branch has
quaternionic dimension three, with one free twisted hyper. We find
\begin{equation}\label{eq:series:S2}
\begin{aligned}
 \mathcal C_f&\proposediso\mathbb H\times a_2,\\
 H_f&=\frac{H_{a_2}}{(1-t)^2}
 =1+2t+11t^2+20t^3+56t^4+92t^5+192t^6+O(t^7),\\
 H_{\rm int}&=(1-t)^2H_f=H_{a_2}=1+8t^2+27t^4+64t^6+O(t^7).
\end{aligned}
\end{equation}
Here $a_2=\overline{\mathcal O}_{(2,1)}\subset\mathfrak{sl}_3$ is the
minimal nilpotent orbit closure. The Hilbert series identity holds to all
orders.

Adding the next unitary node gives $S_3$:
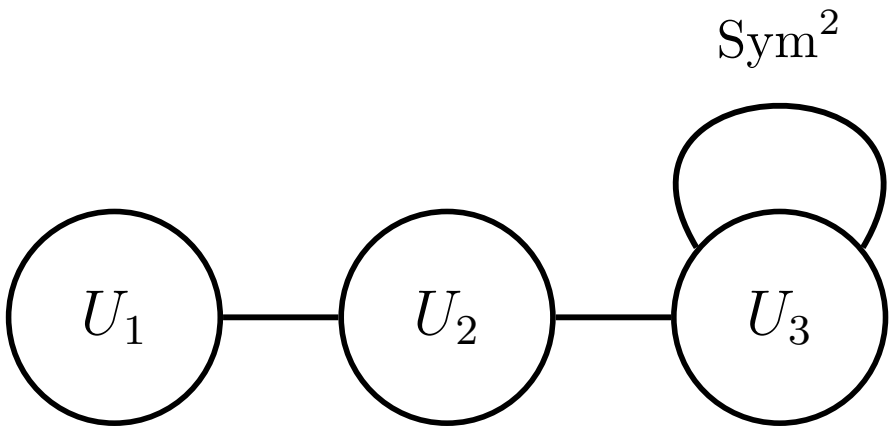
\phantomsection\label{sm:cat:S3}
\smcdiagram[3.1cm]{\smcSym{3}}[eq:quiver:S3]
In quaternionic dimension six there is no free factor. The proposed algebraic
variety and exact Hilbert series identity are
\begin{equation}\label{eq:series:S3}
\begin{aligned}
 \mathcal C_f&\proposediso a_2\times b_3,\\
 H_f&=H_{a_2}H_{b_3}=1+29t^2+363t^4+2800t^6+O(t^7).
\end{aligned}
\end{equation}
Here $b_3=\overline{\mathcal O}_{\min}(\mathfrak{so}_7)=Y_4$ is the
minimal $\mathfrak{so}_7$ orbit closure. Equivalently, $Y_4$ is the
normal affine closure of the connected double cover of the dense
$\mathcal O_{(2,2)}\subset\mathfrak{sl}_4$ orbit.

\Needspace{6cm}
\subsection{The product and cover pattern}

The next example is $S_4$:
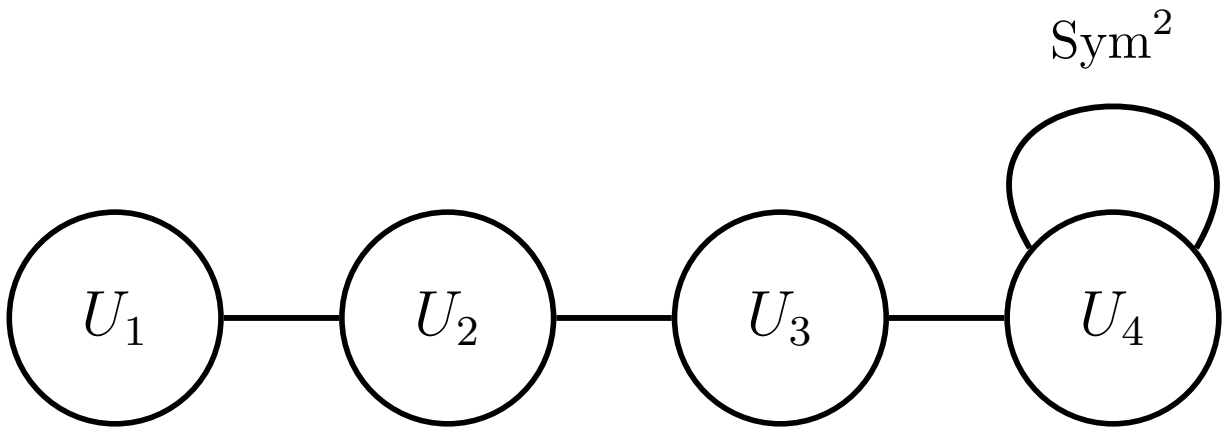
\phantomsection\label{sm:cat:S4}
\smcdiagram[3.1cm]{\smcSym{4}}[eq:quiver:S4]
The faithful theory has quaternionic dimension ten and no free factor.
Its exact series is
\begin{equation}\label{eq:series:S4}
\begin{aligned}
 \mathcal C_f&\proposediso b_3\times X_5,\\
 H_f&=H_{b_3}H_{X_5}=1+45t^2+947t^4+12656t^6+O(t^7).
\end{aligned}
\end{equation}
Explicitly, $X_5=\overline{\mathcal O}_{(2,2,1)}\subset\mathfrak{sl}_5$
is the maximal square-zero nilpotent orbit closure, and
$b_3=\overline{\mathcal O}_{\min}(\mathfrak{so}_7)$.

For $S_5$:
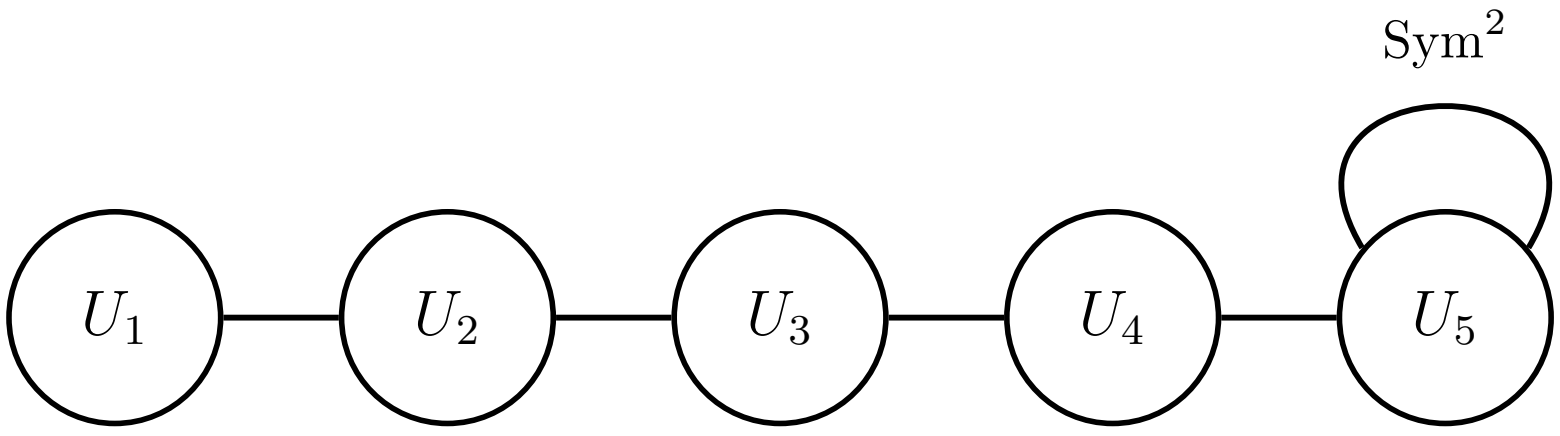
\phantomsection\label{sm:cat:S5}
\smcdiagram[3.1cm]{\smcSym{5}}[eq:quiver:S5]
The Coulomb branch has quaternionic dimension fifteen and no free factor.
We find
\begin{equation}\label{eq:series:S5}
\begin{aligned}
 \mathcal C_f&\proposediso X_5\times Y_6,\\
 H_f&=1+59t^2+20t^3+1709t^4+1020t^5+32450t^6+O(t^7).
\end{aligned}
\end{equation}
Here $X_5=\overline{\mathcal O}_{(2,2,1)}\subset\mathfrak{sl}_5$ and
$Y_6$ is the normal affine closure of the connected double cover of the
dense $\mathcal O_{(2,2,2)}\subset\mathfrak{sl}_6$ orbit.

\Needspace{7cm}
\subsection{The higher family}

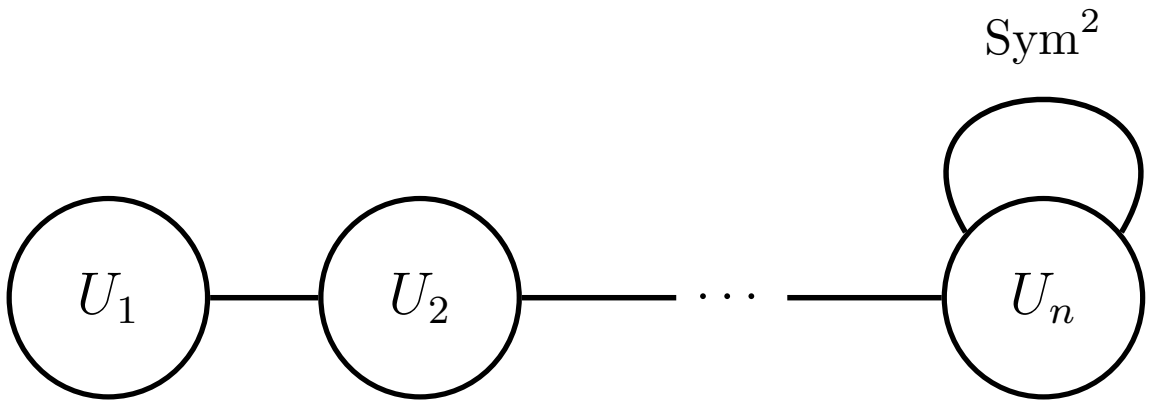
\smcdiagram[2.7cm]{\smcSN}[eq:quiver:Sn]
For $n\ge6$ the faithful theory has quaternionic Coulomb dimension
$n(n+1)/2$ and no free factor. Write $e,o$ for the even and odd members
of $\{n,n+1\}$. The proposed algebraic variety for the family is
\begin{equation}\label{eq:geometry:Sn}
 \mathcal C_f\proposediso Y_e\times X_o.
\end{equation}
Here $X_N=\overline{\mathcal O}_{(2^{\lfloor N/2\rfloor},1^{N\bmod2})}
\subset\mathfrak{sl}_N$ is the maximal square-zero nilpotent orbit
closure. For even $N=2k$, $Y_{2k}$ is the normal affine closure of the
connected double cover of its dense $\mathcal O_{(2^k)}$ orbit.
The Hilbert series of $X_o$ follows from the character expansion
in~\cite[Table~6]{HananyKalveksClassical}. For $Y_e$, taking graded
dimensions in the type $A$ cover formula
of~\cite[Thm.~7.1]{GrahamLarsonMalaney} gives the Hilbert series.

For the higher members through $S_8$, the Coulomb Hilbert series
were computed through $t^{20}$. Appendix~\ref{app:checks:S2} gives the
Higgs ring argument for all $n$ to show they are trivial. Appendix~\ref{app:classification:unitary}
establishes monopole positivity for the whole family on the 
magnetic lattice.

\subsection{Why special unitary nodes add no new family}
\label{sm:main:su}

We start from arbitrary connected $U/SU$ quivers in this matter class,
requiring $H_H=1$ (Higgs branch Hilbert series equal 1) and $\Delta(m)>0$ at every nonzero charge, without
assuming $F_i\ge2n_i$ for every node.
In particular, $SU(N)$ nodes with $F=2N-1$ effective flavours and no tensor matter,
including gauged neighbours, are included. A charge supported at that
node has $\Delta(1,0,\ldots,-1)=F-2N+2=1$.
At the same $F$, a $U(N)$ node has a monopole of dimension $\tfrac12$
and is ugly~\cite{GW}, which our nonbad classification allows.
Here $N\ge3$, with $SU(2)=USp(2)$ treated in the orthosymplectic analysis.

The Higgs ring obstruction is independent of balance. Each full hyper
$(Q_a,P_a)$ supplies a meson $M_a=P_aQ_a$, and only unitary trace moments
give scalar linear relations. With $u$ unitary and $s$ special unitary
nodes, connectedness gives at least $u+s-1$ independent mesons before
imposing at most $u$ relations. Thus $s\ge2$ leaves a Higgs invariant.
Extra edges, flavours or tensors add mesons without adding trace relations.
This includes full adjoint, symmetric and antisymmetric matter loops
on $SU$ nodes, as well as cycles of bifundamental edges in the quiver.
Consequently $H_H=1$ leaves only an unframed tree with one $SU(N)$ node and no tensor matter.

For the fully balanced possibility, each $U(n_i)$ node has $F_i=2n_i$,
and the single $SU(N)$ node must also be balanced, with $F=2N-1$.
Up to discrete gauging, this theory is equivalent to the purely unitary quiver obtained by replacing $SU(N)$ with $U(N)$ and removing the
overall diagonal $U(1)$. The matter content is unchanged, so the new
$U(N)$ node still sees $2N-1$ flavours and is therefore ugly.

When monopole dimensions are positive for the full quiver, we can iterate
the ordinary duality $U(n)\to U(n-1)$ at an ugly node, extracting a free twisted hyper
at each step. Either only free twisted hypers remain, or they accompany
a nonempty interacting unitary remnant. A balanced remnant has
$n_h-\dim G_f=1$ after removing its diagonal $U(1)$,
and an overbalanced remnant has a larger value. Its Higgs branch is
therefore of positive dimension. Restoring the original finite global
form leaves either a finite gauging of free twisted hypers or that
nontrivial Higgs branch, since the Higgs quotient is unchanged.
Both outcomes are excluded by our criteria.

\Needspace{5cm}
\paragraph{A fully balanced quiver with a nontrivial Higgs branch.}
Consider the following \emph{fully balanced} quiver with full bifundamentals:
\label{sm:example:su2-fork}
\smcdiagram[3.6cm]{\smcSUtwoFork}[eq:quiver:su2-fork]
The three unitary nodes see $F=2,4,6$, respectively. Each $SU(2)$ leaf
sees three full flavours, which is balanced when written as $USp(2)$.
Nevertheless, local balance does not imply a point Higgs branch. Indeed,
\begin{equation}\label{eq:auto:main-unitary:3}
\begin{aligned}
n_h&=1\cdot2+2\cdot3+2(3\cdot2)=20,\\
 n_v&=1^2+2^2+3^2+2(2^2-1)=20.
\end{aligned}
\end{equation}
The matter kernel is only the diagonal $\mathbb Z_2$, so no continuous
$U(1)$ is removed.

There are four edge mesons $M_{12},M_{23},M_+,M_-$ but only three
unitary trace equations. Choosing compatible edge orientations gives
\begin{equation}\label{eq:auto:main-unitary:1}
M_{12}=M_{23}=0,\qquad M_++M_-=0.
\end{equation}
Neither $SU(2)$ leaf imposes a trace equation, so $M_+=-M_-$ survives.
To exhibit genuine Higgs vacua, set all tail fields to zero and take
\begin{equation}\label{eq:su2-fork-vacuum}
 Q_+=Q_-=vE,\qquad P_+=-P_-=vE^T,\qquad
 E=\begin{pmatrix}1&0\\0&1\\0&0\end{pmatrix},\qquad v\in\C.
\end{equation}
The two contributions to the complex moment map cancel at $U(3)$, while
$P_\pm Q_\pm=\pm v^2I_2$ has zero traceless part at each $SU(2)$ leaf.
The real moment maps also vanish. Thus $M_+=2v^2$ varies on the vacuum
space, proving that the Higgs branch is of positive dimension despite
$n_h-n_v=0$. The gauge group is not completely Higgsed, so the naive
dimension count is not the actual dimension.

The quiver is also globally bad. In the order $U_1,U_2,U_3,SU(2)_+,SU(2)_-$,
the nonzero charge
\begin{equation}\label{eq:auto:main-unitary:2}
m=\bigl(0,(0,0),(1,0,-1),(1,-1),(1,-1)\bigr)
\end{equation}
has $\Delta=-(4+2+2)+(2+3+3)=0$, violating monopole positivity for the full quiver.

\clearpage
\section{Orthosymplectic and unitary-orthosymplectic quivers}
\label{sm:main:mixed}
\smoverviewparagraph{Balanced unitary orthosymplectic quivers.}\label{sm:overview:mixed}
(Special) orthogonal and symplectic gauge nodes allow new possibilities.
Crucially, a pure unframed unitary quiver with bifundamentals has a diagonal
$U(1)$ kernel that must be removed. For  unframed
quivers with unitary and orthosymplectic nodes, the kernel is instead
diagonal $\mathbb Z_2$ when all orthogonal nodes are even, or trivial if an
$SO(\mathrm{odd})$ node is present~\cite{Lattices}.
We follow the convention of quotienting out this $\mathbb Z_2$ when present,
but either choice leaves the Higgs branch dimension unchanged.
Thus the requirement of full balance from the previous section can
give $n_h-n_v=0$. This remains true with unitary nodes present, because
a (special) orthogonal or symplectic gauge factor automatically reduces
the kernel to $\mathbb Z_2$ or trivial.

\smoverviewparagraph{Underbalanced orthosymplectic nodes are excluded.}
Unlike a unitary node at excess $e_i=-1$, which is ugly, an underbalanced
orthogonal or symplectic node has a monopole of nonpositive dimension.
The standard Coulomb branch monopole formula therefore diverges.

With all nodes good, overbalance or a flavour node gives $n_h-n_v>0$, so a point Higgs
branch requires a balanced, unframed quiver.

\smoverviewparagraph{Some fully balanced quivers give diverging Coulomb branch Hilbert series.}
We trace a monopole charge configuration through the quiver by assigning its
magnetic charge at each node and tracking the combined contribution to
$\Delta$. Even when every node is balanced, a monopole involving several
nodes can have $\Delta\le0$. Such configurations exist around a cycle
of gauge nodes and bifundamental bonds in the original quiver,
across a junction with at least four arms, or along the path connecting
two branching junctions (an affine $D$-type subquiver). Their positive integer multiples make the
monopole sum diverge.
Similar tests exclude repeated bonds and full $SO$--$SO$ or
$USp$--$USp$ bonds. Only chains (linear quivers of finite $A$-type shape)
and stars with a single junction of three legs remain.
Appendix~\ref{sm:ord:cores} gives the explicit charge assignments.

\smoverviewparagraph{Balanced mixed unitary-orthosymplectic quivers.}
Two orthosymplectic nodes attached to the same unitary component (subquiver) give a
monopole with $\Delta=0$. The retained mixed candidates are chains
with a single bond joining the unitary and orthosymplectic parts.
Appendix~\ref{sm:ord:cores} gives the auxiliary graph argument, with
an example in Figure~\ref{fig:mixed-cycle-example}.

\smoverviewparagraph{The surviving candidates.}\mbox{}\par
\begin{itemize}
  \item \textbf{Chains.}    $Q_N$, $R_n$ and the isolated mixed chain.
  \item \textbf{Stars.} $P_R$ and the quivers with Dynkin graphs $E_7$ and $E_8$.
\end{itemize}

Hilbert series and invariant checks verify the point Higgs varieties.

\label{sm:overview:mixed:end}
\par\addvspace{\baselineskip}
The Coulomb Hilbert series suggest a pattern of products of nilpotent
orbit closures and their double covers. The exact condition for a point Higgs branch
holds throughout this list. All results use the
faithful gauge group $G_f$.

\subsection{The unitary chain with an orthogonal endpoint}

Gaiotto and Witten obtain these chains by gauging the $\SO(N)$ flavour
subgroup of $T[\SU(N)]$. They show that the Higgs branches are points and
give the Coulomb branch dimensions and symmetries, proposing
$\Hh^2/\Z_2$ for $N=2$~\cite[Sec.~6.1 and Fig.~57(b)]{GW}. Here we
conjecture the Coulomb geometry for the faithful groups at $N\ge3$.
The first example is $Q_3$, with faithful product group
$U(1)\times U(2)\times SO(3)$ and Coulomb quaternionic dimension four.
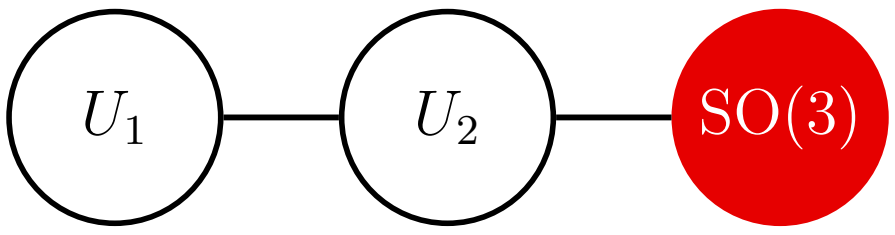
\phantomsection\label{sm:cat:Q3}
\smcdiagram[2.0cm]{\smcQthree}[eq:quiver:Q3]
Its Coulomb branch has no free factor, and
\begin{equation}\label{eq:series:Q3}
 \mathcal C_f\proposediso a_2^2,\qquad
 H_f=H_{a_2}^2=1+16t^2+118t^4+560t^6+O(t^7).
\end{equation}
The Hilbert series identity holds to all orders.

Increasing the orthogonal node to $SO(4)$ gives $Q_4$ and introduces a
simultaneous $\mathbb Z_2$ matter kernel.
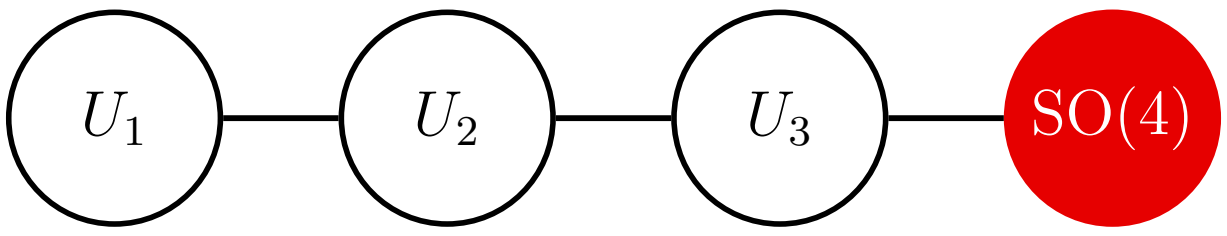
\phantomsection\label{sm:cat:Q4}
\smcdiagram[2.0cm]{\smcQfour}[eq:quiver:Q4]
The faithful group $G_f=G/\mathbb Z_2$ has Coulomb quaternionic dimension
eight and no free factor. Its Hilbert series and algebraic variety are
\begin{equation}\label{eq:series:Q4}
 \mathcal C_f\proposediso b_3^2,\qquad
 H_f=H_{b_3}^2=1+42t^2+777t^4+8706t^6+O(t^7).
\end{equation}
 
These examples begin the family $Q_N$.
\phantomsection\label{sm:cat:families}\phantomsection\label{sm:cat:QN}
\smcdiagram[2.0cm]{\smcQN}[eq:quiver:QN]
The product is faithful for odd $N$. For even $N$, $G_f=G/\mathbb Z_2$.
There is no free factor. For the algebraic varieties, recall the maximal
square-zero nilpotent orbit closures
\begin{equation}\label{eq:mixed:XN}
 X_N=\overline{\mathcal O}_{(2^{\lfloor N/2\rfloor},1^{N\bmod2})}
 \subset\mathfrak{sl}_N.
\end{equation}
For even $N=2k$, $Y_{2k}$ is the normal affine closure of the connected
double cover of $\mathcal O_{(2^k)}\subset\mathfrak{sl}_{2k}$.
In particular, $X_3=a_2$ and $Y_4=b_3$. The proposed algebraic varieties for the faithful family are
\begin{equation}\label{eq:geometry:QN}
 \mathcal C_f\proposediso\begin{cases}
 X_N^2,&N\text{ odd},\\
 Y_N^2,&N\text{ even}.
 \end{cases}
\end{equation}
For example, $H_{Q_5,f}=1+48t^2+1126t^4+17248t^6+O(t^7)$.
Comparisons reach $t^{24}$ for $N\le12$, with refined checks for
$N=3,\ldots,6$. The Hilbert series identities above hold to all orders for $Q_3$ and $Q_4$. 

\subsection{Alternating orthosymplectic tail}

The chain $R_2$ has two free twisted hypers in its faithful form.
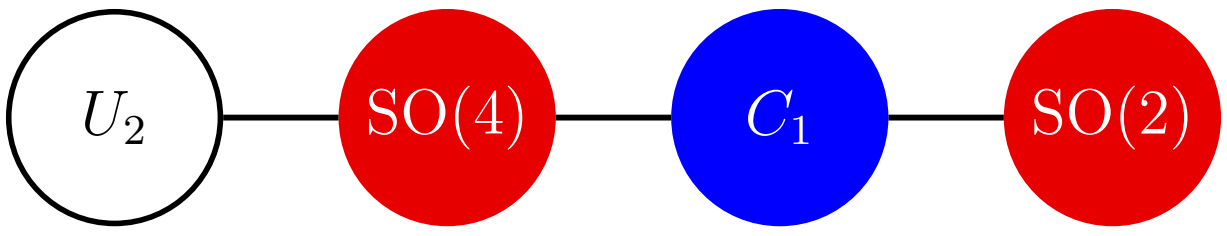
\phantomsection\label{sm:cat:R2}
\smcdiagram[2.0cm]{\smcRtwo}[eq:quiver:R2]
The $U(2)$ bond is a full hyper and the other bonds are half hypers.
The product has diagonal kernel $\mathbb Z_2$, and $G_f=G/\mathbb Z_2$.
The Coulomb branch has quaternionic dimension six:
\begin{equation}\label{eq:series:R2}
\begin{aligned}
 \mathcal C_f&\proposediso\mathbb H^2\times b_3,\\
 H_f&=\frac{H_{b_3}}{(1-t)^4}
 =1+4t+31t^2+104t^3+413t^4+1148t^5+3324t^6+O(t^7),\\
 H_{\rm int}&=(1-t)^4H_f=H_{b_3}=1+21t^2+168t^4+825t^6+O(t^7).
\end{aligned}
\end{equation}
The Hilbert series matches exactly.
The interacting factor remains nontrivial after the free hypers are removed.

For higher rank the same construction gives $R_n$.
\phantomsection\label{sm:cat:RN}
\smcdiagram[2.0cm]{\smcRN}[eq:quiver:RN]
Every alternating tail rank occurs, ending in $C_1$--$SO(2)$.
The faithful group $G_f=G/\mathbb Z_2$ has no free factor for $n\ge3$.
Here the orthogonal factors in the product moduli spaces are the maximal square-zero nilpotent orbit closures
\begin{equation}\label{eq:mixed:Zr}
 Z_r=\overline{\mathcal O}_{(2^{2\lfloor r/2\rfloor},
             1^{2r+1-4\lfloor r/2\rfloor})}\subset\mathfrak{so}_{2r+1}.
\end{equation}
For even $r=2k$, $W_{2k}$ is the normal affine closure of the connected
double cover of $\mathcal O_{(2^{2k},1)}\subset\mathfrak{so}_{4k+1}$.
Useful small members are $Z_3=b_3$, $W_2=\mathbb H^2$ and $W_4=f_4$.
The proposed algebraic variety in quaternionic dimension $n(n+1)$ is
\begin{equation}\label{eq:geometry:RN}
 \mathcal C_f\proposediso W_e\times Z_o,
 \qquad\{e,o\}=\{n,n+1\},\quad e\text{ even},\quad o\text{ odd}.
\end{equation}
At $n=3$ the series begins $1+73t^2+2313t^4+O(t^6)$ and the proposed algebraic variety is
$f_4\times b_3$. The checks extend through $t^{20},t^{14},t^{12}$ for
$n=3,4,5$. 

\paragraph{An isolated candidate.}
The isolated mixed chain has faithful gauge group
$(U(2)\times U(4)\times SO(6)\times USp(2))/\mathbb Z_2$.
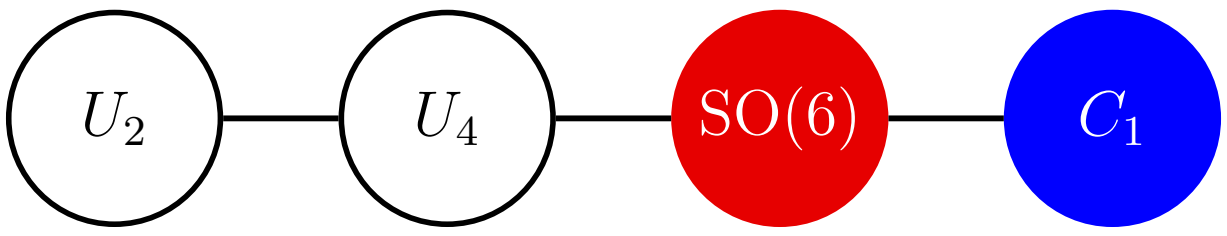
\phantomsection\label{sm:cat:mixedE}
\smcdiagram[2.0cm]{\smcMixedE}[eq:quiver:mixedE]
Its Coulomb branch has quaternionic dimension ten and one free twisted hyper.
The series and algebraic variety are
\begin{equation}\label{eq:series:mixedE}
\begin{aligned}
 \mathcal C_f&\proposediso\mathbb H\times Y_6,\\
 H_f&=1+2t+38t^2+94t^3+744t^4+1934t^5+9669t^6+O(t^7),\\
 H_{\rm int}&=(1-t)^2H_f=1+35t^2+20t^3+594t^4+540t^5+6545t^6+O(t^7).
\end{aligned}
\end{equation}
All sectors match through $t^{32}$. 

\subsection{Orthosymplectic stars and the $F_4$ pair}

The pure orthosymplectic example $F=P_3$ has only bonds carrying half hypers and
Coulomb quaternionic dimension sixteen.
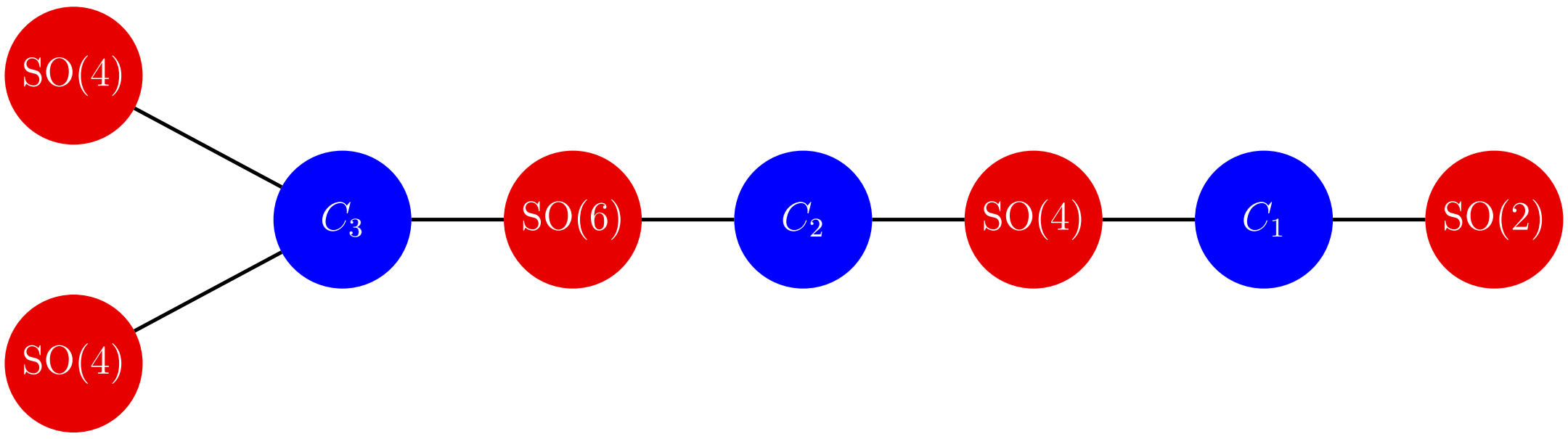
\phantomsection\label{sm:cat:F}
\smcdiagram[4.3cm]{\smcF}[eq:quiver:F]
Its faithful group is $G_f=G/\mathbb Z_2$. There are no free hypers, and
\begin{equation}\label{eq:series:F}
 \mathcal C_f\proposediso f_4^2,\qquad
 H_f=1+104t^2+4810t^4+134264t^6+O(t^7).
\end{equation}
The product proposal and the symmetry enhancement were reported
in~\cite{SZ,Zhong}.
The direct monopole sum agrees through $t^{20}$.

The full star family is $P_R$.
\phantomsection\label{sm:cat:PR}
\smcdiagram[4.6cm]{\smcPR}[eq:quiver:PR]
Its long arm contains every alternating rank from $SO(2R)$ down to $SO(2)$.
Repeated symbolic endpoints are removed at low rank. For even $R$ the
product is faithful, while odd $R$ requires $G_f=G/\mathbb Z_2$.
There is no free factor for $R\ge2$. The proposed algebraic varieties are
\begin{equation}\label{eq:geometry:PR}
 \mathcal C_f\proposediso\begin{cases}
 Z_{R+1}^2,&R\text{ even},\\
 W_{R+1}^2,&R\text{ odd}.
 \end{cases}
\end{equation}
For instance, $H_{P_2,f}=1+42t^2+777t^4+8706t^6+O(t^7)$.
The tested equality with faithful $Q_4$ does not establish a quiver identity to all orders for $P_2$. Computations reach $t^{20}$ for $R=2,3,4$,
$t^{12}$ for $R=5,6,7$, and $t^{10}$ for $R=8$. The excluded $P_1$ member is free.

\clearpage
\subsection{Exceptional graphs with classical nodes}

The quivers on the $E_7$ and $E_8$ graphs have classical gauge nodes. Both
have a point Higgs branch.

The quiver on the $E_7$ graph has faithful product group and dimension sixteen.
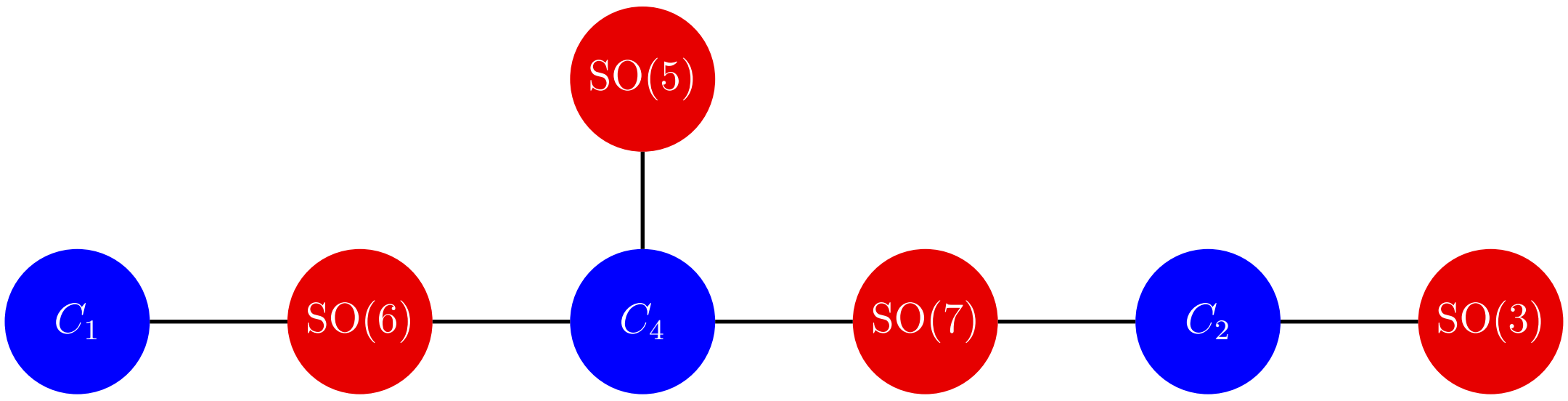
\phantomsection\label{sm:cat:E7}
\smcdiagram[4.2cm]{\smcEse}[eq:quiver:E7]
Every bond is a half hyper, and the odd orthogonal nodes prevent a
simultaneous half-integer coset along the ordinary edges. There is no free
factor, and
\begin{equation}\label{eq:series:E7}
 \mathcal C_f\proposediso Y_8,\qquad
 H_f=1+63t^2+2022t^4+43295t^6+O(t^7).
\end{equation}
The proposed algebraic variety covers the $\mathfrak{sl}_8$ orbit $(2^4)$.
Independent character and monopole sums agree through $t^{20}$.

Finally, the quiver on the $E_8$ graph has dimension 32.
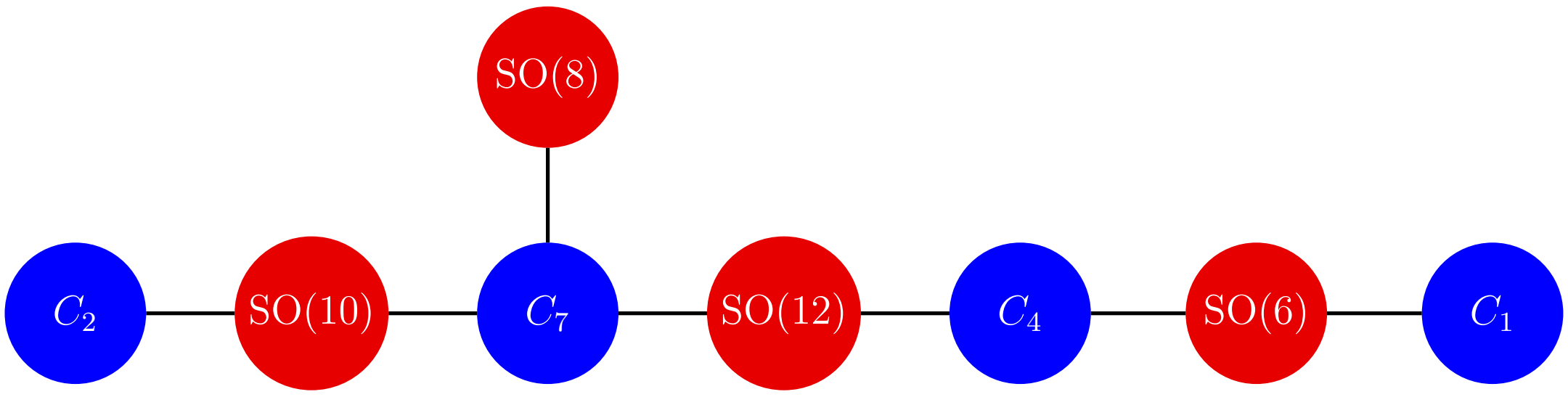
\phantomsection\label{sm:cat:E8}
\smcdiagram[4.2cm]{\smcEei}[eq:quiver:E8]
All bonds are again half hypers. The faithful group $G_f=G/\mathbb Z_2$
has no free factor:
\begin{equation}\label{eq:series:E8}
 \mathcal C_f\proposediso W_8,\qquad
 H_f=1+136t^2+9419t^4+438344t^6+O(t^7).
\end{equation}
Here $W_8$ covers the $\mathfrak{so}_{17}$ orbit $(2^8,1)$.
The monopole series agrees with the type $B$ cover series in
Appendix~\ref{sm:geom:blocks} through $t^{20}$.

\clearpage
\section{Trifundamentals with unitary gauge groups}
\label{sm:main:unitary-tensors}
\smoverviewparagraph{Extremely rare quivers in 3d.}
\label{sm:overview:unitary-tensors}

A trifundamental hypermultiplet couples three gauge nodes through a
single tensor product of their defining representations. In 3d literature, half
trifundamentals occur in the $SU(2)$ Sicilian
theories with their Coulomb branch Hilbert series
studied in~\cite[Sec.~5]{CremonesiSicilian}.
Here we allow tensors of unitary or special unitary gauge groups,
together with ordinary fundamentals, bifundamentals and attached quiver trees.
We seek quivers with a trivial Higgs branch and a convergent Coulomb
branch Hilbert series. Requiring both restricts the tensor ranks and
the possible attachments, leaving few survivors.

\smoverviewparagraph{Kernel of theories with trifundamental.}
A lone full trifundamental of $U(a)\times U(b)\times U(c)$ has
kernel $U(1)^2$. One fundamental flavour on one node leaves a $U(1)$
kernel. One fundamental flavour on each of two distinct nodes removes
the kernel completely.  Simply attaching unframed bifundamental tails to separate tensor legs
does not force all three phases to agree. For example, the tailed quiver
\eqref{eq:quiver:Tri223tail} still has kernel $U(1)^2$.
Appendix~\ref{app:trifundamental-kernels} illustrates this kernel and how
adding flavours changes it. Flavours on different nodes of the same
 connected component impose the same phase constraint, so they
need not remove independent $U(1)$ factors. All continuous factors of the matter kernel must be removed for the
Coulomb branch Hilbert series to converge. 

\begin{center}
\begin{minipage}{\linewidth}
\makeatletter\def\@captype{table}\makeatother
\centering
\small
\begin{tabularx}{\linewidth}{@{}Xcc@{}}
\toprule
Matter & $K$ & $\dim_{\mathbb H}\mathcal C_f$ \\
\midrule
Pure trifundamental & $U(1)^2$ & $r-2$ \\
Trifundamental + one flavour on one node & $U(1)$ & $r-1$ \\
Trifundamental + two flavours on distinct nodes & $\{1\}$ & $r$ \\
\bottomrule
\end{tabularx}
\caption{Exact matter kernels and Coulomb dimensions for a unitary trifundamental of defining representations, with the faithful gauge group $G_f=G/K$.
Here $r$ is the sum of the ranks of all gauge nodes.}
\label{tab:trifund-kernels}
\end{minipage}
\end{center}

All three rows in Table  \ref{tab:trifund-kernels} start from $G=U(a)\times U(b)\times U(c)$. Two flavours on the same node still leave a $U(1)$ kernel. For the examples with three nodes below, $z_A,z_B,z_C$ denote the central
phases at the top, right and left tensor nodes, respectively.

\smoverviewparagraph{Kernels of quadrifundamentals and quintifundamentals.}
A full higher fundamental in the defining representations of $k$ unitary
nodes has kernel $U(1)^{k-1}$,
since $z_1\cdots z_k=1$. One fundamental flavour on each of $s$ distinct nodes leaves
$U(1)^{\max(k-1-s,0)}$, with $U(1)^0$ trivial.

\smoverviewparagraph{Nodes no longer need to be all balanced.}
The balance argument for ordinary bifundamentals does not carry over
unchanged to trifundamentals. A bifundamental contributes its dimension
twice to the weighted flavour count $\sum_i n_iF_i$, once at each end.
A trifundamental of dimensions $(a,b,c)$ contributes $abc$ at each of
three nodes, but contributes only $abc$ to $n_h$. Thus positive node
excesses $e_i=F_i-2n_i$ need not imply $n_h-n_v>0$.
For example, Tri222 has one fundamental on each of two $U(2)$ nodes.
Its effective flavour counts are $(5,5,4)$, so its excesses are
$(1,1,0)$, yet
\begin{equation}\label{eq:trifund:overbalanced-count}
n_h=2\cdot2\cdot2+2+2=12,
\qquad n_v=2^2+2^2+2^2=12.
\end{equation}
Its Higgs branch is a point despite the two overbalanced nodes.
The possibilities are nevertheless very classifiable: requiring positive dressed 
monopole  dimensions and no trivial Higgs branch dramatically restricts the tensor ranks
and their attachments.

\smoverviewparagraph{Exclusion zone.}
We first discard trifundamentals and higher fundamentals that already
have a nontrivial Higgs branch by themselves (not attached to other quivers).
Adding nodes cannot remove these Higgs directions, because the added
hypermultiplet fields can all be set to zero. This excludes higher fundamentals with
four or more nonabelian factors and trifundamentals whose ordered defining
dimensions are at least $(3,3,3)$ or $(2,4,4)$. Among trifundamentals with
three nonabelian legs, this leaves $(2,2,c)$ and $(2,3,c)$.

Ordinary bifundamental links also create unwanted Higgs directions if
they form a cycle of bifundamental bonds in the quiver, join two legs of the same tensor, or connect two
tensors. We therefore only need to consider a single tensor with
separate trees attached to its legs, where a tree has no cycle of these
bonds. The retained candidates have no locally ugly unitary nodes,
although monopoles involving several nodes can still give free twisted
hypers. Requiring good nodes and a point Higgs branch restricts the
largest rank of a tensor with three nonabelian legs to $c=2$ or $3$.
This leaves $222$, $223$ and $233$. Appendix~\ref{sm:full} derives this in greater detail.

A $U(1)$ tensor leg supplies a gauge phase. For a bare tensor of
$U(1)\times U(b)\times U(c)$, this phase can be absorbed into $U(b)$.
Quotienting by the matter kernel then gives an ordinary bifundamental. Thus we only bother with non-Abelian cases.

\label{sm:overview:unitary-tensors:end}

\subsection{Tri222}

\phantomsection\label{sm:cat:full222}
The smallest quiver, \textbf{Tri222}, has one fundamental on each of two
different $U(2)$ legs. The fundamentals impose $z_A=z_B=1$.
The trifundamental imposes $z_Az_Bz_C=1$, hence $z_C=1$ as well.
Its Higgs ring is exactly $\C$; here $n_h=n_v=12$ and the Coulomb
quaternionic dimension is six.
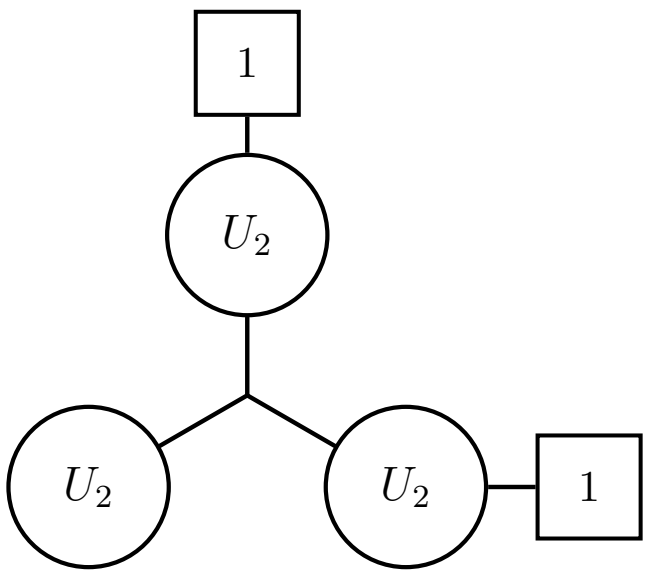
\smcdiagram[3.7cm]{\smcFull{2}{2}{2}
\node[smcfl](fa)at($(a)+(0,1.5)$){1};\node[smcfl](fb)at($(b)+(1.6,0)$){1};
\draw[smcfull](a)--(fa);\draw[smcfull](b)--(fb);\smcFullEnd}[eq:quiver:Tri222]
\noindent\textbf{Matter kernel:} $K=\{1\}$. The faithful group is $G_f=U(2)^3$.

The two free twisted hypers leave an interacting factor of quaternionic
dimension four. The Coulomb branch is
$\mathcal C_{\mathrm{Tri222},f}\proposediso\Hh^2\times b_3$.
The full and interacting series are
\begin{equation}\label{eq:series:Tri222}
\begin{aligned}
 H_f&=1+4t+31t^2+104t^3+413t^4+1148t^5+3324t^6+O(t^7),\\
 H_{\rm int}&=(1-t)^4H_f=1+21t^2+168t^4+825t^6+O(t^7).
\end{aligned}
\end{equation}
The proposed algebraic variety matches through $t^{20}$. 

\subsection{Tri233}

\phantomsection\label{sm:cat:full233}
The next quiver, \textbf{Tri233}, has one fundamental on a leg of rank three. The fundamental imposes $z_B=1$, so the trifundamental condition
reduces to $z_Az_C=1$.
Its counts are $n_h=n_v=21$ and $d=7$. Appendix~\ref{app:checks:Tri233}
shows that its Higgs ring is trivial.
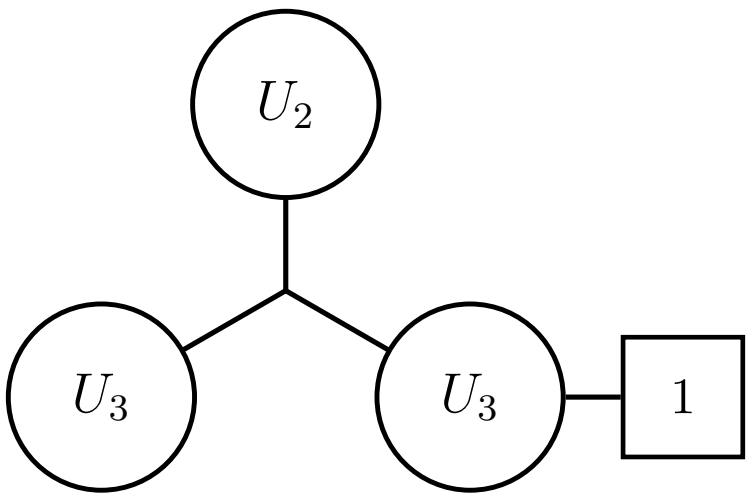
\smcdiagram[3.2cm]{\smcFull{2}{3}{3}
\node[smcfl](fb)at($(b)+(1.6,0)$){1};\draw[smcfull](b)--(fb);\smcFullEnd}[eq:quiver:Tri233]
\noindent\textbf{Matter kernel:} $K=U(1)$. The faithful group is $G_f=(U(2)\times U(3)^2)/K$.

The faithful theory contains one free twisted hyper. Its exact Coulomb
Hilbert series is
\begin{equation}\label{eq:series:Tri233}
\begin{aligned}
 H_{\rm int}(t)&=(1-t)^2H_f(t)
 =\frac{P_{24}(t)}{(1-t^2)^4(1-t^3)^4(1-t^4)^4},\\
 P_{24}(t)&=1+6t^2+16t^3+47t^4+76t^5+187t^6+292t^7\\
 &\quad+498t^8+632t^9+858t^{10}+932t^{11}+1064t^{12}\\
 &\quad+932t^{13}+858t^{14}+632t^{15}+498t^{16}+292t^{17}\\
 &\quad+187t^{18}+76t^{19}+47t^{20}+16t^{21}+6t^{22}+t^{24}.
\end{aligned}
\end{equation}
It begins $H_{\rm int}=1+10t^2+20t^3+85t^4+180t^5+569t^6+O(t^7)$.
Its leading pole excludes a finite quotient of free space, as shown
in Appendix~\ref{app:exact:nonorb}. The interacting cone has quaternionic
dimension six and remains \textbf{unidentified}.

\subsection{Tri223}

\phantomsection\label{sm:cat:full223tail}
The third terminal quiver is \textbf{Tri223 with a $U(2)$--$U(1)$ tail}
attached to its leg of rank three. It has $n_h=n_v=20$ and $d=8$ after
removing its continuous matter kernel.
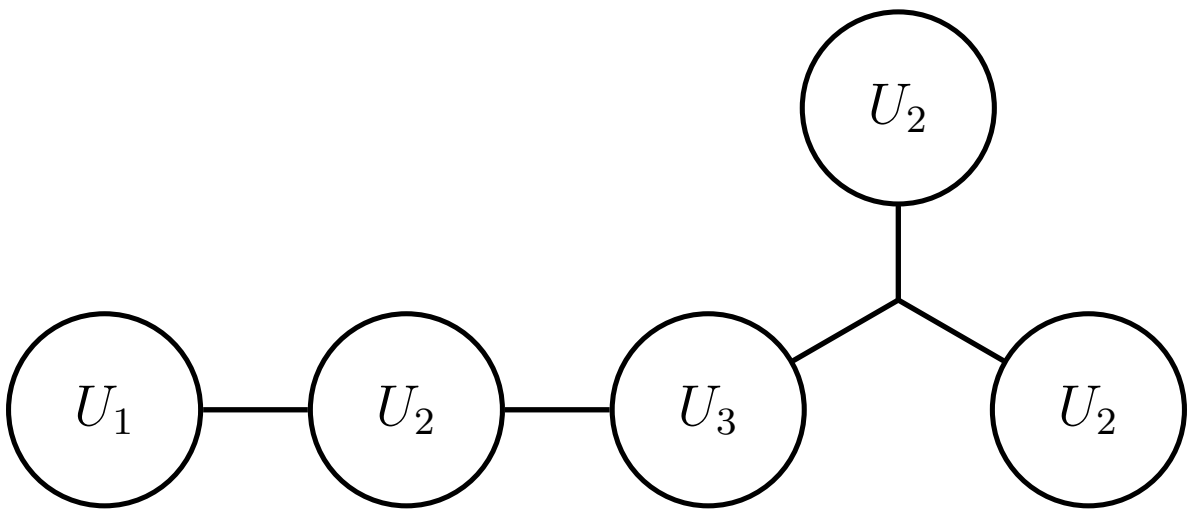
\smcdiagram[3.3cm]{\smcFull{2}{2}{3}
\node[smcu](d)at($(c)+(-2.2,0)$){$U_2$};\node[smcu](e)at($(d)+(-2.2,0)$){$U_1$};
\draw[smcfull](c)--(d)--(e);\smcFullEnd}[eq:quiver:Tri223tail]
\noindent\textbf{Matter kernel:} $K=U(1)^2$.
Order the gauge factors from the end of the tail through $U(3)$,
followed by the other two tensor nodes. The faithful gauge group is
\begin{equation}\label{eq:group:Tri223tail}
\begin{aligned}
G_f&=\frac{U(1)\times U(2)\times U(3)\times U(2)^2}{K},\\
K&=U(1)^2.
\end{aligned}
\end{equation}
The ordinary tail requires the first three phases to agree, while the
trifundamental requires the product of the phases at its three nodes
to be one. Two independent central phases therefore remain.
Deleting the tensor junction leaves three disconnected pieces, so the
ordinary links do not reduce all five phases to a single common phase.
This is why the kernel is $U(1)^2$, rather than only $\Z_3$.
The two $SU(2)$ factors inside the tensor nodes of rank two act on
$\mathbf2\otimes\mathbf2$ as the vector of $SO(4)$, with kernel
$\langle(-I_2,-I_2)\rangle$. Including the central phases and quotienting
by $K$ gives the faithful action of
\[
\frac{SO(4)\times U(3)\times U(2)\times U(1)}
{\langle(-I_4,-I_3,-I_2,-1)\rangle},
\]
which is precisely $Q_4$. The quiver has no free factor, and
\smcseries{H_f&=H_{b_3}^2=1+42t^2+777t^4+8706t^6+O(t^7),
 \qquad \mathcal C_f\proposediso b_3^2.}{eq:series:Tri223tail}
The Hilbert series identity holds to all orders, as for $Q_4$
in~\eqref{eq:series:Q4}. 

\clearpage
\section{Trifundamentals and higher fundamentals with other gauge groups}
\label{sm:main:other-tensors}
\smoverviewparagraph{Half hypermultiplets allow additional possibilities.}
\label{sm:overview:other-tensors}
The matter contribution $n_h$ counts quaternionic dimensions. A full
hypermultiplet in a complex representation $R$ has fields in $R\oplus R^*$
and contributes $\dim_{\C}R$ to $n_h$. A genuine half hypermultiplet is
possible when $R$ is pseudoreal, with an invariant antisymmetric form,
and contributes $\tfrac12\dim_{\C}R$. It is not available for an arbitrary
representation. Write $C_r=\USp(2r)$, whose defining representation has
complex dimension $2r$. The product of the three antisymmetric forms on
three symplectic defining factors is again antisymmetric, so their tensor
product admits a half hyper. We call this a $C$--$C$--$C$ junction.
A symplectic defining factor tensored with two real orthogonal vectors
is also pseudoreal, giving a $C$--$\SO$--$\SO$ junction. These halves
contribute less matter than full hypers in the same tensor representation,
allowing additional candidates with a point Higgs branch. As in Section~\ref{sm:main:unitary-tensors},
we must test the entire quiver, including its ordinary links and flavours.

\begin{center}
\begin{minipage}{\linewidth}
\makeatletter\def\@captype{table}\makeatother
\centering
\small
\begin{tabularx}{\linewidth}{@{}llX@{}}
\toprule
Junction & Tensor representation & Genuine half hyper? \\
\midrule
$C$--$C$--$C$ & Pseudoreal & Yes \\
$C$--$\SO$--$\SO$ & Pseudoreal & Yes \\
$C$--$C$--$\SO$ & Real & No (full hyper required) \\
$\SO$--$\SO$--$\SO$ & Real & No (full hyper required) \\
$U$--$\SO$--$\SO$ & Complex & No (full hyper required) \\
$U$--$C$--$\SO$ & Complex & No (full hyper required) \\
$U$--$C$--$C$ & Complex & No (full hyper required) \\
\bottomrule
\end{tabularx}
\caption{Reality of defining trifundamental representations. Here $C$ denotes
$\USp(2r)$, $U$ denotes $U(n)$, and the orthogonal factors are $\SO(n)$
with $n\ge3$. Full hypers are
possible in every row. The table does not establish a point Higgs branch.}
\label{tab:half-tensor-reality}
\end{minipage}
\end{center}

\smoverviewparagraph{The matter kernel depends on every field.}
A central sign or phase belongs to the kernel only if it acts trivially
on every matter representation. For a trifundamental or higher fundamental,
signs on different factors
can cancel. In OOC134, the half tensor of
$C_1\times\SO(3)\times\SO(4)$ has kernel $\Z_2$.
The simultaneous central sign flips of $C_1$ and $\SO(4)$ cancel on the
tensor, despite the presence of $\SO(3)$. Thus an odd orthogonal node
does not generally force a trivial kernel. The presentation with four factors $C_1^3\times\SO(3)$ instead has kernel $\Z_2^2$, consisting
of even sign flips of the three symplectic factors. Quotienting by the
entire matter kernel gives the faithful group. Keeping a finite cover
changes the allowed magnetic charges and can change the Coulomb branch,
even when the Higgs branch agrees. Section~\ref{sm:cat:OOC134}
describes the three global forms. The catalogue below uses faithful computations.

\smoverviewparagraph{Exclusion zone.}
We first look for a solution to both the real and complex moment map
equations at every gauge node with at least one hypermultiplet scalar
nonzero. Scaling this solution gives a continuous family of vacua distinct under gauge equivalence and thus
a Higgs branch of positive dimension.
Finding one such solution is enough to exclude the candidate, without
computing its full Higgs ring or Hilbert series. Adding matter
with all its fields set to zero preserves this vacuum. In other words,
attaching one of these trifundamentals with a nontrivial Higgs branch
to a larger quiver can never make the Higgs branch of the combined
quiver trivial. There are also exclusions involving several junctions
together. Fields at different junctions can give opposite moment map
contributions at a shared gauge node. They then satisfy the vacuum
equations together and produce a nontrivial Higgs branch, even if each
junction passed the test on its own. Monopole
tests further restrict the candidates leaving us with: 
The mixed orthosymplectic-trifundamental survivor OOC134 (as a trifundamental and the same theory as a quadrafundamental) and pure symplectic trifundamentals: $K,Q_{12},T_{12},T_{16}$.

Appendix~\ref{app:classification:half} gives the dimension and monopole
tests for these junctions. Appendix~\ref{sm:geom:audit} records
the comparisons through $t^{20}$ for the faithful series of the four
symplectic networks.

\label{sm:overview:other-tensors:end}
\par\addvspace{\baselineskip}
\subsection{The orthogonal half trifundamental and its quadrifundamental presentation}
\phantomsection\label{sm:cat:OOC134}

OOC134 is one half hyper in $(\mathbf2,\mathbf3,\mathbf4)$ of
$G=\USp(2)\times\SO(3)\times\SO(4)$. Its quiver is
\smcdiagram[3.1cm]{\smcOOC}[eq:quiver:OOC134]
The matter kernel is $\Z_2$. Thus the odd
orthogonal node does not remove the kernel: the simultaneous sign flip
acts trivially at that node. The faithful group is $G_f=G/\Z_2$.
In the coordinates of~\eqref{app:methods:ooc-delta}, its magnetic lattice
contains the integral product sector and the sector with
$a,c_1,c_2\in\Z+\tfrac12$ and $b\in\Z$. The faithful Coulomb series is
\begin{equation}\label{eq:series:OOC134}
\begin{aligned}
 H_f(t)&=\frac{P(t)}{(1-t^2)^2(1-t^4)^4(1-t^6)^2},\\
 P(t)&=1+t^2+14t^4+32t^6+68t^8+96t^{10}+125t^{12}\\
 &\qquad+96t^{14}+68t^{16}+32t^{18}+14t^{20}+t^{22}+t^{24}.
\end{aligned}
\end{equation}
This exact rational series begins $1+3t^2+23t^4+81t^6+\cdots$.
The Coulomb branch has quaternionic dimension four and no free factor.
Its geometry remains unidentified. Appendix~\ref{app:exact:nonorb} excludes the theory as free hypers or quotients thereof.

\phantomsection\label{sm:cat:fourfactor}
Resolving the $\SO(4)$ vector as $\mathbf2\otimes\mathbf2$ gives a half
quadrifundamental in $(\mathbf2,\mathbf2,\mathbf2,\mathbf3)$ of
$G_s=\USp(2)^3\times\SO(3)$:
\smcdiagram[4.1cm]{\smcSpinOOC}[eq:quiver:fourfactor]
Its kernel is the $\Z_2^2$ of even sign flips on the three symplectic
factors. Quotienting by the whole kernel gives the same faithful matter
image as OOC134:
\begin{equation}\label{eq:faithful:fourfactor}
 (G_s)_f=G_s/\Z_2^2\cong G_f,\qquad
 H_{(G_s)_f}=H_{\mathrm{OOC134},f}.
\end{equation}
Thus the faithful Coulomb series is \eqref{eq:series:OOC134}, again with
dimension four, no free factor and unidentified geometry. 

Quiver~\eqref{eq:quiver:fourfactor} is the only quadrifundamental
 theory.
Quotienting by its entire $\Z_2^2$ matter kernel gives exactly the same
faithful Higgs and Coulomb branches as quiver~\eqref{eq:quiver:OOC134}.
Its other global forms give different Coulomb branches. Quotienting $G_s$ by any subgroup of order two in its matter kernel gives
the product theory $G$ with three factors, whereas
leaving $G_s$ unquotiented gives a further $\Z_2$ quotient of the Coulomb
branch of $G$. This additional algebraic variety cannot be obtained merely
by choosing whether to quotient the $\Z_2$ matter kernel of $G$ but rather changing the $\SO(4)$ to a $\operatorname{Spin}(4)$.

\subsection{A single symplectic junction: $K$}
\phantomsection\label{sm:cat:K}

The first purely symplectic junction has ranks $(1,2,2)$, meaning one half
hyper in the defining tensor of $C_1\times C_2\times C_2$. Its two $C_2$
legs carry different ordinary tails made of half hypers:
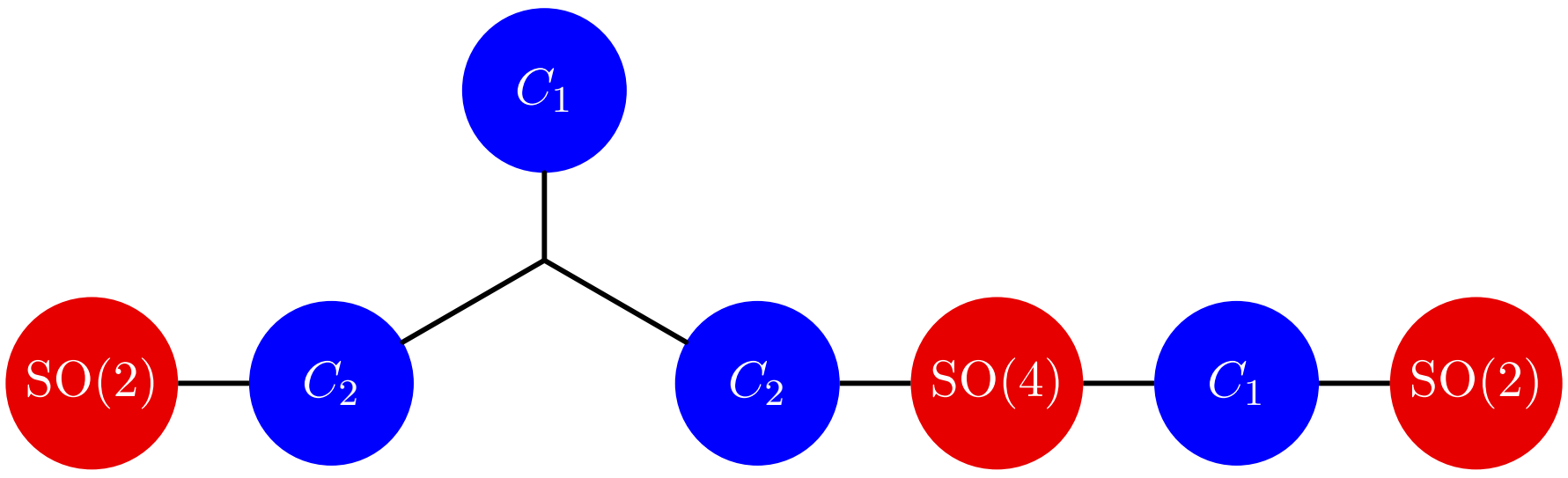
\smcdiagram[5.8cm]{\smcK}[eq:quiver:K]
The displayed product $G$ has kernel $\Gamma=\Z_2^2$ and faithful image
$G_f=G/\Gamma$. Its Coulomb branch has quaternionic dimension ten,
including six free twisted hypers:
\begin{equation}\label{eq:series:K}
 H_f=1+12t+99t^2+616t^3+3171t^4+14028t^5+54970t^6+O(t^7).
\end{equation}
After removing them,
\begin{equation}\label{eq:residual:K}
\begin{aligned}
 H_{\rm int}&=(1-t)^{12}H_f=1+21t^2+168t^4+825t^6+O(t^7),\\
 \cC_f&\proposediso\Hh^6\times b_3.
\end{aligned}
\end{equation}
The residual dimension is four and every residual coefficient matches
$b_3$ through $t^{20}$. 

\subsection{Two junctions sharing one node: $Q_{12}$}
\phantomsection\label{sm:cat:Q12}

In $Q_{12}$, two half tensors of ranks $(1,1,2)$ share a single $C_2$.
Each junction has one bare $C_1$ and one $C_1$ with an $\SO(2)$ arm; the
common $C_2$ carries the longer tail:
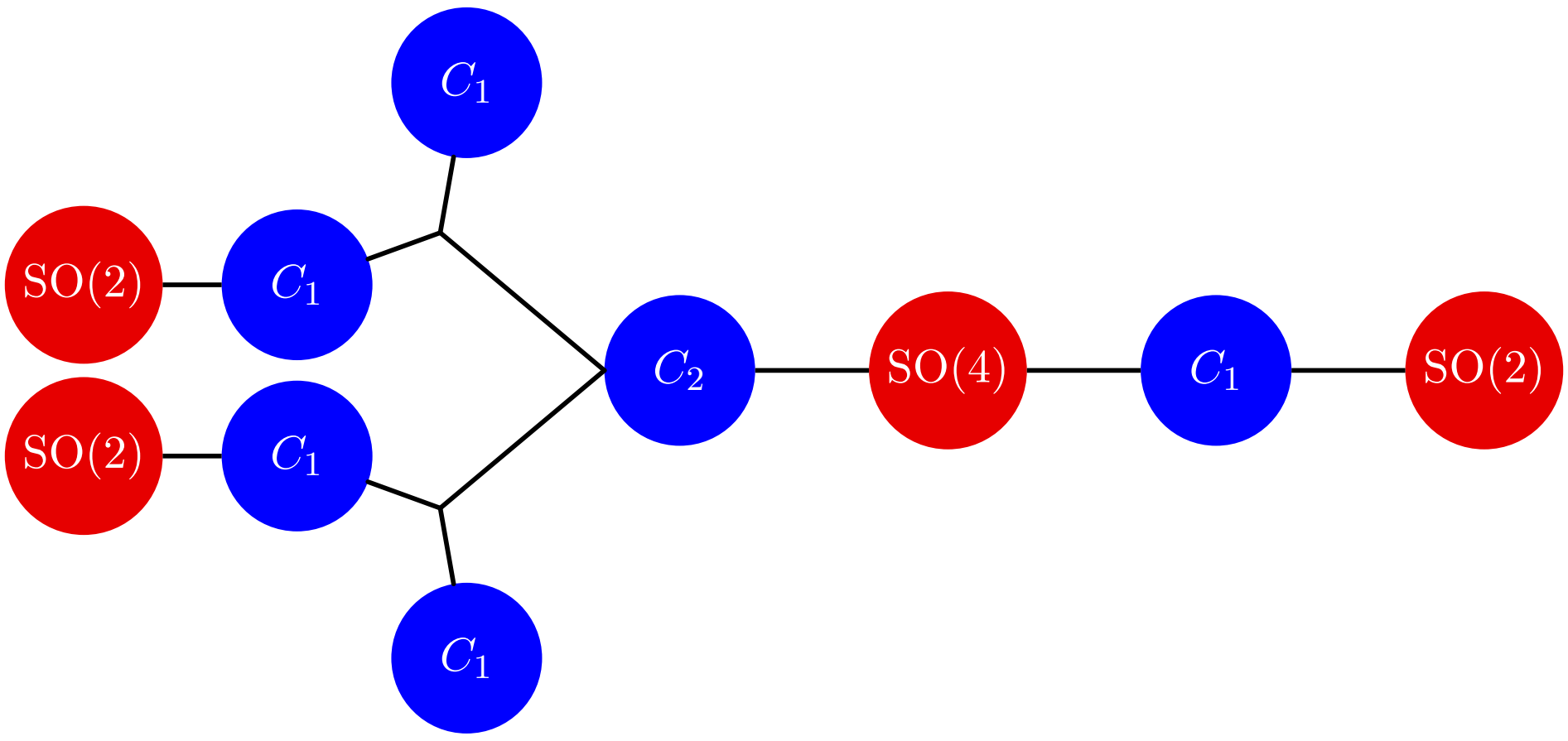
\smcdiagram[5.8cm]{\smcQtwelve}[eq:quiver:Q12]
Here $\Gamma=\Z_2^3$, $G_f=G/\Gamma$, and the Coulomb dimension is twelve.
There are four free twisted hypers:
\begin{equation}\label{eq:series:Q12}
 H_f=1+8t+88t^2+536t^3+3255t^4+15456t^5+69160t^6+O(t^7).
\end{equation}
The residual series and proposed algebraic variety are
\begin{equation}\label{eq:residual:Q12}
\begin{aligned}
 H_{\rm int}&=(1-t)^8H_f=1+52t^2+1053t^4+12376t^6+O(t^7),\\
 \cC_f&\proposediso\Hh^4\times f_4.
\end{aligned}
\end{equation}
The residual has quaternionic dimension eight, and the match with the
minimal $F_4$ orbit extends through $t^{20}$. 

\subsection{Three junctions and a double cover: $T_{12}$}
\phantomsection\label{sm:cat:T12}

The next quiver has rank twelve. It joins two $(1,1,2)$ half tensors
to the legs of higher rank in a $(1,2,2)$ half tensor. One small junction has one
$\SO(2)$ arm, and the other has two:
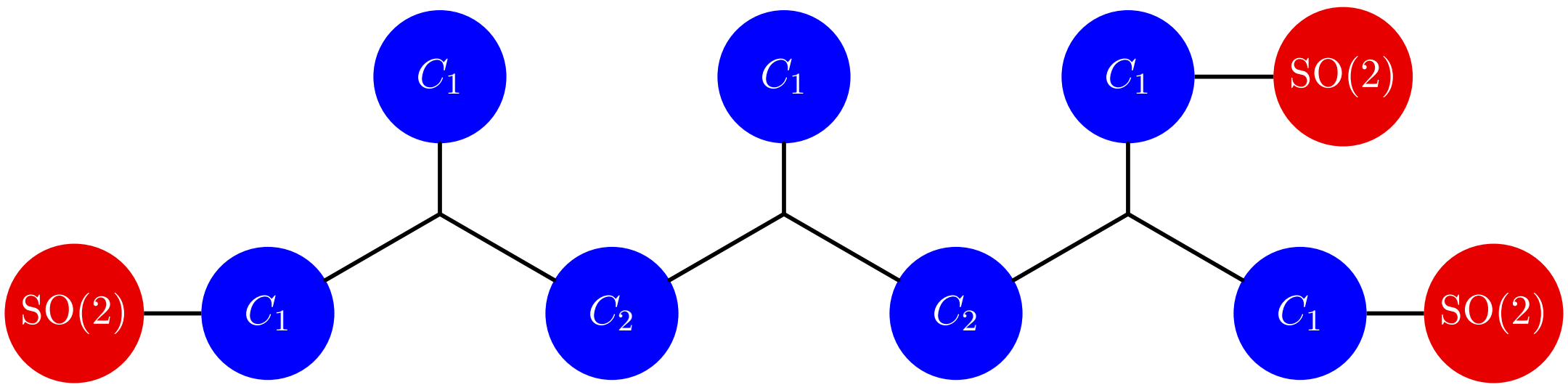
\smcdiagram[5.8cm]{\smcTtwelve}[eq:quiver:T12]
The matter kernel is $\Gamma=\Z_2^4$ and $G_f=G/\Gamma$.
The faithful theory has three free hypers, leaving an interacting
quaternionic dimension of nine:
\begin{equation}\label{eq:series:T12}
\begin{aligned}
 H_f&=1+6t+56t^2+286t^3+1575t^4+6736t^5+28251t^6+O(t^7),\\
 H_{\rm int}&=(1-t)^6H_f=1+35t^2+20t^3+594t^4+540t^5+6545t^6+O(t^7).
\end{aligned}
\end{equation}
The proposed algebraic variety is $\cC_f\proposediso\Hh^3\times Y_6$, matched through $t^{20}$.
The twenty cubic operators matter: they distinguish the double cover
$Y_6$ from the ordinary square-zero orbit closure $X_6$. 

\subsection{The larger presentation with the same proposed $F_4$ algebraic variety: $T_{16}$}
\phantomsection\label{sm:cat:T16}

Finally, $T_{16}$ joins half tensors of ranks $(1,1,2)$ and $(1,1,3)$
through $C_2$--$\SO(6)$--$C_3$. The $C_3$ also has a bare $\SO(4)$ leaf:
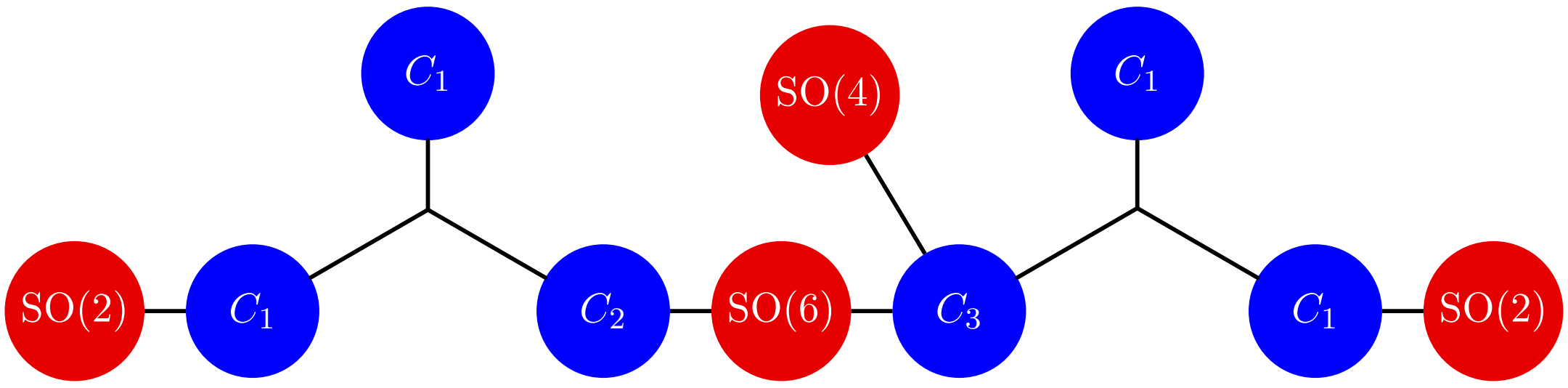
\smcdiagram[5.8cm]{\smcTsixteen}[eq:quiver:T16]
The kernel is $\Gamma=\Z_2^3$, $G_f=G/\Gamma$, and the Coulomb
dimension is sixteen. The faithful theory has eight free twisted hypers:
\begin{equation}\label{eq:series:T16}
\begin{aligned}
 H_f&=1+16t+188t^2+1648t^3+12001t^4+74784t^5+411400t^6+O(t^7),\\
 H_{\rm int}&=(1-t)^{16}H_f=1+52t^2+1053t^4+12376t^6+O(t^7).
\end{aligned}
\end{equation}
Thus $\cC_f\proposediso\Hh^8\times f_4$, with every coefficient
matched through $t^{20}$. Its interacting dimension is eight, as in
$Q_{12}$. This presentation has $n_h=n_v=66$. 

These two quivers are the first cases the author is aware of where a simply-laced quiver display a single $f_4$ variety.

\section{Exceptional gauge groups}
\label{sm:main:exceptional}
The original monopole formula was applied to exceptional gauge
theories with fundamental matter~\cite{CHZ}. We find that a
nonbad theory with a trivial Higgs branch has no $G_2$, $F_4$, $E_6$,
$E_7$, or $E_8$ gauge
groups. Thus this extension adds no survivor to the preceding ordinary
classification.

Appendix~\ref{app:classification:exceptional} summarizes the local
monopole tests and Higgs vacuum obstructions for exceptional
gauge group quivers~\cite{LieART,Adams,Garibaldi}. To summarize, looking locally in a quiver it is already clear that any exceptional gauge group having enough matter to satisfy a convergent monopole formula Hilbert series results in a non-trivial Higgs branch. With the exception of $G_2$ where in the appendix we show that the only quiver that gives a trivial Coulomb branch is an infinite chain where the ranks increass infinitely. 

\section{4d Outlook}\label{sm:discussion}
One motivation for this work is the search for interacting 4d rank-zero
$\mathcal N=2$ SCFTs. In an upcoming work~\cite{Zhong4dRankZero},
we prove that every untwisted class $\mathcal S$ trinion
with regular punctures and zero Coulomb rank is free or empty in types
$A_{N-1}$, $D_N$, $E_6$, $E_7$ and $E_8$. This is consistent with the lack of find in the literature for rank-zero 4d SCFTs and encourages a top-down or bottom-up search from other dimensions. The quivers studied here
provide a starting point in three dimensions. Their Higgs branches
are points, so their mirrors have zero Coulomb rank and interacting
Higgs branches (although they will not have a Lagrangian/quiver description). 

When a quiver is obtained by gauging a flavour subgroup, mirror
symmetry turns that operation into gauging the corresponding Coulomb
branch topological symmetry on the mirror side.
For the faithful $P_3$ quiver~\eqref{eq:quiver:F}
with proposed Coulomb geometry $f_4\times f_4$, the mirror construction
gauges the $\SO(4)\times\SO(4)$ subgroup of the emergent Coulomb
branch symmetry of $T[\SO(8)]$~\cite[Fig.~1]{Zhong}. The same strategy applies to the
$Q_N$ family in Section~\ref{sm:main:mixed}, where the quivers arise
by gauging the orthogonal flavour subgroup of the self mirror theory
$T[\SU(N)]$~\cite[Fig.~57(b)]{GW}. Extending this construction to the
symmetric tensor family in Section~\ref{sm:main:unitary} and the
tensor junctions of Sections~\ref{sm:main:unitary-tensors}
and~\ref{sm:main:other-tensors} requires identifying the mirror
operations for those matter fields.

 Once such a mirror pair has been established, the next step is a potential uplift to 4d $\mathcal{N}=2$. Naturally, this is highly non-trivial and no guarentee the Coulomb branch dimension remains zero. Nevertheless, whereas in 4d it is difficult to even find a starting point to search for these rank zero theories, the power of 3d mirror symmetry with potential uplifts gives us a place to start. 
 
 It is interesting that even with the much larger playground of 3d $\mathcal{N}=4$ theories there are only \emph{so few} examples that have the desired moduli spaces. On one hand it will be exciting to see it any of these theory can shed light on rank-zero 4d theories, while on the other hand if they are all ruled out it could also strengthen the myth that rank-zero 4d theories just don't exist.

\section*{Acknowledgements}
Z.Z would like to thank Antoine Bourget on collaboration on related orthosymplectic projects. Z.Z would like to thank Yinan Wang on encouragement in pursuing trivial Higgs branch quivers. Z.Z is supported by SIMIS starting grant. We used LLMs to help seek out the large orthosymplectic quivers in Section 5.2 as well as polishing this paper. The author take full responsibility for the
content of this paper.

\appendix
\small
\setlength{\abovedisplayskip}{5pt plus 2pt minus 2pt}
\setlength{\belowdisplayskip}{5pt plus 2pt minus 2pt}
\setlength{\abovedisplayshortskip}{0pt plus 2pt}
\setlength{\belowdisplayshortskip}{3pt plus 2pt minus 1pt}
\section{Computing the Coulomb Hilbert series}\label{sm:setup}

\subsection{Monopole formula for trifundamentals}
\label{app:methods:unitary}
For Tri222, let $a=(a_1,a_2)$, $b=(b_1,b_2)$ and $c=(c_1,c_2)$ be the
magnetic charges of its three $U(2)$ nodes. Each pair consists of
integers in decreasing order. The trifundamental weights evaluate to
$a_i+b_j+c_k$, giving the bare monopole dimension
\begin{equation}\label{app:methods:tri-delta}
 \begin{aligned}
 \Delta(a,b,c)={}&
 \underbrace{\frac12\sum_{i,j,k=1}^{2}|a_i+b_j+c_k|}
 _{\text{full trifundamental}}\\
 &+\underbrace{\frac12\sum_{i=1}^{2}(|a_i|+|b_i|)}
 _{\text{two fundamental hypers}}\\
 &-\underbrace{\bigl(|a_1-a_2|+|b_1-b_2|+|c_1-c_2|\bigr)}
 _{\text{three vector multiplets}}.
 \end{aligned}
\end{equation}
The phases of the three defining factors multiply on the tensor, so
their exponents add to $w=a_i+b_j+c_k$. Conjugating the whole tensor
reverses all three signs together, giving the weight $-w$. The two
chiral multiplets contribute $\tfrac14(|w|+|-w|)=\tfrac12|w|$,
which gives the coefficient $1/2$ in the full hyper sum.
For example, $a=(1,0)$, $b=(0,0)$, $c=(0,-1)$ gives
$\Delta=2+\tfrac12-2=\tfrac12$ and therefore contributes at degree one
in our convention $t^{2\Delta}$. Replacing the three upper limits by the node ranks gives any full
unitary trifundamental. A conjugate defining factor changes the sign
of that node's charge in the sum. An ordinary bifundamental has weights
$a_i-b_j$, hence contributes $\tfrac12\sum_{i,j}|a_i-b_j|$.
A full quadrifundamental instead uses
$\tfrac12\sum_{i,j,k,l}|a_i+b_j+c_k+d_l|$.

\subsection{Half tensors and symmetric matter}
\label{app:methods:half}
For magnetic charges $a_i,b_j,c_k$ of $C_r,C_s,C_u$, their defining
weights are $\pm a_i,\pm b_j,\pm c_k$. The half hypermultiplet monopole
formula~\cite[Eq.~(5.11)]{DedushenkoResnick} gives
\begin{equation}\label{app:methods:ccc-delta}
 \Delta_{\rm half\ tensor}
 =\frac14\sum_{i=1}^{r}\sum_{j=1}^{s}\sum_{k=1}^{u}
 \sum_{\epsilon_1,\epsilon_2,\epsilon_3=\pm1}
 |\epsilon_1a_i+\epsilon_2b_j+\epsilon_3c_k|.
\end{equation}
For $C_1^3$, pairing opposite weights turns this into one half of
$|a+b+c|+|a+b-c|+|a-b+c|+|-a+b+c|$.
This is the $T_2$ trifundamental contribution in~\cite[Eq.~(5.9)]{CremonesiSicilian}.
The vector contributions and any tails are then added separately.
In a Higgs integral the same half tensor contributes $t\chi_R$.

\appparagraph{The complete OOC134 example.}
For $C_1\times\SO(3)\times\SO(4)$, write the magnetic charges as
$a$, $b$, and $(c_1,c_2)$, with $a,b\ge0$ and $c_1\ge|c_2|$.
The vector weights of $\SO(3)$ are $b,0,-b$ and those of $\SO(4)$ are
$\pm c_1,\pm c_2$. The half tensor and all three vector multiplets give
\begin{equation}\label{app:methods:ooc-delta}
 \begin{aligned}
 \Delta(a,b,c_1,c_2)={}&
 \underbrace{\frac14\sum_{\epsilon,\eta=\pm1}
 \sum_{j=1}^{2}\sum_{v\in\{b,0,-b\}}
 |\epsilon a+v+\eta c_j|}_{\text{half }(\mathbf2,\mathbf3,\mathbf4)}\\
 &-\underbrace{2a}_{C_1}
 -\underbrace{b}_{\SO(3)}
 -\underbrace{\bigl(|c_1-c_2|+|c_1+c_2|\bigr)}_{\SO(4)}.
 \end{aligned}
\end{equation}

\appparagraph{Symmetric hyper}
For $S_2$, let $u$ be the charge of $U(1)$ and $a_1,a_2$ those of
$U(2)$. The three weights of the symmetric representation are
$2a_1,a_1+a_2,2a_2$, so
\begin{equation}\label{app:methods:s2-delta}
 \Delta_{S_2}=
 \underbrace{\tfrac12\sum_{i=1}^{2}|u-a_i|}_{\text{bifundamental}}
 +\underbrace{\tfrac12\bigl(|2a_1|+|a_1+a_2|+|2a_2|\bigr)}
 _{\text{full symmetric hyper}}
 -\underbrace{|a_1-a_2|}_{U(2)\text{ vector}}.
\end{equation}
In its Higgs character, the symmetric weights are
$x_1^2,x_1x_2,x_2^2$, together with their inverses for the conjugate
scalar. At rank $n$, use $a_i+a_j$ with $i\le j$ for the symmetric
and $i<j$ for the antisymmetric. An adjoint instead has weights
$a_i-a_j$. This also explains the different central actions: an
adjoint is neutral under a common phase, while the symmetric has
charge two.

\section{Checking trivial Higgs branches}\label{app:exact}

Dimension counting provides a necessary but not sufficient condition for
the Higgs branch to be trivial. Computing the Higgs branch Hilbert series
gives a more decisive test: $H_H(t)=1$ means that the Higgs branch is a
point. A more concrete check, which also avoids assuming complete
Higgsing, is to identify the gauge invariant generators and show that the
moment map relations force every nonconstant generator to vanish. The
two examples below demonstrate this directly. We work over $\C$ with
complexified gauge groups and impose the complex moment map equations
at zero level~\cite[Sec.~2(i)]{NakajimaCoulombI}. In each case, the resulting ring is $\C[\mathcal H]=\C$,
and hence $H_H(t)=1$.

\Needspace{12\baselineskip}
\subsection{A symmetric hyper: $S_2$}
\label{app:checks:S2}\label{app:exact:ordinary}

The smallest member of the symmetric family is
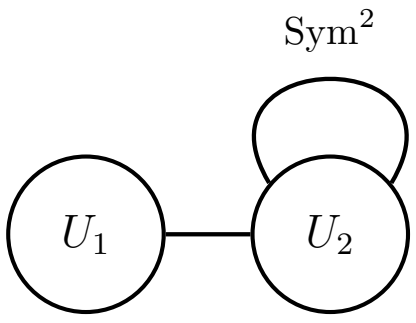
\smcdiagram[2.1cm]{\smcSym{2}}[eq:checks:S2-quiver]
In 3d $\mathcal N=2$ notation, the same theory is
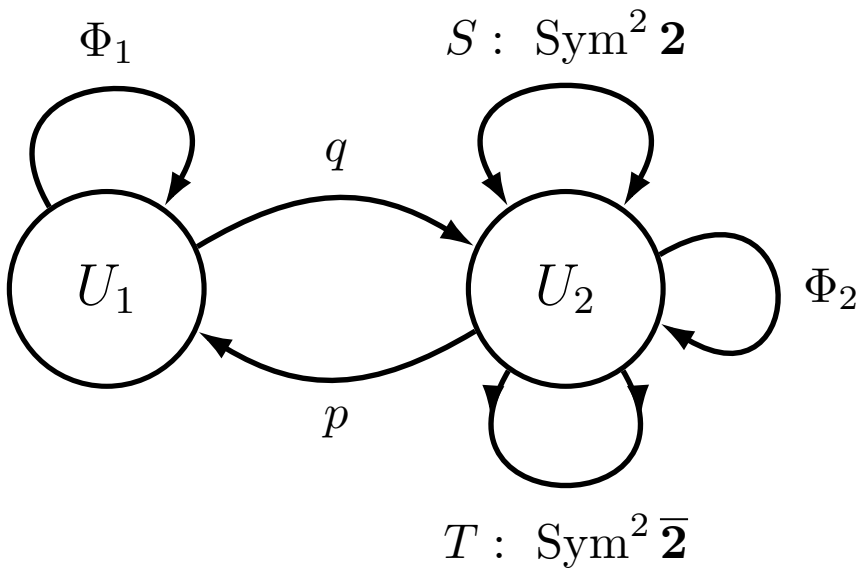
\smcdiagram[3.9cm]{\begin{tikzpicture}[x=1cm,y=1cm,
 chiralarrow/.style={smcfull,-{Latex[length=2.5mm,width=1.6mm]}},
 every node/.append style={text=smcink}]
 \node[smcu](a)at(0,0){$U_1$};
 \node[smcu](b)at(3.3,0){$U_2$};
 \draw[chiralarrow](a.25) .. controls +(0.75,0.45) and +(-0.75,0.45) ..
  node[midway,above=2pt]{$q$}(b.155);
 \draw[chiralarrow](b.205) .. controls +(-0.75,-0.45) and +(0.75,-0.45) ..
  node[midway,below=2pt]{$p$}(a.335);
 \draw[chiralarrow](a.125) .. controls +(-0.65,1.1) and +(0.65,1.1) ..
  node[midway,above=2pt]{$\Phi_1$}(a.55);
 \draw[smcfull,{Latex[length=2.5mm,width=1.6mm]}-{Latex[length=2.5mm,width=1.6mm]}]
  (b.125) .. controls +(-0.65,1.1) and +(0.65,1.1) ..
  node[midway,above=2pt]{$S:\ \operatorname{Sym}^2\mathbf2$}(b.55);
 \draw[smcfull,postaction={decorate},decoration={markings,
  mark=at position 0.16 with {\arrow{Latex[length=2.5mm,width=1.6mm]}},
  mark=at position 0.84 with {\arrowreversed{Latex[length=2.5mm,width=1.6mm]}}}]
  (b.235) .. controls +(-0.65,-1.1) and +(0.65,-1.1) ..
  node[midway,below=2pt]{$T:\ \operatorname{Sym}^2\overline{\mathbf2}$}(b.305);
 \draw[chiralarrow](b.20) .. controls +(1.1,0.65) and +(1.1,-0.65) ..
  node[midway,right=2pt]{$\Phi_2$}(b.340);
\end{tikzpicture}}[eq:checks:S2-N2-quiver]
Each arrow represents a chiral multiplet. The bifundamental gives the
oppositely directed arrows $q,p$, while the symmetric hyper gives $S,T$.
An arrowhead into a node denotes a fundamental index and an arrow directed
away denotes an antifundamental index. Thus the two ends of the $S$ loop
point into $U_2$, and those of the $T$ loop point away, with the two indices
symmetrized. The loops $\Phi_1,\Phi_2$, each drawn with one arrow, are the adjoint chirals
from the $\mathcal N=4$ vector multiplets.

Write $q$ as a column in $\C^2$ and $p$ as a row in $(\C^2)^*$.
The fields $S,T$ are symmetric matrices,
$S\in\operatorname{Sym}^2\C^2$ and
$T\in\operatorname{Sym}^2(\C^2)^*$. Under the complexified $U(2)$ group,
$S\mapsto gSg^t$ and $T\mapsto g^{-t}Tg^{-1}$, so $ST$ transforms by
conjugation. With compatible signs and normalization, the superpotential is
\[
 W=\operatorname{tr}\!\bigl[\Phi_2(qp+2ST)\bigr]-\Phi_1pq.
\]
On the Higgs branch we set $\Phi_1=\Phi_2=0$, but retain their F-term
equations. These are precisely the two complex moment map equations:
\begin{equation}\label{eq:checks:S2-moments}
 \underbrace{pq=0}_{U(1)},\qquad
 \underbrace{qp+2ST=0}_{U(2)}.
\end{equation}
The factor two appears because the group acts on both indices of $S$.
In the arrow picture, the closed path $U_1\xrightarrow{q}U_2
\xrightarrow{p}U_1$ gives $pq$. Contracting the indices of $S$ with those
of $T$ gives $\operatorname{tr}(ST)$. We now impose the relations and check which
of these gauge invariant polynomials survive.

A $U(1)$-invariant polynomial must contain equal numbers of $q$ and $p$.
Their products are therefore generated by the entries of $A=qp$. These
are invariant under $U(1)$, but $A\mapsto gAg^{-1}$ under the gauged
$U(2)$, so they are not yet invariants of the full gauge group.
The matrix has rank at most one, and the first equation gives
$\operatorname{tr}A=0$. The second gives $A=-2ST$, allowing us to replace
$A$ by this expression. We must then take the $U(2)$ invariants of the
symmetric pair $(S,T)$.

The mixed quiver invariant theorem~\cite[Thm.~5.6]{LopatinZubkov}
gives traces of powers of $ST$ by contracting the upper indices of $S$
with the lower indices of $T$. For $2\times2$ matrices these are generated by
$u=\operatorname{tr}(ST)$ and $v=\det(ST)$, by Cayley--Hamilton. There is
no separate determinant invariant: $\det S$ and $\det T$ have opposite
nonzero $GL(2)$ weights, and their invariant product is precisely $v$.
The moment equations give
\begin{equation}\label{eq:checks:S2-generators}
 u=-\tfrac12\operatorname{tr}(qp)=-\tfrac12pq=0,
 \qquad v=\tfrac14\det(qp)=0.
\end{equation}
Since $q$ is a column with two components and $p$ a row, both columns of $qp$
are multiples of $q$. Thus $qp$ has rank at most one and its determinant
vanishes identically. Consequently,
\begin{equation}\label{eq:checks:S2-ring}
 \C[\mathcal H_{S_2}]=\C[u,v]/(u,v)=\C,
 \qquad H_{H,S_2}(t)=1.
\end{equation}
For larger $S_n$, the same idea works after reducing the unitary tail.
Its matrix moment $A$ is nilpotent~\cite[Sec.~3.3.1]{GW}, and $A+2ST=0$ kills all characteristic
coefficients of $ST$. The two generators above are simply the smallest
instance of that calculation.

\Needspace{15\baselineskip}
\subsection{A full trifundamental: Tri233}
\label{app:checks:Tri233}\label{app:exact:full}

The example with one fundamental on a node of rank three is
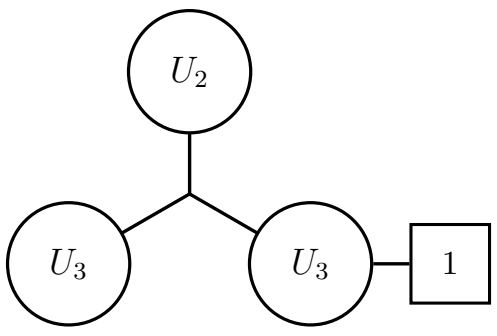
\smcdiagram[2.1cm]{\smcFull{2}{3}{3}
\node[smcfl](fb)at($(b)+(1.6,0)$){1};
\draw[smcfull](b)--(fb);\smcFullEnd}[eq:checks:Tri233-quiver]
We construct the invariants directly from the chiral fields, first
contracting the two $U(3)$ indices and then the $U(2)$ index.

\appparagraph{Start with the trifundamental chirals.}
Let $A=\C^2$ and $B=C=\C^3$, with the fundamental on $B$.
Using the dual convention at $C$, the full trifundamental hypermultiplet
contains two independent $\mathcal N=2$ chiral tensors,
\[
 Q=(Q^{ai}{}_{j})\in A\otimes B\otimes C^*,\qquad
 P=(P_{ai}{}^{j})\in A^*\otimes B^*\otimes C,
 \qquad a=1,2,\quad i,j=1,2,3.
\]
Both fields are chiral. The dual gauge representation of $P$ does not make
it an antichiral field, and $P$ is not $Q^\dagger$.
The dual convention at $C$ leaves the theory unchanged.
The fundamental hypermultiplet similarly gives two chirals,
$b\in B$ and $\beta\in B^*$.
The quiver with four supercharges displays both chiral tensors at one junction:
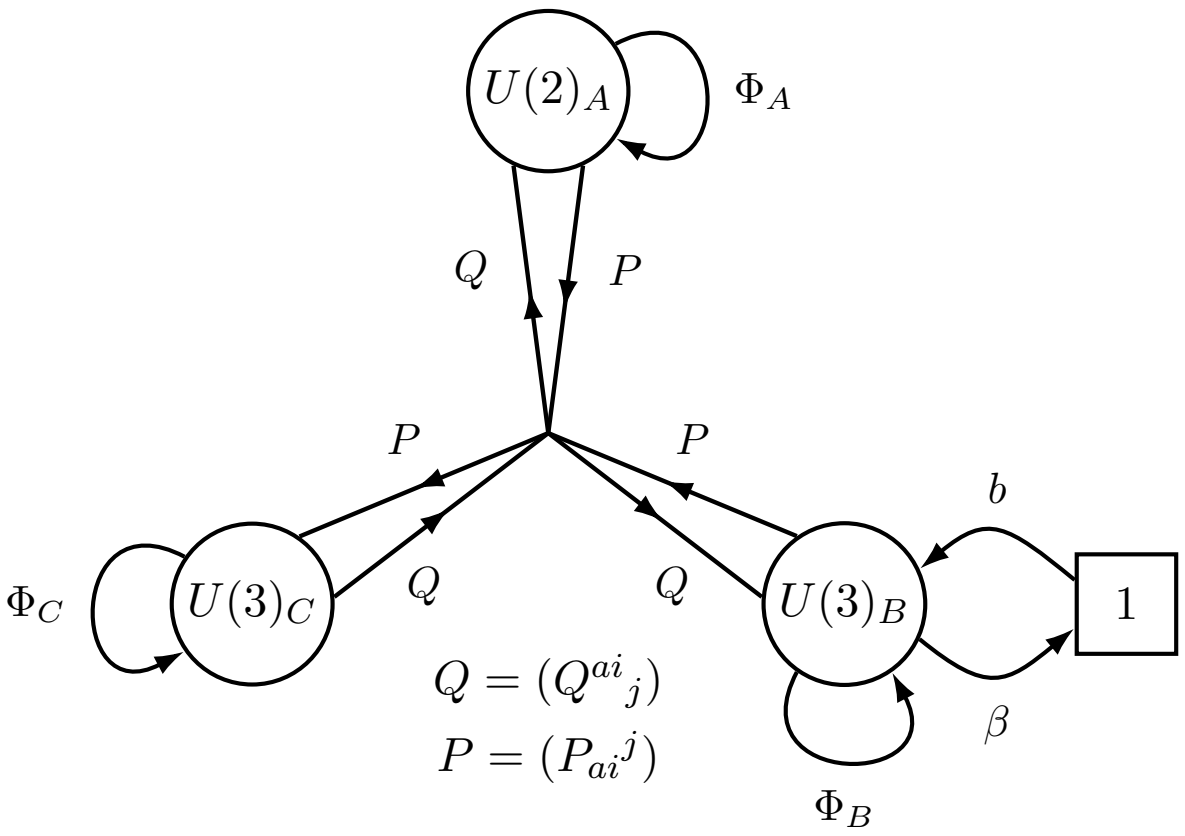
\smcdiagram[5.7cm]{\begin{tikzpicture}[x=1cm,y=1cm,
 tensorunit/.style={circle,draw=black,fill=white,text=black,
   line width=.95pt,minimum size=12mm,inner sep=2pt,font=\normalsize},
 tensorflavour/.style={rectangle,draw=black,fill=white,text=black,
   line width=.95pt,minimum size=8mm,inner sep=2pt,font=\normalsize},
 chiralarrow/.style={draw=black,line width=.95pt,
   -{Latex[length=2.4mm,width=1.6mm]}},
 tensorarrow/.style={draw=black,line width=1pt,postaction={decorate},
   decoration={markings,mark=at position .54 with
   {\arrow{Latex[length=2.4mm,width=1.6mm]}}}},
 every node/.append style={text=black}]
 \node[tensorunit](a)at(0,2.75){$U(2)_A$};
 \node[tensorunit](c)at(-2.38157,-1.375){$U(3)_C$};
 \node[tensorunit](b)at(2.38157,-1.375){$U(3)_B$};
 \node[tensorflavour](f)at(4.65,-1.375){$1$};
 \coordinate(h)at(0,0);
 \draw[tensorarrow](h)--node[pos=.61,left=5pt]{$Q$}(a.245);
 \draw[tensorarrow](a.295)--node[pos=.39,right=5pt]{$P$}(h);
 \draw[tensorarrow](c.5)--node[pos=.42,below=5pt]{$Q$}(h);
 \draw[tensorarrow](h)--node[pos=.58,above=5pt]{$P$}(c.55);
 \draw[tensorarrow](h)--node[pos=.58,below=5pt]{$Q$}(b.175);
 \draw[tensorarrow](b.125)--node[pos=.42,above=5pt]{$P$}(h);
 \node[align=center,anchor=north,font=\normalsize]at(0,-1.65)
   {$Q=(Q^{ai}{}_{j})$\\[4pt]$P=(P_{ai}{}^{j})$};
 \draw[chiralarrow](a.35) .. controls +(.95,.5) and +(.95,-.5) ..
   node[midway,right=3pt]{$\Phi_A$}(a.325);
 \draw[chiralarrow](c.145) .. controls +(-.95,.5) and +(-.95,-.5) ..
   node[midway,left=3pt]{$\Phi_C$}(c.215);
 \draw[chiralarrow](b.235) .. controls +(-.5,-.95) and +(.5,-.95) ..
   node[midway,below=3pt]{$\Phi_B$}(b.305);
 \draw[chiralarrow](f.155) .. controls +(-.55,.45) and +(.55,.45) ..
   node[midway,above=3pt]{$b$}(b.25);
 \draw[chiralarrow](b.335) .. controls +(.55,-.45) and +(-.55,-.45) ..
   node[midway,below=3pt]{$\beta$}(f.205);
\end{tikzpicture}
}[eq:checks:Tri233-N2-quiver]
The three $Q$-labelled legs together denote one trifundamental chiral,
and the three $P$-labelled legs denote its independent dual chiral.
Their tensor junctions are superimposed for display. The common meeting
point is not a gauge node. Arrows towards a gauge node denote a fundamental
index, and arrows away denote a dual index. The loops are the adjoint
chirals $\Phi_A,\Phi_B,\Phi_C$, and $b,\beta$ form the fundamental hypermultiplet.

Fixing the $U(2)$ component $a$ turns each tensor into two $3\times3$
matrices. Our matrix notation is simply
\[
 (Q_a)^i{}_{j}:=Q^{ai}{}_{j},\qquad
 (P_a)^j{}_{i}:=P_{ai}{}^{j},\qquad a=1,2.
\]
Thus $Q_1,Q_2:C\to B$ are the two components of one trifundamental
chiral, and $P_1,P_2:B\to C$ are those of its dual chiral.
The gauged $U(2)$ mixes these components.
As before, we set the adjoint chirals
to zero on the Higgs branch but retain their F-term equations. For the
three gauge nodes these are the contractions of the trifundamental
indices, written in matrix form:
\begin{equation}\label{eq:checks:Tri233-moments}
 \begin{aligned}
 Q_1P_1+Q_2P_2+b\beta&=0 &&\text{at }B,\\
 P_1Q_1+P_2Q_2&=0 &&\text{at }C,\\
 \operatorname{tr}(Q_aP_b)&=0\quad(a,b=1,2) &&\text{at }U(2).
 \end{aligned}
\end{equation}
We now follow the arrows to construct the invariants, as in the preceding
examples. All traces below are over the space $B$ of dimension three.

\appparagraph{Package the closed paths into matrices.}
The paths that leave $B$ and return to it give the $3\times3$ matrices
\begin{equation}\label{eq:checks:Tri233-paths}
 X=Q_1P_2,\qquad Y=Q_2P_1,\qquad Z=Q_1P_1,\qquad R=b\beta.
\end{equation}
The fourth path is $Q_2P_2=-Z-R$, by the first F-term equation.
Taking traces of the first two equations gives $\beta b=0$, and hence
$R^2=b(\beta b)\beta=0$.
To obtain relations among $X,Y,Z,R$, start from the F-term at node $C$
$P_1Q_1+P_2Q_2=0$. Multiply it on the left by $Q_a$ and on the right
by $P_b$, for $a,b=1,2$:
\[
 Q_a(P_1Q_1+P_2Q_2)P_b=0.
\]
Substituting $Q_2P_2=-Z-R$ and using $R^2=0$ gives
\begin{equation}\label{eq:checks:Tri233-path-relations}
 \begin{aligned}
 XY&=-Z^2, & [Z,X]&=XR,\\
 [Y,Z]&=RY, & [X,Y]&=ZR+RZ.
 \end{aligned}
\end{equation}
For example, $(a,b)=(1,1)$ gives
$Q_1P_1Q_1P_1+Q_1P_2Q_2P_1=Z^2+XY=0$.
The choices $(1,2)$ and $(2,1)$ give the second and third relations.
The choice $(2,2)$ gives $YX=-(Z+R)^2$, which combines with the first
relation and $R^2=0$ to give the fourth.
The $U(2)$ equations also give
$\operatorname{tr}X=\operatorname{tr}Y=\operatorname{tr}Z=0$.

\appparagraph{Impose gauge invariance at $B$ and $C$.}
The two groups $GL(B)\simeq GL(3,\C)$ and $GL(C)\simeq GL(3,\C)$
are the complexifications of the two $U(3)$ gauge groups.
We first look for polynomial expressions unchanged by both of these
groups, leaving the $U(2)$ component indices uncontracted for now.
For $g_B\in GL(B)$ and $g_C\in GL(C)$, the fields transform as
\[
 \begin{aligned}
 Q_a&\longmapsto g_BQ_ag_C^{-1}, &
 P_a&\longmapsto g_CP_ag_B^{-1},\\
 b&\longmapsto g_Bb, & \beta&\longmapsto\beta g_B^{-1}.
 \end{aligned}
\]
The $g_C$ factors cancel in each product $Q_aP_b$.
Thus $X,Y,Z,R$ all transform by conjugation at $B$:
$M\mapsto g_BMg_B^{-1}$.

A \emph{word} $w$ means an ordered product of these matrices, such as
$X$, $XZ$, $XZY$ or $XRY$. The empty word is $I_3$.
The order matters: we do not assume that the matrices commute.
The matrix $w$ itself need not be invariant, but the scalars
$\operatorname{tr}w$ and $\beta wb$ are unchanged by $g_B$ and $g_C$.
For example, choosing $w=XZ$ gives
\[
 \operatorname{tr}w=\operatorname{tr}(Q_1P_2Q_1P_1),\qquad
 \beta wb=\beta Q_1P_2Q_1P_1b.
\]
The trace closes all $B$ indices. In $\beta wb$, the column $b$ and row
$\beta$ close the two ends, so a row times a matrix times a column gives
a scalar. In the quiver this is a path from the flavour node back to
itself, read from right to left.

The Le Bruyn--Procesi theorem gives generators of these two forms,
using products of all four $Q_aP_b$ and $b\beta$~\cite{LeBruynProcesi,LopatinZubkov}.
After imposing the F-terms, $Q_2P_2=-Z-R$, so words in $X,Y,Z,R$ suffice.
The F-terms impose relations among these generators, without requiring
new types of invariant generators.
We have not yet imposed $U(2)$ invariance: that group mixes the component
labels on $Q_1,Q_2$ and $P_1,P_2$.
Since $\beta wb=\operatorname{tr}(wR)$, both forms can also be written
as traces of words in $X,Y,Z,R$ alone. We keep the notation $\beta wb$
because it makes the factorization below explicit.

We now show that the F-terms force every scalar of the second form to
vanish, for every ordered word $w$:
\begin{equation}\label{eq:checks:Tri233-framed-paths}
 \beta wb=0.
\end{equation}
For example, this includes $\beta Xb=0$, $\beta XZb=0$ and
$\beta XZYb=0$. It is a statement about these contracted polynomials,
not an assumption that $b$ or $\beta$ individually vanishes.

We use strong induction on the number $|w|$ of matrix factors in $w$.
The base case is $\beta b=0$ for the empty word, by the moment map
equations. For a word $w$ of length $N\geq1$, the induction hypothesis
gives $\beta sb=0$ for every word $s$ with $|s|<N$.

If $w$ contains $R$, write $w=uRv$. Then
$|u|+|v|=N-1$, so both $|u|<N$ and $|v|<N$.
Using $R=b\beta$ gives
\[
 \beta wb=\beta u(b\beta)vb=(\beta ub)(\beta vb)=0.
\]
The last equality follows from the induction hypothesis applied to $u$
and $v$. Either may be the empty word, in which case its scalar factor
is $\beta b=0$. The matrices $u,v$ themselves need not vanish:
it is the shorter scalar expressions $\beta ub$ and $\beta vb$ that vanish.
For example, the word of length three $w=XRY$ gives
\[
 \beta XRYb=\beta X(b\beta)Yb=(\beta Xb)(\beta Yb).
\]
Here $\beta Xb$ and $\beta Yb$ are cases of length one covered by the
induction hypothesis. It therefore remains to consider words of length $N$ in $X,Y,Z$. Swapping adjacent letters
using \eqref{eq:checks:Tri233-path-relations} inserts an $R=b\beta$.
Inside $\beta wb$, that splits the expression into two shorter paths,
which vanish by induction. Thus we may reorder the letters at this step.
The relation $XY=-Z^2$ then reduces the possibilities to
$X^aZ^c$, $Y^aZ^c$, and $Z^n$.

Write $f_w=\beta wb$. Expanding the following commutators, and discarding
only products of the shorter paths already shown to vanish, gives
\begin{equation}\label{eq:checks:Tri233-framing-induction}
 \begin{aligned}
 0=\operatorname{tr}[Z,X^aZ^c]&=a f_{X^aZ^c} &&(a>0),\\
 0=\operatorname{tr}[Z,Y^aZ^c]&=-a f_{Y^aZ^c} &&(a>0),\\
 0=\operatorname{tr}[X,YZ^{n-1}]&=(n+1)f_{Z^n} &&(n\geq1).
 \end{aligned}
\end{equation}
All three possibilities therefore vanish. A path containing $R$ already
splits into shorter paths, so this proves the claim for every $w$.

It follows that $R$ also vanishes inside every closed trace, since
$\operatorname{tr}(Rw)=\beta wb$. The commutator relations now let us
reorder $X,Y,Z$ inside any trace. This statement concerns traces; we do
not need the matrices themselves to commute.

\appparagraph{Keep track of the remaining $U(2)$ indices.}
The four paths $Q_aP_b$ form a $2\times2$ array of $3\times3$ blocks.
Its trace over the two block labels is $Q_1P_1+Q_2P_2=-R$.
Subtracting half this block trace from each diagonal block defines
\begin{equation}\label{eq:checks:Tri233-array}
 \begin{gathered}
 \begin{aligned}
 \mathcal A
 &=\begin{pmatrix}Q_1P_1&Q_1P_2\\Q_2P_1&Q_2P_2\end{pmatrix}
   +\frac12\begin{pmatrix}R&0\\0&R\end{pmatrix}\\[3pt]
 &=\begin{pmatrix}Z+R/2&X\\Y&-Z-R/2\end{pmatrix}
   =\sum_{i=1}^3 A_i\sigma_i,
 \end{aligned}
 \\[5pt]
 A_1=\frac{X+Y}{2},\qquad
 A_2=\frac{Y-X}{2\mathrm i},\qquad
 A_3=Z+\frac R2.
 \end{gathered}
\end{equation}
Here $\sigma_i$ are the Pauli matrices, and each $A_i$ is a $3\times3$ matrix built from the products $Q_aP_b$. The complexified $U(2)$ acts by
conjugation on the $2\times2$ array. Equivalently, it rotates the three
components $A_i$ as a vector of $SO(3,\C)$.

The F-terms give two useful relations:
\begin{equation}\label{eq:checks:Tri233-triplet-relations}
 \operatorname{tr}A_i=0,\qquad
 \sum_{i=1}^3 A_i^2
 =\frac{XY+YX}{2}+\left(Z+\frac R2\right)^2=0.
\end{equation}
The generators have already been reduced to traces of words in $X,Y,Z$,
since every trace containing $R$ vanishes. Inverting
\eqref{eq:checks:Tri233-array} gives
\[
 X=A_1-\mathrm iA_2,\qquad Y=A_1+\mathrm iA_2,\qquad Z=A_3-\frac R2.
\]
Substituting these expressions and dropping terms containing $R$ rewrites
every generator as a linear combination of traces of products of the $A_i$.
We denote these traces by
\begin{equation}\label{eq:checks:Tri233-generators}
 T_{i_1\cdots i_k}=\operatorname{tr}(A_{i_1}\cdots A_{i_k}),
 \qquad T_i=0.
\end{equation}
For example, $T_{13}=\operatorname{tr}(A_1A_3)$ and
$\operatorname{tr}(XZ)=T_{13}-\mathrm iT_{23}$.
The statement $T_i=0$ is just $\operatorname{tr}A_i=0$ from
\eqref{eq:checks:Tri233-triplet-relations}.
These tensors are symmetric: swapping adjacent factors introduces a
commutator whose terms contain $R$, so its contribution inside any trace
vanishes. For instance,
\[
 T_{123}-T_{213}
 =\operatorname{tr}([A_1,A_2]A_3)
 =\frac{1}{2\mathrm i}\operatorname{tr}\bigl((ZR+RZ)A_3\bigr)=0.
\]
Each index labels one of the three matrices $A_i$ and transforms under
the remaining $U(2)$ action.
To make a fully gauge invariant polynomial, all of these remaining
indices must be contracted. For $SO(3,\C)$ the available contractions
are pairings $\delta_{ij}$ and the antisymmetric tensor
$\epsilon_{ijk}$~\cite{LehrerZhangSO}. We check both.

\appparagraph{Every pairing vanishes.}
Pairing two indices within the same trace gives an insertion of
$\sum_iA_i^2$, which is zero. Pairing indices in two different traces
also gives zero. More explicitly, for any products $U,V$ of the $A_i$,
\begin{equation}\label{eq:checks:Tri233-pairings}
 \sum_{i=1}^3\operatorname{tr}(UA_i)
                 \operatorname{tr}(VA_i)=0.
\end{equation}
This is where the rank three matters. To see it, set
$U_0=U-\tfrac13\operatorname{tr}(U)I_3$ and use the Cayley--Hamilton identity for matrices of size three. Its part linear in $U_0$ and quadratic in
$A_i$, after multiplication by $V$ and taking the trace, reads
\begin{equation}\label{eq:checks:Tri233-CH}
 \begin{aligned}
 6\operatorname{tr}(U_0A_i^2V)
 ={}&\operatorname{tr}(A_i^2)\operatorname{tr}(U_0V)\\
 &+2\operatorname{tr}(U_0A_i)\operatorname{tr}(A_iV)
 +2\operatorname{tr}(U_0A_i^2)\operatorname{tr}V.
 \end{aligned}
\end{equation}
Reordering inside traces justifies the displayed form. Sum over $i$.
The left side and the first and last terms on the right vanish by
$\sum_iA_i^2=0$. The middle term is precisely twice
\eqref{eq:checks:Tri233-pairings}, since $\operatorname{tr}A_i=0$.
This proves the pairing identity for traces of any length.

\appparagraph{The antisymmetric contractions vanish too.}
Two epsilon tensors can be replaced by a sum of products of deltas.
Repeating this leaves only deltas, or one epsilon together with deltas.
Every term containing a delta vanishes by the pairings above.
With one epsilon and no delta, there are only three
indices to contract. Since $T_i=0$, the only remaining possibility is
$\epsilon_{ijk}T_{ijk}$. It vanishes because $T_{ijk}$ is symmetric.
Therefore every nonconstant invariant vanishes as a polynomial class in
the F-term ring. Only constants remain:
\begin{equation}\label{eq:checks:Tri233-ring}
 \C[\mathcal H_{\mathrm{Tri233}}]=\C,
 \qquad H_{H,\mathrm{Tri233}}(t)=1.
\end{equation}
The calculation uses the original chiral fields and their F-terms
throughout. The Higgs ring conclusion does not require identifying the
interacting Coulomb branch.

\section{Classification arguments}\label{app:classification}

\subsection{Unitary quivers leave only symmetric family}
\label{app:classification:unitary}\label{sm:ordinary}

We allow defining bifundamentals, fundamental flavours, and full adjoint,
symmetric or antisymmetric hypers. The following dimension and magnetic
arguments apply at arbitrary rank. A vanishing dimension count still
requires a separate Higgs ring check.

\appparagraph{Start with the dimension count.}
\label{sm:ord:reduction}
A point Higgs branch requires
\begin{equation}\label{sm:setup:dimension}
 D=n_h-\dim G_f\le0.
\end{equation}
where the smaller than zero occurs with incomplete Higgsings. 
For $U(n_i)$ nodes without tensor matter, write
$e_i=F_i-2n_i$. Here $f_i$ counts fundamental flavours, and $F_i$ adds
to $f_i$ the ranks of the neighboring gauge groups, with one contribution
for each bifundamental hypermultiplet.
An unframed connected unitary quiver has
\begin{equation}
 D=\frac12\sum_i n_i e_i+1.
 \label{eq:readable:unitary-count}
\end{equation}
The removed diagonal $U(1)$ gives the final $1$ which excludes unframed unitary quivers in which all nodes are good from having trivial $D$. With at least one fundamental flavour, this continuous kernel
is absent and the count instead becomes
\[
 D=\frac12\sum_i n_i e_i+\frac12\sum_i n_i f_i.
\]
For a quiver in which all nodes are good, the first term is nonnegative and the second is
positive, again excluding a point Higgs branch.

\paragraph{No ugly nodes} An ugly node has $e_i=-1$, but the Coulomb branch Hilbert series can still
converge. The 3d $\mathcal N=4$ Seiberg duality move replaces such a
$U(n)$ node by $U(n-1)$ with the same $2n-1$ effective flavours and one
free twisted hypermultiplet~\cite{GW,AsselCremonesi}. This can make other
nodes ugly, so the move is repeated. For a globally nonbad quiver, the
process terminates with free twisted hypers and a possibly empty good
quiver, since every step lowers the total gauge rank. Trivially acting
gauge factors are removed throughout. If a nonempty good unframed
unitary quiver remains, the count above gives $D\ge1$, so its Higgs
branch is of positive dimension. The original theory has the same Higgs
branch because the dualities preserve it. Good components with
fundamental flavours likewise have positive $D$. If no gauge
nodes remain, the theory reduces entirely to free twisted hypers,
with any finite quotient inherited from the original global form
retained. The same alternatives apply with several ugly nodes whenever
the full monopole sum converges. Several locally ugly nodes can also
belong to a globally bad quiver, so local excesses alone do not guarantee
convergence.

\appparagraph{Why a symmetric loop changes the answer.}
\label{sm:ord:tensors}
An adjoint loop leaves the diagonal $U(1)$ acting trivially and has
nonzero Higgs invariants, so it is excluded. A symmetric or antisymmetric
loop instead transforms with twice the central $U(1)$ charge. It removes
the continuous kernel, so there is no extra $+1$ in the dimension count.

The move at an ugly node described above applies to nodes without tensor matter. For a
$U(n)$ node with $n\ge2$ and $s$ nonzero symmetric or antisymmetric
loops, define its local excess by
$\Delta(1,0,\ldots,0)=1+e/2$, with the other nodes uncharged.
The charge with opposite signs at the same node obeys
\begin{equation}\label{eq:loop-opposite-charge}
 \Delta(1,-1,0,\ldots,0)=2+e-s.
\end{equation}
The vector and defining matter terms are twice their values at
$(1,0,\ldots,0)$. Each loop has one weight $m_1+m_2$. Evaluating the
$+1$ and $-1$ charges separately gives $\tfrac12+\tfrac12=1$ from this
weight. With both entries present it gives $\tfrac12|1-1|=0$,
accounting for the $-s$ correction. Hence $e=-1$ and $s\ge1$
give a nonpositive monopole. At $U(1)$ the nonzero symmetric loop
has charge two and already supplies the full local balance
contribution.

For a fully balanced quiver to have a convergent monopole sum, at most
one node can carry a symmetric or antisymmetric loop.
If two such nodes are connected by an ordinary path, that path supports
a nonzero monopole with $\Delta=0$, so the monopole sum diverges.
The same obstruction excludes a path from a node carrying such a loop
to an orthogonal or symplectic gauge node. Together with the exclusions of multiple loops at one node below,
this leaves unitary quivers with a single matter loop.

At $U(n_i)$, let $F_i$ be the sum of the ranks of its neighboring gauge
groups, counting one contribution for each ordinary bifundamental edge.
The matter loop itself is not included in $F_i$. A symmetric
loop contributes $n_i+1$ to the balance condition, whereas an
antisymmetric loop contributes $n_i-1$. Thus balance at each node reads
\begin{equation}
 F_i=
 \begin{cases}
 2n_i,&\text{no matter loop at node }i,\\
 n_i-1,&\text{a symmetric loop at node }i,\\
 n_i+1,&\text{an antisymmetric loop at node }i.
 \end{cases}
 \label{eq:readable:tensor-balance}
\end{equation}
For nonzero loop representations, these equations restrict the graph
obtained by deleting the matter loop to finite ADE type: the sum of neighboring ranks is at most twice the
node rank everywhere, and is strictly smaller at the node carrying the
loop~\cite[Sec.~5.4]{GW}. Solving the rank equations on these graphs leaves only an
$A$-type chain for a symmetric loop, with the loop at an endpoint.
Along the chain, the first line of~\eqref{eq:readable:tensor-balance}
makes the ranks successive multiples of the smallest rank. The symmetric
endpoint condition fixes that smallest rank to one. The result is
$U(1)-U(2)-\cdots-U(n)$ with a symmetric loop at $U(n)$: the family $S_n$.

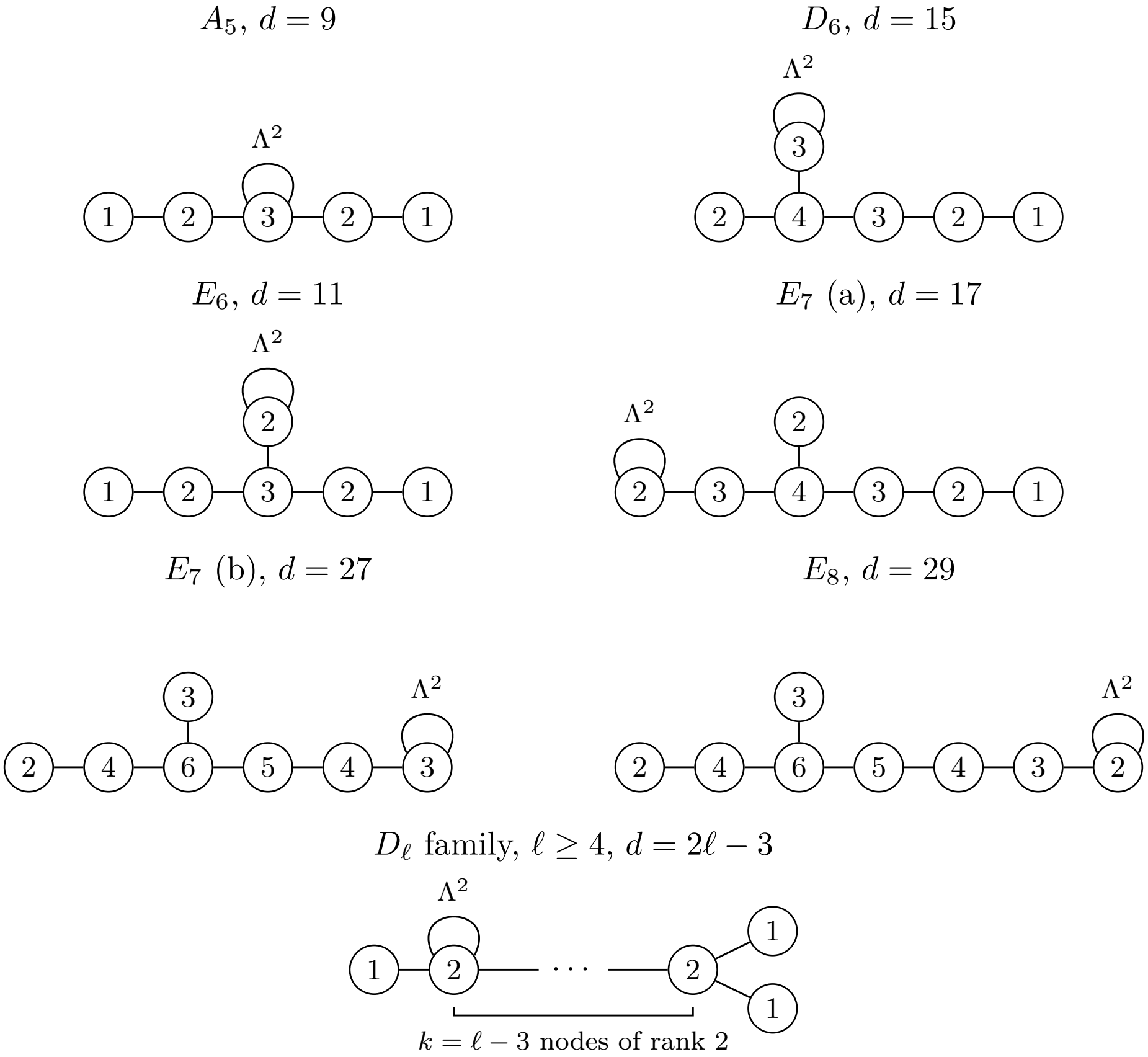
\begin{figure}[!htbp]
\centering
\begingroup
\tikzset{
 asnode/.style={circle,draw=black,fill=white,line width=.5pt,
   minimum size=5.2mm,inner sep=.3pt,font=\footnotesize},
 asedge/.style={draw=black,line width=.55pt},
 asdiagram/.style={x=.85cm,y=.75cm}
}
\newcommand{\asloop}[1]{\draw[asedge] (#1.145) .. controls +(-.28cm,.55cm)
 and +(.28cm,.55cm) .. node[pos=.5,above=1pt,font=\scriptsize]
 {$\Lambda^2$} (#1.35);}
\newcommand{\asbounds}{\path[use as bounding box] (-.45,-.48) rectangle (6.45,2.55);}
\begin{tabular}{@{}c@{\hspace{.65cm}}c@{}}
\small $A_5$, $d=9$ & \small $D_6$, $d=15$\\[-2pt]
\begin{tikzpicture}[asdiagram]
 \asbounds
 \foreach \x/\r in {1/1,2/2,3/3,4/2,5/1}
  \node[asnode] (a\x) at (\x,0) {$\r$};
 \foreach \a/\b in {1/2,2/3,3/4,4/5}
  \draw[asedge] (a\a)--(a\b);
 \asloop{a3}
\end{tikzpicture}
&
\begin{tikzpicture}[asdiagram]
 \asbounds
 \foreach \x/\r in {1/2,2/4,3/3,4/2,5/1}
  \node[asnode] (a\x) at (\x,0) {$\r$};
 \node[asnode] (b) at (2,1) {$3$};
 \foreach \a/\b in {1/2,2/3,3/4,4/5}
  \draw[asedge] (a\a)--(a\b);
 \draw[asedge] (a2)--(b);
 \asloop{b}
\end{tikzpicture}\\[1pt]
\small $E_6$, $d=11$ & \small $E_7$ (a), $d=17$\\[-2pt]
\begin{tikzpicture}[asdiagram]
 \asbounds
 \foreach \x/\r in {1/1,2/2,3/3,4/2,5/1}
  \node[asnode] (a\x) at (\x,0) {$\r$};
 \node[asnode] (b) at (3,1) {$2$};
 \foreach \a/\b in {1/2,2/3,3/4,4/5}
  \draw[asedge] (a\a)--(a\b);
 \draw[asedge] (a3)--(b);
 \asloop{b}
\end{tikzpicture}
&
\begin{tikzpicture}[asdiagram]
 \asbounds
 \foreach \x/\r in {0/2,1/3,2/4,3/3,4/2,5/1}
  \node[asnode] (a\x) at (\x,0) {$\r$};
 \node[asnode] (b) at (2,1) {$2$};
 \foreach \a/\b in {0/1,1/2,2/3,3/4,4/5}
  \draw[asedge] (a\a)--(a\b);
 \draw[asedge] (a2)--(b);
 \asloop{a0}
\end{tikzpicture}\\[1pt]
\small $E_7$ (b), $d=27$ & \small $E_8$, $d=29$\\[-2pt]
\begin{tikzpicture}[asdiagram]
 \asbounds
 \foreach \x/\r in {0/2,1/4,2/6,3/5,4/4,5/3}
  \node[asnode] (a\x) at (\x,0) {$\r$};
 \node[asnode] (b) at (2,1) {$3$};
 \foreach \a/\b in {0/1,1/2,2/3,3/4,4/5}
  \draw[asedge] (a\a)--(a\b);
 \draw[asedge] (a2)--(b);
 \asloop{a5}
\end{tikzpicture}
&
\begin{tikzpicture}[asdiagram]
 \asbounds
 \foreach \x/\r in {0/2,1/4,2/6,3/5,4/4,5/3,6/2}
  \node[asnode] (a\x) at (\x,0) {$\r$};
 \node[asnode] (b) at (2,1) {$3$};
 \foreach \a/\b in {0/1,1/2,2/3,3/4,4/5,5/6}
  \draw[asedge] (a\a)--(a\b);
 \draw[asedge] (a2)--(b);
 \asloop{a6}
\end{tikzpicture}\\[1pt]
\multicolumn{2}{c}{\small $D_\ell$ family, $\ell\ge4$, $d=2\ell-3$}\\[-1pt]
\multicolumn{2}{c}{\begin{tikzpicture}[asdiagram]
 \node[asnode] (leaf) at (-1,0) {$1$};
 \node[asnode] (first) at (0,0) {$2$};
 \node[font=\small] (dots) at (1.5,0) {$\cdots$};
 \node[asnode] (last) at (3,0) {$2$};
 \node[asnode] (up) at (4,.55) {$1$};
 \node[asnode] (down) at (4,-.55) {$1$};
 \draw[asedge] (leaf)--(first)--(dots);
 \draw[asedge] (dots)--(last)--(up);
 \draw[asedge] (last)--(down);
 \asloop{first}
 \draw[asedge] (0,-.53)--(0,-.65)--(3,-.65)--(3,-.53);
 \node[font=\scriptsize,below=1pt] at (1.5,-.65)
  {$k=\ell-3\text{ nodes of rank }2$};
\end{tikzpicture}}
\end{tabular}
\endgroup
\caption{The six isolated quivers with antisymmetric loops and the $D_\ell$
family with free faithful Coulomb branch $\mathbb H^d$.
A circle labelled $r$ denotes $U(r)$; each line is a full bifundamental,
and $\Lambda^2$ marks one full antisymmetric hypermultiplet.
The ADE labels describe the graph, not the gauge groups.
For $\ell=4$, the two displayed endpoints of rank two coincide: one $U(2)$
node carries the loop and has three $U(1)$ leaves.}
\label{fig:antisymmetric-free-quivers}
\end{figure}

For an antisymmetric loop, the solutions with positive integer ranks that pass
the monopole test consist of six isolated quivers and one $D_\ell$
family, $\ell\ge4$, drawn in Figure~\ref{fig:antisymmetric-free-quivers}.
Every other choice has a nonpositive monopole.
For each surviving choice, the faithful magnetic lattice gives enough
operators of degree one to account for the entire Coulomb branch as free
twisted hypers. The matter kernel is diagonal $\mathbb Z_2$: quotienting
the product gauge group by this kernel gives $\mathbb H^d$, while keeping
the unquotiented product gives $\mathbb H^d/\mathbb Z_2$, with the
antipodal action. For $D_\ell$, $d=2\ell-3$ and the count at degree one is
$4\ell-6=2d$.

Other excluded loop choices have explicit nonzero Higgs invariants:
a quadratic invariant for a full hyper in a real representation, a
determinant for an $SU(n)$ symmetric, and a Pfaffian for an $SU(n)$ antisymmetric with even $n$. Multiple copies of the same matter loop have mixed meson
invariants. A symmetric and an antisymmetric loop at the same unitary
node admit a common block of dimension two on which the moment map vanishes.
Singlets at low rank
and representations equivalent to ordinary flavours are treated as such.

For $S_n$, splitting positive and negative charges gives a positive
$A_{2n}$ quadratic form, establishing convergence for the product gauge
group. The faithful quotient also converges: any added half-integer
magnetic charge $m$ doubles to an integer charge $2m$, with
$\Delta(m)=\tfrac12\Delta(2m)>0$. Appendix~\ref{app:checks:S2} gives
the Higgs ring argument for the family.

\appparagraph{Special unitary nodes add no new family.}
\label{sm:ord:su}
Each ordinary full bifundamental supplies a scalar meson $\tr(PQ)$.
A connected component with $u$ unitary and $s$ special unitary nodes
has at least $u+s-1$ such mesons. Only the unitary nodes impose scalar
moment map relations, at most $u$, so $s\ge2$ leaves a nonzero quadratic
Higgs invariant. Extra edges, flavours, matter loops and orthosymplectic
attachments likewise leave an invariant when $s=1$. An $SO(2)$
attachment supplies two mesons, of which its moment map removes only
the difference.

Thus $H_H=1$ leaves only an unframed tree with one $SU(N)$ node and no
matter loops. The isomorphism $SU(N)/\mathbb Z_N\simeq U(N)/U(1)$
extends to the full quiver with diagonal quotients~\cite[Sec.~2.6.2]{Lattices}. Up to a finite
quotient, we may therefore replace $SU(N)$ by $U(N)$ and remove the
overall diagonal $U(1)$, obtaining an unframed unitary quiver with the
same Higgs branch. Our classification then applies: among convergent
theories, the Higgs branch is nontrivial (unless it is a free theory).
Restoring the original product group can at most turn a free Coulomb
branch into a discrete quotient. These are already excluded, so no new
family is obtained.

\subsection{Mixed quivers in section 3 leaves chain quivers and star quivers}
\label{app:classification:mixed}\label{sm:ord:cores}

Write $C_r=USp(2r)$, $D_r=SO(2r)$ and $B_r=SO(2r+1)$.
Bonds between orthogonal and symplectic nodes carry half hypers, while unitary bonds
are full. Connected mixed quivers have no continuous matter kernel.
The remaining diagonal $\mathbb Z_2$ or trivial kernel affects the
magnetic lattice, not the Higgs dimension count.

\appparagraph{Balance is necessary}
For $SO(d_i)$ and $USp(d_i)$ nodes without tensor matter, respectively, set
$e_i=F_i-d_i+1$ and $e_i=F_i-d_i-1$. Here $F_i$ counts full fundamental
equivalents, so a neighbour joined by a half hyper contributes half its defining
dimension. A monopole with magnetic charge $m_i=(1,0,\ldots,0)$ at this
node and zero magnetic charge at every other node has $\Delta=1+e_i$.
Integral excesses make every underbalanced orthosymplectic node bad.
Remove ugly unitary nodes as above. Extending the orthosymplectic count of~\cite{Zhong} to mixed quivers gives
\begin{equation}
 D=\frac12\sum_{U/SU}n_i e_i+
   \frac12\sum_{SO/USp}d_i e_i+S+\frac12h_f+c.
 \label{sm:ord:count}
\end{equation}
Here the $U/SU$ excess is $F_i-2n_i$, $S$ counts genuine $SU$ factors (which excludes $SU(2)=USp(2)$),
$h_f$ is the quaternionic dimension of fundamental flavour matter and $c$ the removed
continuous kernel dimension. For mixed quivers (meanings containing classical groups beyond unitary groups) $c=0$ and using the above arguments that $SU$ nodes lead to postivie Higgs dimension means we also have $S=0$. All excesses are nonnegative and $h_f\ge0$, so $D\ge0$. A point Higgs branch requires $D\le0$. Hence for $D=0$ every
nonnegative term in the count must vanish i.e all remaining nodes are
balanced and there are no fundamental flavours.

\appparagraph{Monopoles and auxiliary graphs.}
To rule out a quiver, it is enough to find one nonzero magnetic charge
with $\Delta\le0$. For the tests below, choose magnetic charge vectors
whose components are $0,+1,-1$. At a $U(n)$ node, the vector is
$m=(m_1,\ldots,m_n)$. Let $p_+$ and $p_-$ count its $+1$ and $-1$
components, so $p_++p_-\le n$. For example, at $U(3)$ the charge
$m=(1,0,-1)$ gives $p_+=p_-=1$. At an orthogonal or symplectic node,
take $p$ components equal to $1$ and the rest zero, with
$p\le\operatorname{rank}G$.

We use an \textbf{auxiliary graph} to organize the monopole formula for
mixed quivers, following the charge decomposition of Gaiotto and
Witten~\cite{GW}.
Replace each unitary node by $+$ and $-$ copies in this graph.
Unitary bonds connect matching signs. A bond between a unitary node and
an orthosymplectic node connects both copies to the orthosymplectic node. On this graph,
balance reduces the monopole formula to
\begin{equation}
 \Delta=q(p)=\sum_vp_v^2-\sum_{v-w}p_vp_w.
 \label{sm:ord:layers}
\end{equation}
Here $v$ runs over vertices of the auxiliary graph, and $v-w$ over edges
joining $v$ and $w$, each counted once with its bond multiplicity.
A full orthosymplectic bond contributes twice. For arbitrary charges, the same counts at
successive absolute charge values give nested patterns. Their $q(p)$
contributions add with positive weights.

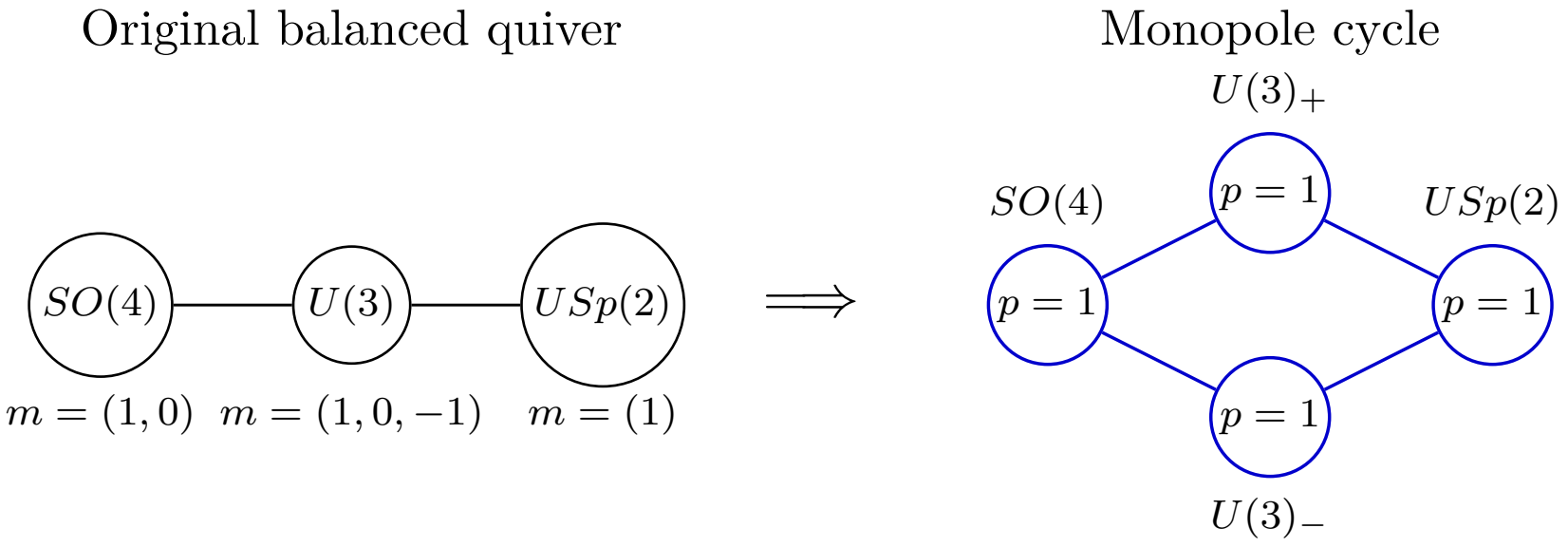
\begin{figure}[H]
\centering
\begin{tikzpicture}[
 x=1cm,y=1cm,
 every node/.style={font=\scriptsize,text=black},
 gauge/.style={circle,draw=black,fill=white,line width=.5pt,
   minimum size=8mm,inner sep=1.5pt},
 count/.style={circle,draw=blue!80!black,fill=white,line width=.65pt,
   minimum size=7mm,inner sep=1pt},
 bond/.style={draw=black,line width=.55pt},
 auxiliarybond/.style={draw=blue!80!black,line width=.65pt}
]
 \node[font=\small] at (1.75,1.9) {Original balanced quiver};
 \node[gauge] (ol) at (0,0) {$SO(4)$};
 \node[gauge] (ul) at (1.75,0) {$U(3)$};
 \node[gauge] (sl) at (3.5,0) {$USp(2)$};
 \draw[bond] (ol)--(ul)--(sl);
 \node at (0,-.76) {$m=(1,0)$};
 \node at (1.75,-.76) {$m=(1,0,-1)$};
 \node at (3.5,-.76) {$m=(1)$};
 \node[font=\large] at (4.95,0) {$\Longrightarrow$};

 \node[font=\small] at (8.15,1.9) {Monopole cycle};
 \node[count,label=above:{$SO(4)$}] (or) at (6.6,0) {$p=1$};
 \node[count,label=above:{$U(3)_+$}] (up) at (8.15,.78) {$p=1$};
 \node[count,label=below:{$U(3)_-$}] (um) at (8.15,-.78) {$p=1$};
 \node[count,label=above:{$USp(2)$}] (sr) at (9.7,0) {$p=1$};
 \draw[auxiliarybond] (or)--(up)--(sr)--(um)--(or);
\end{tikzpicture}
\caption{Left: the balanced quiver, with full bifundamental hypers on
both bonds. Right: the corresponding monopole cycle in the auxiliary
graph (blue), not a quiver gauge theory. The displayed magnetic charge gives $p=1$ at all four
vertices on the right, so $\Delta=q(p)=4-4=0$, excluding the theory.}
\label{fig:mixed-cycle-example}
\end{figure}

A \emph{monopole cycle} is a closed loop in this auxiliary graph; it need
not be a loop in the original quiver. Putting $p=1$ around a monopole
cycle and zero elsewhere gives $\Delta=q(p)=0$, since it has equal
numbers of vertices and edges. Such a cycle arises when two
orthosymplectic nodes attach to one connected unitary component, even
if the original quiver is a linear chain. For example, the balanced
$SO(4)-U(3)-USp(2)$ chain in Figure~\ref{fig:mixed-cycle-example}
gives a monopole cycle with four vertices. The displayed nonzero magnetic
charge therefore excludes this quiver.

\begin{figure}[H]
\centering
\begin{tikzpicture}[
 x=1cm,y=1cm,
 every node/.style={font=\scriptsize,text=black},
 gauge/.style={circle,draw=black,fill=white,line width=.5pt,
   minimum size=8mm,inner sep=1.5pt},
 count/.style={circle,draw=blue!80!black,fill=white,line width=.65pt,
   minimum size=7mm,inner sep=1pt},
 bond/.style={draw=black,line width=.55pt},
 auxiliarybond/.style={draw=blue!80!black,line width=.65pt}
]
 \node[font=\small] at (1.8,2.55) {Original balanced quiver};
 \node[gauge] (oa) at (0,0) {$SO(3)_a$};
 \node[gauge] (sp) at (1.8,0) {$USp(4)$};
 \node[gauge] (ob) at (3.6,0) {$SO(3)_b$};
 \node[gauge] (u) at (1.8,1.3) {$U(2)$};
 \draw[bond] (oa)--(sp)--(ob);
 \draw[bond] (u)--(sp);
 \node at (0,-.72) {$m=(1)$};
 \node at (1.8,-.72) {$m=(1,1)$};
 \node at (3.6,-.72) {$m=(1)$};
 \node at (1.8,2.0) {$m=(1,-1)$};
 \node[font=\large] at (4.95,0) {$\Longrightarrow$};

 \node[font=\small] at (8.15,2.55) {Auxiliary graph: four-arm junction};
 \node[count,label=above:{$SO(3)_a$}] (oar) at (6.6,0) {$p=1$};
 \node[count,label=below right:{$USp(4)$}] (spr) at (8.15,0) {$p=2$};
 \node[count,label=above:{$SO(3)_b$}] (obr) at (9.7,0) {$p=1$};
 \node[count,label=above:{$U(2)_+$}] (up) at (8.15,1.3) {$p=1$};
 \node[count,label=below:{$U(2)_-$}] (um) at (8.15,-1.3) {$p=1$};
 \draw[auxiliarybond] (oar)--(spr)--(obr);
 \draw[auxiliarybond] (up)--(spr)--(um);
\end{tikzpicture}
\caption{A unitary tail attached inside an orthosymplectic chain.
Left: the balanced gauge quiver, with a full hyper on the $U(2)-USp(4)$
bond and a half hyper on each $USp(4)-SO(3)$ bond. Right: the auxiliary
graph (blue), not a quiver. The displayed nonzero magnetic charge
gives $\Delta=q(p)=2^2+4\cdot1^2-4\cdot(2\cdot1)=0$.}
\label{fig:mixed-affine-d-example}
\end{figure}
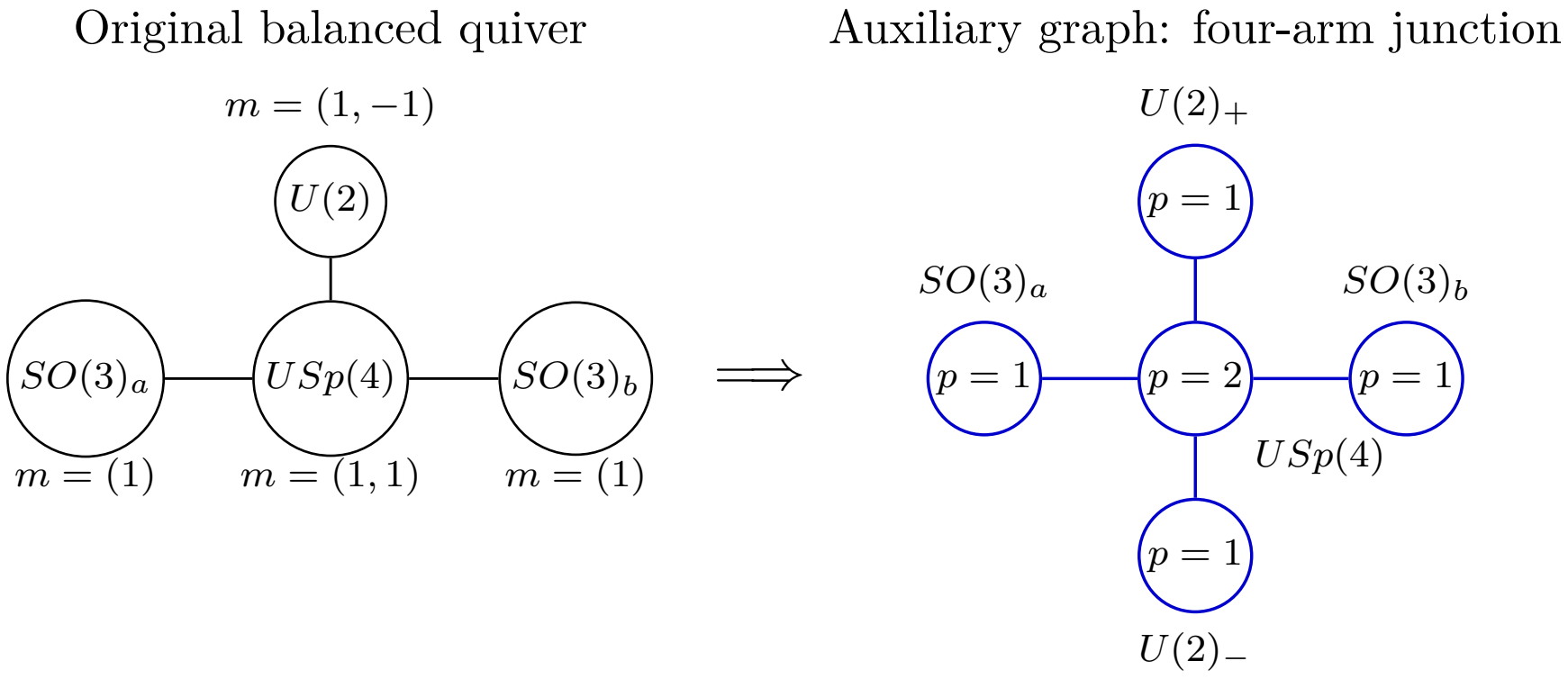

\Needspace{12\baselineskip}
A \emph{junction with four arms} in the auxiliary graph also gives a monopole
with $\Delta=0$: put $p=2$ at the centre, $p=1$ at its four neighbours and zero
elsewhere, so $\Delta=4+4-8=0$. Here $p=2$ means two components of the
chosen sign, for example $(1,1,0,\ldots,0)$. The charge must obey the
rank bounds above; in particular, $p=2$ cannot be used at a node of rank one. For example,
Figure~\ref{fig:mixed-affine-d-example} shows the balanced quiver obtained
by attaching a $U(2)$ tail to the middle node of the
$SO(3)-USp(4)-SO(3)$ chain.
The two $U(2)$ charge copies and the two $SO(3)$ neighbours then form
four arms around $USp(4)$. The displayed nonzero charge again has
$\Delta=0$ and excludes the quiver. 

The junction test also extends to two branching vertices joined by a
path: put $p=2$ along that path and $p=1$ on the four outer arms,
provided these occupations fit the ranks. Repeated bonds and full
orthosymplectic bonds between nodes of the same type also have nonpositive tests. Together
with the separate balance checks at low rank, these tests show that
requiring $\Delta(m)>0$ for every $m\ne0$ leaves only chains and single
stars with three arms, apart from free theories and their finite quotients.

\Needspace{10\baselineskip}
\appparagraph{Chains.}
The preceding restrictions leave a mixed chain with one unitary component
followed by an orthosymplectic component. Such a chain begins with $U(a)-U(2a)-\cdots-U(ka)$, where $a$ is the
rank at its unitary endpoint and $k$ counts the unitary nodes. This follows
from endpoint balance and $2n_i=n_{i-1}+n_{i+1}$ along the unitary segment,
where $n_i$ denotes the rank of its $i$th node. In particular, $a=1$ gives
the familiar $U(1)-U(2)-\cdots-U(k)$ chain.
Let $\ell$ count the following orthosymplectic nodes, with
$\varepsilon=1$ for an orthogonal first attachment and $-1$ for a
symplectic one. Balance at the opposite endpoint gives
\begin{equation}
 a[k+1-(k-1)\ell]=
 \begin{cases}
 \varepsilon(\ell+1),&\ell\text{ odd},\\
 \varepsilon\ell,&\ell\text{ even}.
 \end{cases}
 \label{sm:ord:chainarithmetic}
\end{equation}
Solving this equation with positive integer gauge ranks leaves the retained families
\begin{equation}
 \begin{aligned}
 Q_N&:U(1)-\cdots-U(N-1)-SO(N),&&N\ge3,\\
 R_n&:U(n)-D_n-C_{n-1}-D_{n-1}-\cdots-C_1-D_1,&&n\ge2,\\
 \mathcal E&:U(2)-U(4)-D_3-C_1.
 \end{aligned}
 \label{eq:readable:mixed-chains}
\end{equation}
The other solutions, with a symplectic endpoint, are bad or free quotients.
This endpoint equation covers every chain length.
Pure orthosymplectic chains cannot satisfy both endpoint equations at positive ranks.

\appparagraph{Stars with three arms.}
The preceding monopole tests exclude genuinely mixed stars with an
orthosymplectic centre. Here a $U(1)$ leaf attached to $USp(2)$ can be
written as an $SO(2)$ leaf; these equivalent descriptions are included
among the purely orthosymplectic stars. For a star with a unitary centre,
the balanced solutions that pass the monopole tests have free Coulomb
branches up to finite quotients. They are therefore excluded by our
criteria, leaving purely orthosymplectic stars.

First take a symplectic centre $C_R=USp(2R)$. Let $L_i$ count the gauge nodes on arm $i$, excluding
the centre, and set $p_i=L_i+1$. Balance along each arm fixes its ranks
once $R$ and $L_i$ are given. Imposing balance at the outer endpoints
then reduces the central balance equation to
\begin{equation}
 \sum_{p_i\ \mathrm{odd}}\frac1{p_i}
 +\frac{2R}{2R+1}\sum_{p_i\ \mathrm{even}}\frac1{p_i}=1.
 \label{eq:readable:star-lengths}
\end{equation}
The candidate triples of arm lengths $(p_1,p_2,p_3)$, up to permutation, are
$(2,2,m)$ with $m\ge2$,
$(2,3,3)$, $(2,3,4)$, $(2,3,5)$ and $(3,3,3)$. The $(2,3,3)$ case has
$R=1$ and two empty $USp(0)$ endpoints. Omitting them gives the previously discussed $(2,2,2)$ star: $USp(2)$ joined to three $SO(2)$ leaves.
It therefore adds no new theory. The $(3,3,3)$ solutions with positive
rank at every node admit a nonzero monopole with $\Delta=0$ and are
excluded. The solutions with positive ranks that remain
after removing the free cases are $P_R$ for $R\ge2$ and the classical quivers on the $E_7$ and $E_8$ graphs in Section~\ref{sm:main:mixed}.
The same endpoint calculation treats orthogonal centres. An $SO(2r)$
centre gives only additional free quotients after the monopole tests;
an $SO(2r+1)$ centre gives a nonzero monopole with $\Delta=0$.

For a purely orthosymplectic star with $k\ge4$ arms, the auxiliary graph
is the original graph. Put $p=2$ at the centre, $p=1$ at all $k$
neighbouring nodes, and zero farther along the arms. Then
\[
 \Delta=4+k-2k=4-k\le0.
\]
Thus four arms give $\Delta=0$, five give $\Delta=-1$, and every
additional arm lowers $\Delta$ by one.

\label{sm:ord:theorem}
The possible interacting ordinary classical building blocks are
$S_n$, $Q_N$, $R_n$, $P_R$, the isolated mixed chain, and the two classical quivers on exceptional graphs.

\Needspace{8\baselineskip}
\subsection{Section 4: full trifundamentals}
\label{app:classification:full}
\label{sm:full}

\appparagraph{Keeping track of central phases.}
\label{sm:full:phase}
A full tensor has fields $Q\in R$ and $P\in R^*$.
For a lone $U(a)\times U(b)\times U(c)$ trifundamental, the centre acts
on $Q$ through $z_a z_b z_c$, leaving two ineffective $U(1)$ factors.
Separate ordinary tails preserve these phases. A flavour fixes the
phase of its ordinary connected component, so two flavours on one
tail do not fix two independent phases. Examples are given in
Appendix~\ref{app:trifundamental-kernels}.

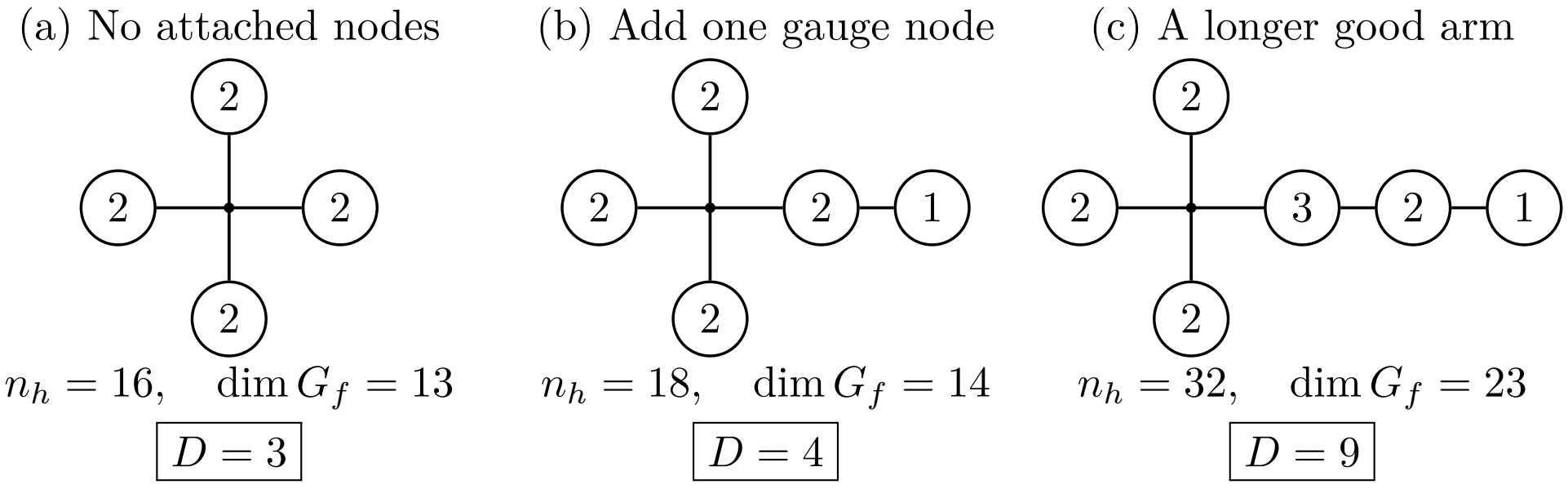
\begin{figure}[H]
\centering
\begingroup
\tikzset{
 qfnode/.style={circle,draw=black,fill=white,line width=.65pt,
   minimum size=6mm,inner sep=.4pt,font=\small},
 qfbond/.style={draw=black,line width=.7pt},
 qftext/.style={font=\small,text=black,align=center}
}
\newcommand{\qfcore}[2]{\coordinate(h)at(#1,0);
 \node[qfnode](u)at(#1,.9){$2$};
 \node[qfnode](l)at({#1-.9},0){$2$};
 \node[qfnode](d)at(#1,-.9){$2$};
 \node[qfnode](r)at({#1+.9},0){$#2$};
 \foreach \n in {u,l,d,r}\draw[qfbond](h)--(\n);
 \fill[black](h)circle(1.2pt);}
\newcommand{\qfbounds}{\path[use as bounding box](-1.3,-2.35)rectangle(2.9,1.65);}
\begin{tabular}{@{}c@{\hspace{.15cm}}c@{\hspace{.15cm}}c@{}}
\begin{tikzpicture}[x=1cm,y=1cm]
 \qfbounds
 \node[qftext]at(.8,1.45){(a) No attached nodes};
 \qfcore{.8}{2}
 \node[qftext]at(.8,-1.75)
   {$n_h=16,\quad\dim G_f=13$\\[3pt]$\boxed{D=3}$};
\end{tikzpicture}
&
\begin{tikzpicture}[x=1cm,y=1cm]
 \qfbounds
 \node[qftext]at(.8,1.45){(b) Add one gauge node};
 \qfcore{.35}{2}
 \node[qfnode](e)at(2.15,0){$1$};
 \draw[qfbond](r)--(e);
 \node[qftext]at(.8,-1.75)
   {$n_h=18,\quad\dim G_f=14$\\[3pt]$\boxed{D=4}$};
\end{tikzpicture}
&
\begin{tikzpicture}[x=1cm,y=1cm]
 \qfbounds
 \node[qftext]at(.8,1.45){(c) A longer good arm};
 \qfcore{-.1}{3}
 \node[qfnode](e)at(1.7,0){$2$};
 \node[qfnode](f)at(2.6,0){$1$};
 \draw[qfbond](r)--(e)--(f);
 \node[qftext]at(.8,-1.75)
   {$n_h=32,\quad\dim G_f=23$\\[3pt]$\boxed{D=9}$};
\end{tikzpicture}
\end{tabular}
\endgroup
\caption{A full quadrifundamental with increasingly extended arms.
A circle labelled $n$ denotes $U(n)$. The four lines meeting at the
central dot represent one full quadrifundamental; the other lines
are ordinary full bifundamentals. Every gauge node is good. All
three quivers retain three redundant $U(1)$ factors, removed in the
displayed gauge dimensions. Each positive $D$ excludes a point Higgs branch.}
\label{fig:quadrifundamental-arms}
\end{figure}

\appparagraph{Excluding higher fundamentals with four or more nonabelian factors.}
\label{sm:full:local-exclusions}
Start with the smallest full quadrifundamental, with four $U(2)$
gauge nodes, as in Figure~\ref{fig:quadrifundamental-arms}(a).
Throughout this argument every node is good: a $U(n)$ node must see
at least $2n$ effective fundamental flavours. Here each $U(2)$ sees
$2\cdot2\cdot2=8$ flavours, so all four nodes are good.

The hypermultiplet contributes $2^4=16$ to $n_h$ and the four gauge
nodes contribute $4\cdot2^2=16$ to the gauge dimension. Of their four
overall $U(1)$ phases, the three independent combinations whose
product is one act trivially on the matter. Removing them gives
\begin{equation}
 D=n_h-\dim G_f=16-(16-3)=3.
 \label{app:classification:higher-full-count}
\end{equation}
A point Higgs branch requires $D\le0$, so even this smallest example
is excluded.

The extra nodes on the right in panels (b) and (c) form an
\emph{arm}: gauge nodes joined in a chain by ordinary bifundamentals.
In (b), attaching one $U(1)$ adds two matter dimensions and one gauge
dimension, raising $D$ from $3$ to $4$. In (c), raise the rank of the quadrifundamental on the right from two to three and extend its arm to
$U(3)$--$U(2)$--$U(1)$.
The new $U(2)$ sees $3+1=4$ flavours and the final $U(1)$ sees two,
so both are balanced. The $U(3)$ sees $8+2=10$ flavours and is also
good. The count is now $D=(24+6+2)-(26-3)=9$.

The reason attached arms cannot repair the exclusion is that keeping
their nodes good requires enough matter to offset their added gauge
dimensions. Allowing an arm to branch does not change this conclusion.
Increasing a gauge rank while keeping the enlarged node good also
increases $D$. More generally, a full higher fundamental with
$k\ge4$ unitary factors and separate good ordinary arms satisfies
$D\ge2^k-3k-1>0$: the smallest quintifundamental already has $D=16$.

Finally, extra fundamental flavours at existing nodes and ordinary
bifundamentals between different arms add matter without adding
gauge nodes. They cannot lower $D$. Thus neither longer good
arms nor extra matter can restore a point Higgs branch. We can now
turn to trifundamentals.

\appparagraph{Trifundamentals: which ranks can survive?}
Consider one full unitary trifundamental with separate ordinary arms
and all nodes good.

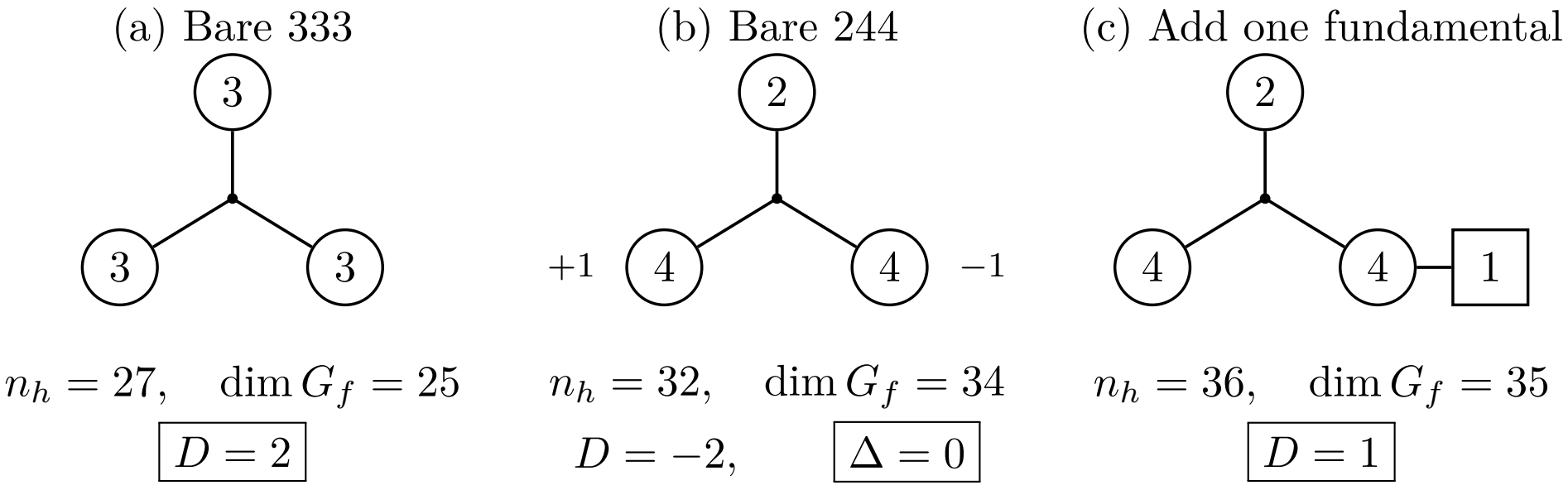
\begin{figure}[H]
\centering
\begingroup
\tikzset{
 tfnode/.style={circle,draw=black,fill=white,line width=.65pt,
   minimum size=6mm,inner sep=.4pt,font=\small},
 tfflavour/.style={rectangle,draw=black,fill=white,line width=.65pt,
   minimum size=6mm,inner sep=.4pt,font=\small},
 tfbond/.style={draw=black,line width=.7pt},
 tftext/.style={font=\small,text=black,align=center}}
\newcommand{\tfcore}[4]{\coordinate(h)at(#1,.1);
 \node[tfnode](a)at(#1,.95){$#2$};
 \node[tfnode](b)at({#1-.9},-.45){$#3$};
 \node[tfnode](c)at({#1+.9},-.45){$#4$};
 \foreach \n in {a,b,c}\draw[tfbond](h)--(\n);
 \fill[black](h)circle(1.2pt);}
\newcommand{\tfbounds}{\path[use as bounding box](-1.3,-2.35)rectangle(2.9,1.65);}
\begin{tabular}{@{}c@{\hspace{.15cm}}c@{\hspace{.15cm}}c@{}}
\begin{tikzpicture}[x=1cm,y=1cm]
 \tfbounds
 \node[tftext]at(.8,1.45){(a) Bare $333$};
 \tfcore{.8}{3}{3}{3}
 \node[tftext]at(.8,-1.7)
  {$n_h=27,\quad\dim G_f=25$\\[3pt]$\boxed{D=2}$};
\end{tikzpicture}
&
\begin{tikzpicture}[x=1cm,y=1cm]
 \tfbounds
 \node[tftext]at(.8,1.45){(b) Bare $244$};
 \tfcore{.8}{2}{4}{4}
 \node[font=\scriptsize,left=3pt]at(b.west){$+1$};
 \node[font=\scriptsize,right=3pt]at(c.east){$-1$};
 \node[tftext]at(.8,-1.7)
  {$n_h=32,\quad\dim G_f=34$\\[3pt]
   $D=-2,\qquad\boxed{\Delta=0}$};
\end{tikzpicture}
&
\begin{tikzpicture}[x=1cm,y=1cm]
 \tfbounds
 \node[tftext]at(.8,1.45){(c) Add one fundamental};
 \tfcore{.35}{2}{4}{4}
 \node[tfflavour](f)at(2.15,-.45){$1$};
 \draw[tfbond](c)--(f);
 \node[tftext]at(.8,-1.7)
  {$n_h=36,\quad\dim G_f=35$\\[3pt]$\boxed{D=1}$};
\end{tikzpicture}
\end{tabular}
\endgroup
\caption{Two ways to exclude a trifundamental. Circles denote $U(n)$,
the square denotes one fundamental flavour, and the junction with three legs
denotes one full trifundamental. The $333$ count is already positive.
For bare $244$, the signs mark magnetic charges $(1,0,0,0)$ and
$(-1,0,0,0)$, with zero charge at $U(2)$; their monopole has
$\Delta=0$. Adding the least costly matter on a $U(4)$ node already
makes $D$ positive; replacing the square by a $U(1)$ gauge circle
leaves this count unchanged. The gauge dimensions shown are $\dim G_f$.}
\label{fig:trifundamental-exclusions}
\end{figure}

The smallest trifundamental, $222$, has $D=8-(12-2)=-2$, so the
dimension count does not exclude it. By contrast, bare $333$ has
$D=27-(27-2)=2$, as shown in Figure~\ref{fig:trifundamental-exclusions}(a).
The same count for good nodes excludes all ordered ranks $(a,b,c)$ with
$a\ge3$. At least one rank must therefore be two. For the bare tensor
on $U(2)\times U(b)\times U(c)$ with $2\le b\le c$, set $d=c-b$.
The $U(1)^2$ matter kernel gives
\[
 D_{\rm bare}=2bc-(4+b^2+c^2-2)=-d^2-2.
\]

For an ordinary arm rooted at $U(r)$, let $F_r^{\rm add}$ count the
effective flavours supplied to the root by its attachments, and let
$h_f$ be the quaternionic dimension of its fundamental matter, including
flavours at the root. The increase $A_r$ in $n_h-\dim G$ from the arm
is
\[
 A_r=\frac12\left(rF_r^{\rm add}+h_f+
                    \sum_{i\ {\rm added}} n_i e_i\right),
 \qquad e_i=F_i-2n_i.
\]
Each bifundamental contributes at both ends to the weighted flavour
count, and each fundamental contributes only at its gauge node.
Goodness gives $e_i\ge0$ at every added node.

The $U(c)$ leg sees $2b$ effective flavours from the tensor, so goodness
requires $F_c^{\rm add}\ge2d$. Its arm therefore costs at least
$cd+h_f/2$ before accounting for the kernel. If the arm carries a
fundamental, then $h_f\ge1$, and integrality gives $A_c\ge cd+1$.
Framing fixes the common phase of the arm, which lifts at most one
kernel direction. The net cost in $D$ is thus at least $cd$.
The same estimate on the other two arms gives nonnegative net costs.

Combining the bare count and the attachment costs yields
\begin{equation}
 D\ge D_{\rm bare}+cd=b(c-b)-2.
 \label{app:classification:full-bound}
\end{equation}
A point Higgs branch requires $D\le0$, so $bd\le2$. When $d>0$,
this forces $b=2$ and $d=1$, giving $223$. The case $d=0$ leaves
the equal rank family $(2,b,b)$ for the monopole test below.

Every bare $(2,b,b)$ has $D=-2$, but its two $U(b)$ nodes support
opposite magnetic charges $(1,0,\ldots,0)$ and $(-1,0,\ldots,0)$.
With all other charges zero, their monopole dimension is
\[
 \Delta=\underbrace{2(b-1)}_{\text{trifundamental}}
       -\underbrace{2(b-1)}_{\text{gauge vectors}}=0.
\]
This makes the Coulomb monopole series diverge. At least one $U(b)$
node therefore needs extra matter; attaching matter only to $U(2)$
does not change this charge.

The shortest ordinary arm is a single $U(1)$ gauge node joined to
$U(b)$. It adds $b$ matter dimensions and one gauge dimension, raising
$D$ by $b-1$. A single fundamental on $U(b)$ gives the same increase:
it adds $b$ matter dimensions and makes one previously trivial gauge
phase act, increasing $\dim G_f$ by one.
Any longer good ordinary arm costs at least as much. Hence either
attachment gives $D\ge-2+(b-1)=b-3$. For $b=4$,
Figure~\ref{fig:trifundamental-exclusions}(c) gives $D=1$, whether
the attached node is a flavour square or a $U(1)$ gauge circle.
Every $b\ge4$ is therefore excluded. The remaining trifundamental
ranks are precisely $222$, $223$ and $233$.

\appparagraph{The three surviving attachments.}
\label{sm:full:terminal}
For $222$, any two nodes left without extra matter give the same
monopole of dimension zero. Two distinct nodes therefore need
fundamentals or terminal $U(1)$ gauge nodes. These raise $D$ from
$-2$ to zero and use up the available dimension budget.

For $233$, one node of rank three needs a fundamental or a terminal
$U(1)$ gauge node. Its cost is two, again raising $D$ from $-2$ to zero.

For $223$, the node of rank three initially sees four flavours and
needs six to be good. Attach a $U(2)$ node to supply the missing two.
That new node sees only three flavours, so add a final $U(1)$ to
make it balanced. The end $U(1)$ is also balanced. This gives the
$U(3)$--$U(2)$--$U(1)$ arm and $D=(12+6+2)-(22-2)=0$.
The dimension budget permits no further matter.

\begin{figure}[H]
\centering
\begingroup
\tikzset{
 tsnode/.style={circle,draw=black,fill=white,line width=.65pt,
   minimum size=6mm,inner sep=.4pt,font=\small},
 tsflavour/.style={rectangle,draw=black,fill=white,line width=.65pt,
   minimum size=6mm,inner sep=.4pt,font=\small},
 tsbond/.style={draw=black,line width=.7pt},
 tstext/.style={font=\small,text=black,align=center}}
\newcommand{\tscore}[4]{\coordinate(h)at(#1,0);
 \node[tsnode](a)at(#1,.75){$#2$};
 \node[tsnode](b)at({#1-.9},-.55){$#3$};
 \node[tsnode](c)at({#1+.9},-.55){$#4$};
 \foreach \n in {a,b,c}\draw[tsbond](h)--(\n);
 \fill[black](h)circle(1.2pt);}
\newcommand{\tsbounds}{\path[use as bounding box](-1.3,-2.15)rectangle(2.9,2.35);}
\begin{tabular}{@{}c@{\hspace{.15cm}}c@{\hspace{.15cm}}c@{}}
\begin{tikzpicture}[x=1cm,y=1cm]
 \tsbounds
 \node[tstext]at(.8,2.1){Tri222};
 \tscore{.35}{2}{2}{2}
 \node[tsflavour](f)at(.35,1.5){$1$};
 \node[tsflavour](g)at(2.15,-.55){$1$};
 \draw[tsbond](a)--(f);
 \draw[tsbond](c)--(g);
 \node[tstext]at(.8,-1.65)
  {$n_h=\dim G_f=12$\\[3pt]$\boxed{D=0}$};
\end{tikzpicture}
&
\begin{tikzpicture}[x=1cm,y=1cm]
 \tsbounds
 \node[tstext]at(.8,2.1){Tri223-tail};
 \tscore{-.1}{2}{2}{3}
 \node[tsnode](d)at(1.7,-.55){$2$};
 \node[tsnode](e)at(2.6,-.55){$1$};
 \draw[tsbond](c)--(d)--(e);
 \node[tstext]at(.8,-1.65)
  {$n_h=\dim G_f=20$\\[3pt]$\boxed{D=0}$};
\end{tikzpicture}
&
\begin{tikzpicture}[x=1cm,y=1cm]
 \tsbounds
 \node[tstext]at(.8,2.1){Tri233};
 \tscore{.35}{2}{3}{3}
 \node[tsflavour](f)at(2.15,-.55){$1$};
 \draw[tsbond](c)--(f);
 \node[tstext]at(.8,-1.65)
  {$n_h=\dim G_f=21$\\[3pt]$\boxed{D=0}$};
\end{tikzpicture}
\end{tabular}
\endgroup
\caption{The three surviving unitary trifundamental candidates.
Circles denote gauge groups $U(n)$ and squares denote fundamental
flavours. Every gauge node is good and all three counts are $D=0$.
The continuous kernels have dimensions zero, two and one, respectively.
Each is subtracted from the corresponding product group dimension.}
\label{fig:trifundamental-survivors}
\end{figure}
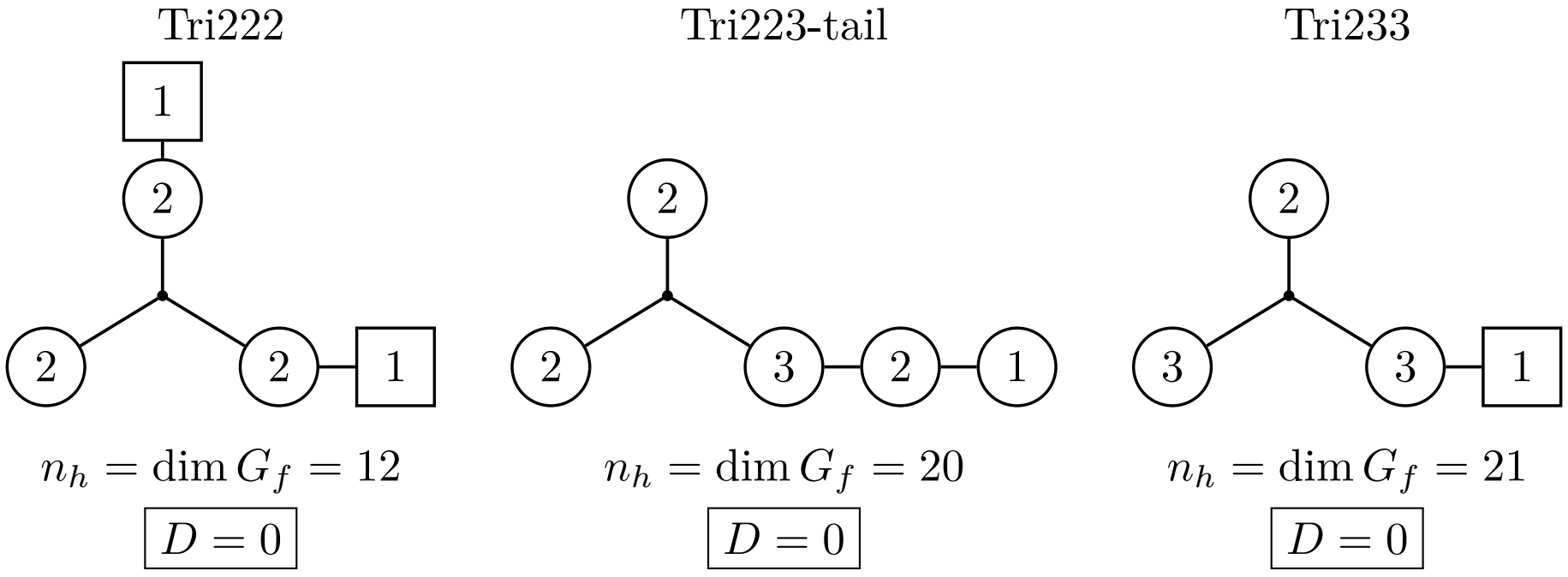

\Needspace{8\baselineskip}
\subsection{Section 5: half trifundamentals and higher fundamentals}
\label{app:classification:half}
\label{sm:ccc}

\appparagraph{Higgs dimension and good nodes first.}
\label{sm:ccc:dimension}
Write $C_r=\USp(2r)$. A half hyper contributes half its complex
representation dimension, while $\dim C_r=r(2r+1)$ and
$\dim\SO(n)=n(n-1)/2$. Start with one half junction and ordinary
$U$, $\SO$ or $C$ attachments, requiring every individual node to
be good. A $C_r$ node needs at least $2r+1$ effective full flavours;
an $\SO(n)$ node needs $n-1$, and a $U(n)$ node needs $2n$.
A half hyper contributes half the product of the other defining
dimensions to this flavour count.

For the $\SO$ and $C$ factors at the junction, write $d_i$ for the
defining dimensions, $P=\prod_i d_i$, and $g_i=\dim G_i$ for the
gauge group dimensions, not their ranks. For example, $C_2=\USp(4)$
has $d_i=4$ and $g_i=10$. The bare junction contributes $P/2$
hypermultiplet dimensions and $\sum_i g_i$ gauge dimensions.
If some nodes are not yet good, the necessary extra matter raises
this count. Including ordinary attachments with all nodes good gives
\begin{equation}
 \begin{aligned}
 D&\ge \underbrace{\frac P2-\sum_i g_i}_{\text{bare count}}
       +\underbrace{\sum_i\max\!\left(0,g_i-\frac P4\right)}_{
          \text{correction required by goodness}}\\
  &=\frac P2-\sum_i\min\!\left(g_i,\frac P4\right).
 \end{aligned}
 \label{app:classification:half-good-count}
\end{equation}
The factor $P/4$ comes from the flavour count: the half junction
supplies $P/(2d_i)$ full flavours at node $i$, while goodness requires
at least $2g_i/d_i$. Multiplying by $d_i/2$ compares $P/4$ with $g_i$,
so only nodes with $g_i>P/4$ need a positive correction.
To include the attached gauge nodes, sum their goodness inequalities
with the same weights. Each ordinary bifundamental then contributes
half its Higgs count at each end, and the remaining flavour terms
are nonnegative. The bound therefore already includes the subtraction
of any added gauge dimensions.

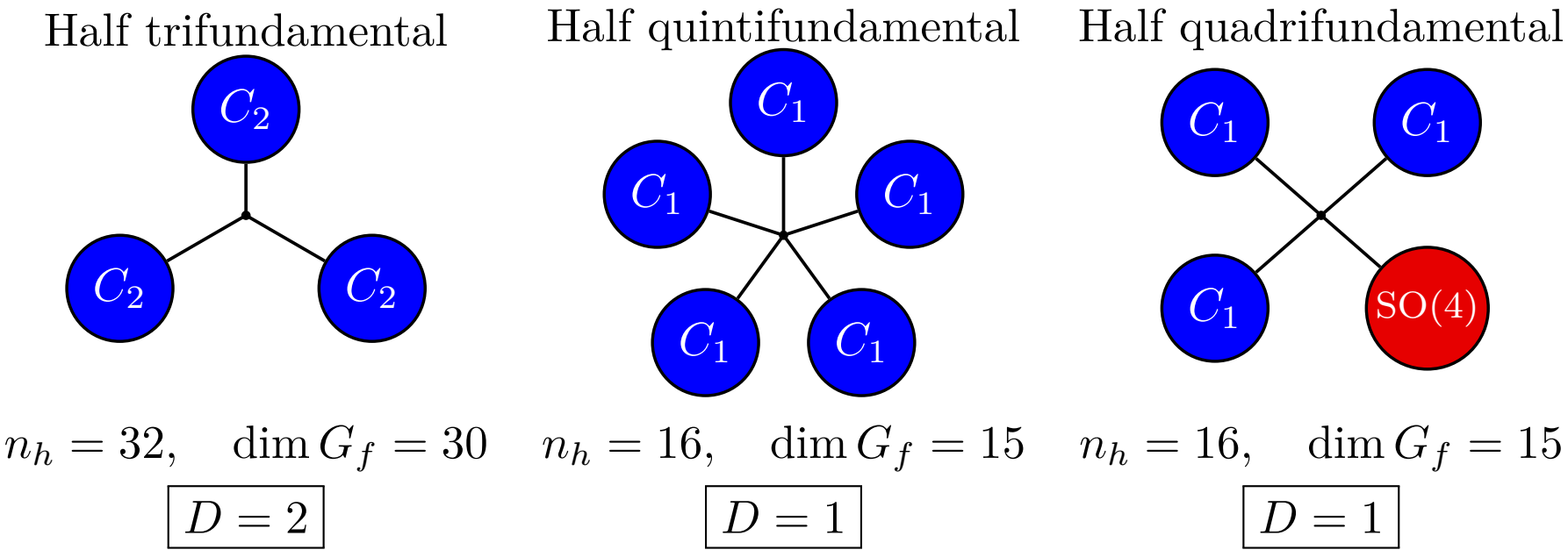
\begin{figure}[H]
\centering
\begingroup
\tikzset{hpc/.style={circle,draw=black,fill=smcSpblue,text=white,
 minimum size=8mm,inner sep=1pt,font=\small,line width=.65pt},
 hpo/.style={hpc,fill=smcSOred},hpb/.style={draw=black,line width=.7pt}}
\begin{tabular}{@{}c@{\hspace{.35cm}}c@{\hspace{.35cm}}c@{}}
\begin{tikzpicture}[x=1cm,y=1cm]
 \path[use as bounding box](-1.85,-2.25)rectangle(1.85,1.8);
 \node[font=\small]at(0,1.55){Half trifundamental};
 \coordinate(j)at(0,.15);
 \node[hpc](a)at(0,.95){$C_2$};
 \node[hpc](b)at(-.95,-.4){$C_2$};
 \node[hpc](c)at(.95,-.4){$C_2$};
 \foreach \n in {a,b,c}\draw[hpb](j)--(\n);
 \fill(j)circle(1pt);
 \node[font=\small,align=center]at(0,-1.9)
 {$n_h=32,\quad\dim G_f=30$\\[3pt]$\boxed{D=2}$};
\end{tikzpicture}&
\begin{tikzpicture}[x=1cm,y=1cm]
 \path[use as bounding box](-1.85,-2.25)rectangle(1.85,1.8);
 \node[font=\small]at(0,1.55){Half quintifundamental};
 \coordinate(j)at(0,0);
 \foreach \i/\ang in {1/90,2/162,3/234,4/306,5/18}{
  \node[hpc](a\i)at(\ang:1cm){$C_1$};
  \draw[hpb](j)--(a\i);}
 \fill(j)circle(1pt);
 \node[font=\small,align=center]at(0,-1.9)
 {$n_h=16,\quad\dim G_f=15$\\[3pt]$\boxed{D=1}$};
\end{tikzpicture}&
\begin{tikzpicture}[x=1cm,y=1cm]
 \path[use as bounding box](-1.85,-2.25)rectangle(1.85,1.8);
 \node[font=\small]at(0,1.55){Half quadrifundamental};
 \coordinate(j)at(0,.15);
 \node[hpc](a)at(-.8,.85){$C_1$};
 \node[hpc](b)at(.8,.85){$C_1$};
 \node[hpc](c)at(-.8,-.55){$C_1$};
 \node[hpo,font=\scriptsize](d)at(.8,-.55){$\SO(4)$};
 \foreach \n in {a,b,c,d}\draw[hpb](j)--(\n);
 \fill(j)circle(1pt);
 \node[font=\small,align=center]at(0,-1.9)
 {$n_h=16,\quad\dim G_f=15$\\[3pt]$\boxed{D=1}$};
\end{tikzpicture}
\end{tabular}
\endgroup
\caption{Three half hypermultiplet quivers excluded by a positive Higgs
 dimension count. Every circle is a gauge node; blue denotes $C_r=\USp(2r)$
 and red denotes $\SO(n)$. Each central dot represents one half
 hypermultiplet in the product of the defining representations.}
\label{fig:half-positive-counts}
\end{figure}

For a symplectic trifundamental with all three ranks at least two,
this bound is smallest at $C_2^3$ and gives $D\ge2$.
For a half higher fundamental charged under four or more gauge groups,
increasing a defining dimension cannot lower the bound.
Figure~\ref{fig:half-positive-counts} shows the
smallest excluded examples.

For example, $C_2\times C_1^2\times\SO(2)$ has $P=4\cdot2\cdot2\cdot2=32$
and gauge dimensions $(10,3,3,1)$, so its bare count is
$D=16-17=-1$. But its $C_2$ sees only four flavours and needs five.
Here $P/4=8$, so the required correction is $10-8=2$;
\eqref{app:classification:half-good-count} gives $D\ge-1+2=1$
once all nodes are good. Attaching a single $\SO(2)$ leaf to $C_2$
actually gives $D=-1+(4-1)=2$, excluding this example.
The only higher fundamental cases left by this first test are
$C_1^3\times\SO(2)$, a full hypermultiplet presentation, and
$C_1^3\times\SO(3)$, the OOC134 presentation below.

For $C_1^3\times\SO(2)$, the $\SO(2)$ vector splits into weights
$+1$ and $-1$. The half hyper can therefore be written as a full
trifundamental with unit $\SO(2)$ charge. For the bare junction,
put unit magnetic charge on two $C_1$ nodes and zero charge on the
other nodes. Eight tensor weights have absolute value two and the
other eight vanish, so the monopole has
$\Delta=\tfrac14(8\cdot2)-2-2=0$. The bare monopole sum diverges.

\appparagraph{Junctions with symplectic and orthogonal factors.}
With nonabelian orthogonal factors, the mixed half hyper has type
$(C_a,\SO(p),\SO(q))$, with $3\le p\le q$.
Equation~\eqref{app:classification:half-good-count} leaves only
$(C_1,\SO(3),\SO(3))$ and $(C_1,\SO(3),\SO(4))$, both with bare
$D=0$. In the first case, $C_1$ sees nine defining half hypers, which
gives a gauge anomaly at zero Chern--Simons
level~\cite{Noncotangent,DedushenkoResnick}. Adding matter to cancel
the anomaly gives $D>0$ when the added nodes are good.

\label{sm:full:orthogonal-half}
The second is precisely the survivor OOC134, drawn in
\eqref{eq:quiver:OOC134}, with
\[
 D=\tfrac12(2\cdot3\cdot4)-(3+3+6)=0.
\]
Every nonempty ordinary attachment raises this count, so this survivor
is isolated. Its half $C_1^3\times\SO(3)$ presentation has the same
count: two bare $C_1$ factors combine into the $\operatorname{Spin}(4)$
vector. The global forms and the faithful magnetic lattice are specified in
Section~\ref{sm:cat:OOC134}.

A $(C_a,C_b,\SO(p))$ junction with $p\ge3$ is real and therefore
requires a full hyper, as in Table~\ref{tab:half-tensor-reality}.
For a full hyper of dimension $h=4abp$, the same counting argument gives
$D\ge h-\sum_i\min(g_i,h/2)\ge3$, with the minimum at
$(C_1,C_1,\SO(3))$. Thus these $C$--$C$--$\SO$ cases are excluded.
For a half junction of type $(C_a,C_b,\SO(2))$, the charges $+1$
and $-1$ give a description by a charged full bifundamental. The surviving
completions have ordinary quiver presentations and add no new mixed
survivor.

\appparagraph{A surviving count still needs a monopole test.}
First consider unequal ranks: for a half $(C_1,C_b,C_c)$ with
$2\le b<c$, \eqref{app:classification:half-good-count} gives
\[
 D\ge -3+b\bigl[2(c-b)-1\bigr].
\]
Only $(b,c)=(2,3)$ and $(3,4)$ remain. In both cases the larger node
needs three additional full flavours. Counting the neighbouring good
nodes while keeping $D\le0$ permits only a half link to $\SO(6)$ or,
for $(2,3)$, a full link to $U(3)$. The $\SO(6)$ must be balanced:
for $(2,3)$ its remaining matter comes from one $C_2$ or two $C_1$
neighbours, at least one of which must be balanced; for $(3,4)$ it
comes from a single bare $C_1$.

These completions fail a simultaneous monopole test. Charge $C_b$ and
$C_c$ by $(1,\ldots,1)$, $\SO(6)$ by $(1,1,0)$, and one balanced
symplectic neighbour by $(1,0,\ldots,0)$. All other charges are zero.
This gives $\Delta=0$ for $(2,3)$ and $\Delta=-1$ for $(3,4)$.
For the $U(3)$ option, charge it by $(1,0,-1)$ instead, again giving
$\Delta=-1$. Thus the two larger ranks must agree when both exceed one.

For a single $(C_1,C_1,C_3)$ junction with ordinary attachments,
the bound is $D\ge0$. Equality forces both $C_1$ nodes to have no
other matter. Their $\mathbf2\otimes\mathbf2$ is then the
$\operatorname{Spin}(4)$ vector, turning the junction into an
$\SO(4)$ leaf at $C_3$, with its covering group retained as appropriate.
This is not an exclusion: the ordinary classification in
Appendix~\ref{app:classification:mixed} identifies the retained
interacting completion as $P_3=F$, already drawn in
\eqref{eq:quiver:F}. Its other two arms are an $\SO(4)$ leaf and
$\SO(6)$--$C_2$--$\SO(4)$--$C_1$--$\SO(2)$.
After quotienting by the full matter kernel, the two presentations
have the same gauge group and matter. Keeping the covering group gives
the corresponding finite quotient of the Coulomb branch. The other ordinary
completions are bad or free up to finite quotients. Thus this junction
gives an alternative presentation of an existing survivor.

The single $(C_1,C_1,C_2)$ completions are either
excluded by monopoles or reduce to ordinary quivers or free Coulomb
branches up to finite quotients. These junctions cannot be discarded
inside larger networks: $(1,1,2)$ occurs in $Q_{12},T_{12},T_{16}$,
and $(1,1,3)$ occurs in $T_{16}$; see
\eqref{eq:quiver:Q12}, \eqref{eq:quiver:T12} and \eqref{eq:quiver:T16}.

\begin{figure}[H]
\centering
\begingroup
\tikzset{
 hjnode/.style={circle,line width=.65pt,minimum size=8.4mm,
   inner sep=.45pt,font=\fontsize{9}{10}\selectfont},
 hjc/.style={hjnode,draw=smcSpblue,fill=smcSpblue,text=white},
 hjo/.style={hjnode,draw=smcSOred,fill=smcSOred,text=white},
 hjbond/.style={draw=black,line width=.7pt},
 hjtext/.style={font=\small,text=black,align=center},
 hjcharge/.style={font=\fontsize{9}{10}\selectfont,text=black}}
\begin{tabular}{@{}c@{\hspace{.2cm}}c@{}}
\begin{tikzpicture}[x=1cm,y=1cm]
 \path[use as bounding box](-2.2,-2.35)rectangle(2.2,1.95);
 \node[hjtext]at(0,1.7){(a) Two short arms};
 \coordinate(h)at(0,.1);
 \node[hjc](a)at(0,.95){$C_1$};
 \node[hjc](b)at(-.75,-.4){$C_2$};
 \node[hjc](c)at(.75,-.4){$C_2$};
 \node[hjo](x)at(-1.75,-.4){$\SO(2)$};
 \node[hjo](y)at(1.75,-.4){$\SO(2)$};
 \foreach \n in {a,b,c}\draw[hjbond](h)--(\n);
 \draw[hjbond](b)--(x);
 \draw[hjbond](c)--(y);
 \fill[black](h)circle(1.2pt);
 \node[hjcharge,below=3pt]at(b.south){$(1,0)$};
 \node[hjcharge,below=3pt]at(c.south){$(1,0)$};
 \node[hjtext]at(0,-1.95)
  {$n_h=24,\quad\dim G_f=25$\\[3pt]
   $D=-1,\qquad\boxed{\Delta=0}$};
\end{tikzpicture}
&
\begin{tikzpicture}[x=1cm,y=1cm]
 \path[use as bounding box](0,-2.35)rectangle(8.6,1.95);
 \node[hjtext]at(4.3,1.7){(b) Complete one arm: $K$};
 \coordinate(h)at(3,.1);
 \node[hjc](a)at(3,.95){$C_1$};
 \node[hjc](b)at(1.8,-.4){$C_2$};
 \node[hjc](c)at(4.2,-.4){$C_2$};
 \node[hjo](x)at(.6,-.4){$\SO(2)$};
 \node[hjo](d)at(5.4,-.4){$\SO(4)$};
 \node[hjc](e)at(6.6,-.4){$C_1$};
 \node[hjo](y)at(7.8,-.4){$\SO(2)$};
 \foreach \n in {a,b,c}\draw[hjbond](h)--(\n);
 \draw[hjbond](b)--(x);
 \draw[hjbond](c)--(d)--(e)--(y);
 \fill[black](h)circle(1.2pt);
 \node[hjtext]at(4.3,-1.95)
  {$n_h=\dim G_f=34$\\[3pt]$\boxed{D=0}$};
\end{tikzpicture}
\end{tabular}
\endgroup
\caption{Completing a half trifundamental. Every circle is a gauge node;
each junction and ordinary link denotes one half hypermultiplet.
In (a), the displayed charges at the two $C_2$ nodes, with zero charge
at $C_1$ and both $\SO(2)$ nodes, give $\Delta=0$.
Replacing one short arm by $\SO(4)$--$C_1$--$\SO(2)$ gives the
surviving quiver $K$ in (b).}
\label{fig:half-K-completion}
\end{figure}
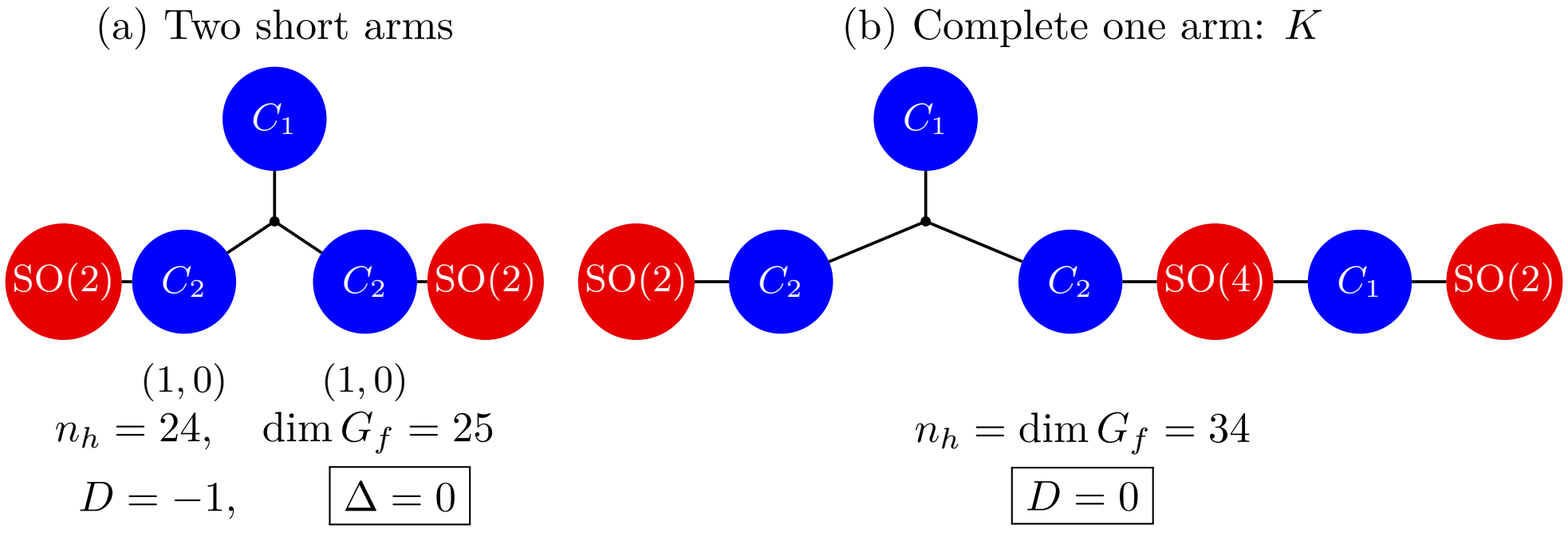

For equal ranks $r\ge2$, consider a half $(C_1,C_r,C_r)$ junction
with one $\SO(2)$ gauge
leaf on each $C_r$. Each ordinary link is a half bifundamental, and
\[
 D=(4r^2+4r)-(4r^2+2r+5)=2r-5.
\]
Thus $r\ge3$ is excluded. At $r=2$, all nodes are good and $D=-1$.
However, charge both $C_2$ nodes by $(1,0)$ and all other nodes by zero:
\[
 \Delta=\underbrace{6}_{\text{half trifundamental}}
       +\underbrace{1+1}_{\text{two arms}}
       -\underbrace{4+4}_{\text{gauge vectors}}=0.
\]
This excludes Figure~\ref{fig:half-K-completion}(a).

Extending one arm to $\SO(4)$--$C_1$--$\SO(2)$ raises its contribution
from $4-1=3$ to $(8+4+2)-(6+3+1)=4$.
The total therefore becomes $D=0$, giving $K$ in panel (b).
This is why the first test uses dimension and individual goodness,
while the remaining cases also need simultaneous monopole tests.

\appparagraph{Several junctions and the retained candidates.}
\label{sm:ccc:shapes}
\label{sm:ccc:simultaneous}
The half junction pieces for mixed quivers have finite matter kernels,
as does the assembled quiver. If two pieces are glued along one gauge
factor $H$ and retain all their matter, the combined dimension count is
\begin{equation}\label{eq:glued-dimension-budget}
 D_{12}=D_1+D_2+\dim H.
\end{equation}
We add back $\dim H$ because $D_1$ and $D_2$ each count the shared node.
We check each shared node using all the matter attached to it and test monopoles on the whole resulting quiver.

\label{sm:ccc:isolation-section}
\phantomsection\label{sm:ccc:terminals}
\label{sm:ccc:closure}
The retained interacting candidates all have $D=0$:
\begin{center}\small
\begin{tabular}{@{}lcc@{}}\toprule
Candidate & Quiver & $n_h=\dim G_f$\\\midrule
OOC134 & \eqref{eq:quiver:OOC134} & 12\\
$K$ & \eqref{eq:quiver:K} & 34\\
$Q_{12}$ & \eqref{eq:quiver:Q12} & 34\\
$T_{12}$ & \eqref{eq:quiver:T12} & 38\\
$T_{16}$ & \eqref{eq:quiver:T16} & 66\\\bottomrule
\end{tabular}
\end{center}

\subsection{Section 6: exceptional gauge factors}
\label{app:classification:exceptional}
\label{sm:ord:exceptional}
\label{app:computations:exceptional}

\appparagraph{The required matter creates a Higgs vacuum.}
\label{app:exact:supported}
The scope is pairwise matter, arbitrary nontrivial irreducible
exceptional representations and defining classical representations
(Section~\ref{sm:main:exceptional}). Local monopole tests give
\begin{center}\small
\begin{tabular}{@{}lcc@{}}\toprule
Exceptional representation & Local monopole dimension & Required matter\\
\midrule
$G_2$, $\mathbf7$ & $2F-6$ & $F\ge4$\\
$F_4$, $\mathbf{26}$ & $6F-16$ & $F\ge3$\\
$E_6$, $\mathbf{27}$ & $6F-22$ & $F\ge4$\\
$E_7$, $\mathbf{56}$ & $6H-34$ & $H\ge6$\\
$E_8$, $\mathbf{248}$ & $58(F-1)$ & $F\ge2$\\
\bottomrule\end{tabular}
\end{center}
Here $F$ counts full flavour equivalents and $H$ counts equivalents of half hypers in the $\mathbf{56}$, including neighbour multiplicities.
For the $E_8$ row we use the $SU(2)$ coroot in the $E_7\times SU(2)$
branching, which gives $56$ pairs of weights $\pm1$ and one pair of
weights $\pm2$ in the adjoint~\cite{LieART}.
For $F_4,E_6,E_7$, this minimum matter already supports a nonzero
vacuum satisfying the real and complex moment equations at both the
exceptional node and every neighbouring classical endpoint.
Set all additional hypermultiplet fields to zero. Their moment
contributions then vanish, so attaching further ordinary quiver
matter preserves the vacuum. Other exceptional representations obey
the same obstruction. 

The smallest nontrivial $E_8$ representation is the adjoint
$\mathbf{248}$. A single allowed matter coupling at an $E_8$ node
already supports a Higgs vacuum, for the adjoint or any larger
representation. A pure $E_8$ gauge node has negative monopole dimensions from the
vector multiplet.

\appparagraph{Fundamental $G_2$ needs the whole graph.}
For the fundamental $G_2$, the local condition $F\ge4$ alone does not
give the preceding obstruction from a Higgs vacuum. We must use the rest of
the quiver. The dimension count can satisfy $D\le0$ only if every
$G_2$ has exactly $F=4$, every classical node is balanced, and there
are no additional fundamental flavours.

Next test monopoles carrying charge at several nodes simultaneously.
These rule out repeated bonds and force each $G_2$ to have just one
neighbour, joined by a half hypermultiplet. A half link to $C_r$
supplies $r$ full flavour equivalents to $G_2$, so $F=4$ fixes this
neighbour to $C_4$. Following the quiver from this endpoint, a branch,
a unitary node or another $G_2$ gives a monopole with $\Delta=0$.
The remaining possibility is therefore an unbranched orthosymplectic
chain.

Balance now fixes the chain one node at a time. The $C_4$ needs nine
full flavour equivalents. The $G_2$ supplies $7/2$, leaving $11/2$,
so the next node must be $\SO(11)$. This node needs ten flavours;
$C_4$ supplies four, forcing $C_6$ next. Continuing gives
\[
 G_2-C_4-\SO(11)-C_6-\SO(15)-C_8-\cdots .
\]
The ranks keep increasing. Stopping at any classical node leaves it
underbalanced, while closing a loop would require a branch, already
excluded. Thus no finite quiver can satisfy both conditions.
Allowed integer multiples of the same magnetic charges also exclude
finite global forms.

\section{Coulomb geometries and Hilbert series checks}
\label{sm:geometry}\label{app:presentation-data}

\subsection{Orbit factors and covers}
\label{sm:geom:blocks}

Let $a_2,b_3,f_4$ denote the minimal nilpotent orbit closures of
$\mathfrak{sl}_3,\mathfrak{so}_7,\mathfrak f_4$, respectively. The family
notation used in the main text is
\begin{align}
 X_N&=\overline{\mathcal O}_{(2^{\lfloor N/2\rfloor},1^{N\bmod2})}
       \subset\mathfrak{sl}_N,\label{eq:geometry:XN}\\
 Z_r&=\overline{\mathcal O}_{(2^{2\lfloor r/2\rfloor},
                 1^{2r+1-4\lfloor r/2\rfloor})}
       \subset\mathfrak{so}_{2r+1},\label{sm:geom:XZ}\\
 Y_{2k}&=\text{normal affine closure of the double cover of }
                    \mathcal O_{(2^k)}\subset\mathfrak{sl}_{2k},
       \label{eq:geometry:Y2k}\\
 W_{2k}&=\text{normal affine closure of the double cover of }
                    \mathcal O_{(2^{2k},1)}\subset\mathfrak{so}_{4k+1}.
       \label{sm:geom:YW}
\end{align}
Here normal closure means normalization in the function field of the
cover. The map has two sheets over the dense orbit. Quotienting by the
deck involution returns $X_{2k}$ or $Z_{2k}$, respectively. In particular,
\begin{gather}
 \dim_{\Hh}X_N=\lfloor N^2/4\rfloor,\quad
 \dim_{\Hh}Z_r=2\lfloor r^2/4\rfloor,\quad
 \dim_{\Hh}Y_{2k}=k^2,\quad \dim_{\Hh}W_{2k}=2k^2,
 \label{sm:geom:dimensions}\\
 X_3=a_2,\quad Y_2=\Hh,\quad Y_4=Z_3=b_3,\quad
 Z_2=\Hh^2/\Z_2,\quad W_2=\Hh^2,\quad W_4=f_4.
 \label{sm:geom:smallblocks}
\end{gather}
The identifications $Y_4=b_3$ and $W_4=f_4$ are examples of the shared
orbits described by Brylinski--Kostant~\cite{BrylinskiKostant}. For the
Hilbert series of classical and exceptional orbit closures,
see~\cite{HananyKalveksClassical,HananyKalveksExceptional}.
Graham, Larson and San Miguel Malaney give a graded character formula
for type $A$ orbit covers that applies to
$Y_{2k}$~\cite[Thm.~7.1]{GrahamLarsonMalaney}.

For $W_{2k}$, the correspondence between nilpotent and unipotent orbits
in characteristic zero gives the weight decomposition from the $X_m$
row with $m=k$ in Costantini~\cite[Table~10]{CostantiniSpherical}. Each
highest weight $\sum_{j=1}^k m_j\omega_{2j}$ with $m_j\ge0$ occurs once,
where the $\omega_i$ are the fundamental weights of type $B_{2k}$.
The exterior powers of the nilpotent skew form give weight
$\omega_{2j}$ in degree $2j$ for $j<k$ and weight $2\omega_{2k}$ in
degree $2k$ in our $t$ grading. The spin weight $\omega_{2k}$ occurs
in degree $k$ because the square of its highest weight function has
weight $2\omega_{2k}$. Taking dimensions gives
\[
 H_{W_{2k}}(t)=\sum_{m_1,\ldots,m_k\ge0}
 \dim V_{\sum_{j=1}^k m_j\omega_{2j}}\,
 t^{2\sum_{j=1}^{k-1} j m_j+k m_k},
\]
where $V_\lambda$ is the irreducible representation of highest weight $\lambda$.

\Needspace{28\baselineskip}
\subsection{Hilbert series checks}
\label{sm:geom:audit}
\begin{center}\small
\begin{tabularx}{\linewidth}{@{}>{\raggedright\arraybackslash}p{2.8cm}
 >{\raggedright\arraybackslash}p{4.8cm}>{\raggedright\arraybackslash}X@{}}
\toprule
Quiver & Proposed variety & Evidence\\
\midrule
$Q_3$ & $a_2\times a_2$ & Hilbert series identity to all orders\\
$Q_4$ & $b_3\times b_3$ & Hilbert series identity to all orders\\
$R_2$ & $\Hh^2\times b_3$ & Hilbert series identity to all orders\\
$S_2$ & $\Hh\times a_2$ & Hilbert series identity to all orders\\
$S_3$ & $a_2\times b_3$ & Hilbert series identity to all orders\\
$S_4$ & $b_3\times X_5$ & Hilbert series identity to all orders\\
Tri223-tail & $b_3\times b_3$ & Same faithful presentation as $Q_4$.
Hilbert series identity to all orders\\
$S_5$ & $X_5\times Y_6$ & Through $t^{24}$\\
$F=P_3$ & $f_4\times f_4$ & Through $t^{20}$\\
Tri222 & $\Hh^2\times b_3$ & Through $t^{20}$\\
$K$ & $\Hh^6\times b_3$ & Through $t^{20}$\\
$Q_{12}$ & $\Hh^4\times f_4$ & Through $t^{20}$\\
$T_{12}$ & $\Hh^3\times Y_6$ & Through $t^{20}$\\
$T_{16}$ & $\Hh^8\times f_4$ & Through $t^{20}$\\
Tri233 & Algebraic variety unidentified & Exact rational series\\
OOC134 & Algebraic varieties unidentified & Exact rational series\\
\bottomrule
\end{tabularx}
\end{center}
If a form has $f$ free twisted hypers, its interacting series is
$H_{\rm int}=(1-t)^{2f}H$.

\subsection{Quotient tests for the unidentified geometries}
\label{app:exact:nonorb}
We now test OOC134 and Tri233 which have unidentified moduli space to make sure they are not secrely discrete gaugings of free hypers. A finite free quotient
means $V/\Gamma$ with $\Gamma\subset Sp(V)$.

\appparagraph{OOC134 and its cover with four factors.}
For a finite quotient of free space, the identity term in Molien's
formula gives the leading pole. This is the free space case of the
residue test in~\cite[Eq.~(1.6)]{HananyZajacDiscrete}.
\begin{equation}\label{eq:auto:exact-proofs:30}
 \lim_{t\to1}(1-t)^{\dim_\C V}H_{V/\Gamma}(t)=\frac1{|\Gamma|}.
\end{equation}
For OOC134, the numerator in \eqref{eq:series:OOC134} has value
$549$ at $t=1$, and the denominator contributes
$2^2 4^4 6^2(1-t)^8$. The residue is $61/4096$, whose reciprocal
$4096/61$ is not an integer. The exact series for the covers give reciprocal residues $8192/61$ and $16384/61$.  Thus none of these three geometries is a finite quotient of free space.

\appparagraph{Faithful Tri233.}
After removing the free twisted hyper, the interacting cone has complex
dimension twelve. The exact series \eqref{eq:series:Tri233} has
$P_{24}(1)=8154$, so its leading coefficient is
\begin{equation}\label{eq:unidentified:tri233-pole}
 \lim_{t\to1}(1-t)^{12}H_{\rm int}(t)
 =\frac{8154}{2^4\,3^4\,4^4}=\frac{151}{6144}.
\end{equation}
The reciprocal $6144/151$ is not an integer. Equation~\eqref{eq:auto:exact-proofs:30}
therefore excludes a finite quotient of free space for Tri233.

\section{Hilbert series for the unquotiented product groups}
\label{app:product-series}

Table~\ref{tab:product-series} gives the Hilbert series $H_G$ for the
unquotiented product gauge group in each numbered quiver. 

\begingroup
\setlength{\tabcolsep}{5pt}
\renewcommand{\arraystretch}{1.04}
\begin{longtable}{@{}>{\raggedright\arraybackslash}p{3.25cm}
 >{\raggedright\arraybackslash}p{1.5cm}
 >{\raggedright\arraybackslash}p{\dimexpr\linewidth-4.75cm-4\tabcolsep\relax}@{}}
\caption{Hilbert series of the unquotiented product $G$, linked to the
corresponding quiver equations.}\label{tab:product-series}\\
\toprule
Quiver equation & $\ker\rho$ & $H_G(t)$ for the unquotiented product group \\
\midrule
\endfirsthead
\multicolumn{3}{@{}l}{\textbf{Table~\thetable\ continued.} Hilbert series of the product groups.}\\
\toprule
Quiver equation & $\ker\rho$ & $H_G(t)$ for the unquotiented product group \\
\midrule
\endhead
\midrule
\multicolumn{3}{r@{}}{Continued on the next page}\\
\endfoot
\bottomrule
\endlastfoot
\multicolumn{3}{@{}l}{\textbf{Unitary symmetric family}}\\
\addlinespace[2pt]
$S_2$, \eqref{eq:quiver:S2} & $\Z_2$ &
$\begin{aligned}[t]
 &H_{X_2}H_{a_2}\\[-1pt]
 &=1+11t^2+56t^4+192t^6+O(t^7)
\end{aligned}$ \\
$S_3$, \eqref{eq:quiver:S3} & $\Z_2$ &
$\begin{aligned}[t]
 &H_{a_2}H_{X_4}\\[-1pt]
 &=1+23t^2+251t^4+1776t^6+O(t^7)
\end{aligned}$ \\
$S_4$, \eqref{eq:quiver:S4} & $\Z_2$ &
$\begin{aligned}[t]
 &H_{X_4}H_{X_5}\\[-1pt]
 &=1+39t^2+739t^4+9120t^6+O(t^7)
\end{aligned}$ \\
$S_5$, \eqref{eq:quiver:S5} & $\Z_2$ &
$1+59t^2+1709t^4+32450t^6+O(t^7)$ \\
$S_n$ ($n\ge6$), \eqref{eq:quiver:Sn} & $\Z_2$ &
$1+[2n(n+1)-1]t^2+O(t^4)$ \\
\addlinespace[5pt]
\multicolumn{3}{@{}l}{\textbf{Unitary and orthosymplectic quivers}}\\
\addlinespace[2pt]
$Q_3$, \eqref{eq:quiver:Q3} & $1$ &
$\begin{aligned}[t]
 &H_{a_2}^2\\[-1pt]
 &=1+16t^2+118t^4+560t^6+O(t^7)
\end{aligned}$ \\
$Q_4$, \eqref{eq:quiver:Q4} & $\Z_2$ &
$\begin{aligned}[t]
 &H_{X_4}^2+(H_{b_3}-H_{X_4})^2\\[-1pt]
 &=1+30t^2+469t^4+4838t^6+O(t^7)
\end{aligned}$ \\
$Q_N$, \eqref{eq:quiver:QN} &
odd: $1$\newline even: $\Z_2$ &
$1+2(N^2-1)t^2+O(t^4)$, $N\ge3$ \\
$R_2$, \eqref{eq:quiver:R2} & $\Z_2$ &
$\begin{aligned}[t]
 &H_{\Hh^2/\Z_2}H_{b_3}\\[-1pt]
 &=1+31t^2+413t^4+3324t^6+O(t^7)
\end{aligned}$ \\
$R_n$ ($n\ge3$), \eqref{eq:quiver:RN} & $\Z_2$ &
$1+(4n^2+6n+3)t^2+O(t^4)$.
For $n=3$: $1+57t^2+1545t^4+O(t^6)$. \\
Isolated chain, \eqref{eq:quiver:mixedE} & $\Z_2$ &
$1+38t^2+744t^4+9669t^6+O(t^7)$ \\
$F=P_3$, \eqref{eq:quiver:F} & $\Z_2$ &
$1+72t^2+2794t^4+72088t^6+O(t^7)$ \\
$P_R$, \eqref{eq:quiver:PR} &
even: $1$\newline odd: $\Z_2$ &
$1+2(R+1)(2R+3)t^2+O(t^4)$, $R\ge2$ \\
$E_7$ shape, \eqref{eq:quiver:E7} & $1$ &
$1+63t^2+2022t^4+43295t^6+O(t^7)$ \\
$E_8$ shape, \eqref{eq:quiver:E8} & $\Z_2$ &
$1+120t^2+7387t^4+310232t^6+O(t^7)$ \\
\addlinespace[5pt]
\multicolumn{3}{@{}l}{\textbf{Full unitary trifundamentals}}\\
\addlinespace[2pt]
Tri222, \eqref{eq:quiver:Tri222} & $1$ &
$\begin{aligned}[t]
 H_G&=1+4t+31t^2+104t^3+413t^4\\[-1pt]
 &\quad+1148t^5+3324t^6+O(t^7),\\
 H_{\rm int}&=1+21t^2+168t^4+825t^6+O(t^7)
\end{aligned}$ \\
Tri233, \eqref{eq:quiver:Tri233} & $U(1)$ &
Divergent for the literal product $U(2)\times U(3)\times U(3)$.
The faithful series is \eqref{eq:series:Tri233}. \\
Tri223-tail, \eqref{eq:quiver:Tri223tail} & $U(1)^2$ &
Divergent before removing the two ineffective $U(1)$ factors.
The faithful series is \eqref{eq:series:Tri223tail}. \\
\addlinespace[5pt]
\multicolumn{3}{@{}l}{\textbf{Half trifundamentals and higher fundamentals}}\\
\addlinespace[2pt]
OOC134, \eqref{eq:quiver:OOC134} & $\Z_2$ &
$1+t^2+13t^4+39t^6+O(t^7)$ \\
Quadrifundamental, \eqref{eq:quiver:fourfactor} & $\Z_2^2$ &
$1+8t^4+18t^6+O(t^7)$ for $G_s=\USp(2)^3\times\SO(3)$ \\
$K$, \eqref{eq:quiver:K} & $\Z_2^2$ &
$1+57t^2+1639t^4+27758t^6+O(t^7)$ \\
$Q_{12}$, \eqref{eq:quiver:Q12} & $\Z_2^3$ &
$1+32t^2+899t^4+17904t^6+O(t^7)$ \\
$T_{12}$, \eqref{eq:quiver:T12} & $\Z_2^4$ &
$1+18t^2+288t^4+4098t^6+O(t^7)$ \\
$T_{16}$, \eqref{eq:quiver:T16} & $\Z_2^3$ &
$1+84t^2+3693t^4+111120t^6+O(t^7)$ \\
\end{longtable}
\endgroup

\clearpage
\section{Kernels for trifundamentals}
\label{app:trifundamental-kernels}
We use \eqref{eq:quiver:Tri223tail} as the common starting quiver.
Each square labelled $1$ denotes one added fundamental hypermultiplet.
The kernel $K$ is that of the displayed product gauge group, before taking
the faithful quotient $G_f=G/K$.

\begingroup
\newcommand{\tkdiagram}[1]{\begin{tikzpicture}[x=1cm,y=1cm,
 tkunit/.style={circle,draw=smcink,fill=white,text=smcink,
 line width=.7pt,minimum size=7.5mm,inner sep=1pt,font=\small},
 tkflavour/.style={rectangle,draw=smcink,fill=white,text=smcink,
 line width=.7pt,minimum size=5.5mm,inner sep=1pt,font=\footnotesize},
 tkedge/.style={draw=smcink,line width=.75pt}]
\node[tkunit](t1)at(0,0){$U_1$};
\node[tkunit](t2)at(1.3,0){$U_2$};
\node[tkunit](t3)at(2.6,0){$U_3$};
\node[tkunit](a)at(3.5,1.4){$U_2$};
\node[tkunit](b)at(4.4,0){$U_2$};
\coordinate(h)at(3.5,.519615242);
\draw[tkedge](t1)--(t2)--(t3);
\draw[tkedge](h)--(t3);
\draw[tkedge](h)--(a);
\draw[tkedge](h)--(b);
#1
\end{tikzpicture}}
\newcommand{\tkrow}[4]{\par\addvspace{3pt}\noindent\textbf{#1}\nopagebreak
\begin{equation}\label{#4}
\vcenter{\hbox{\tkdiagram{#2}}}\qquad K=#3.
\end{equation}}

\tkrow{No added flavour: the quiver \eqref{eq:quiver:Tri223tail}.}
{}{U(1)^2}{eq:kernel-example:unframed}

\tkrow{One flavour on one fork $U(2)$.}
{\node[tkflavour](fa)at(4.4,1.4){$1$};\draw[tkedge](a)--(fa);}
{U(1)}{eq:kernel-example:one-fork}

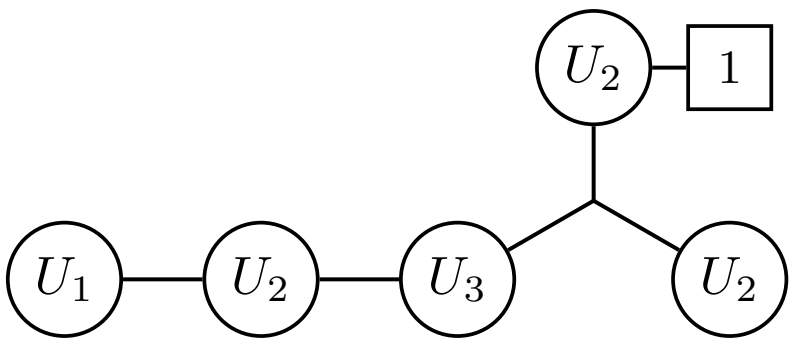
\tkrow{One flavour on each of the two fork $U(2)$ nodes.}
{\node[tkflavour](fa)at(4.4,1.4){$1$};\draw[tkedge](a)--(fa);
 \node[tkflavour](fb)at(5.3,0){$1$};\draw[tkedge](b)--(fb);}
{\{1\}}{eq:kernel-example:two-forks}

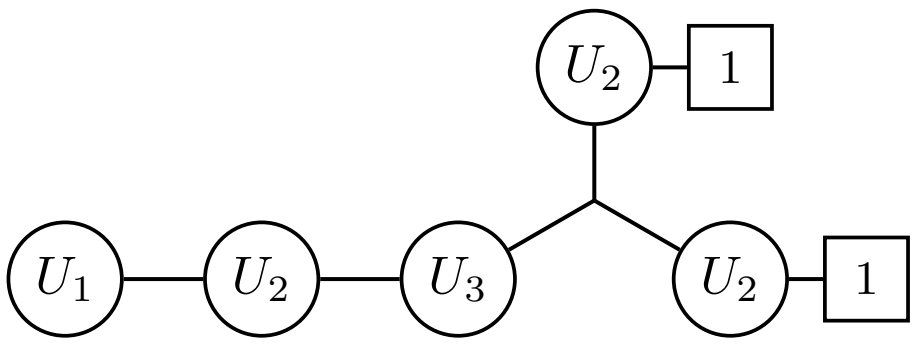
\tkrow{One flavour on the tail $U(2)$.}
{\node[tkflavour](ft2)at(1.3,1.0){$1$};\draw[tkedge](t2)--(ft2);}
{U(1)}{eq:kernel-example:one-tail}

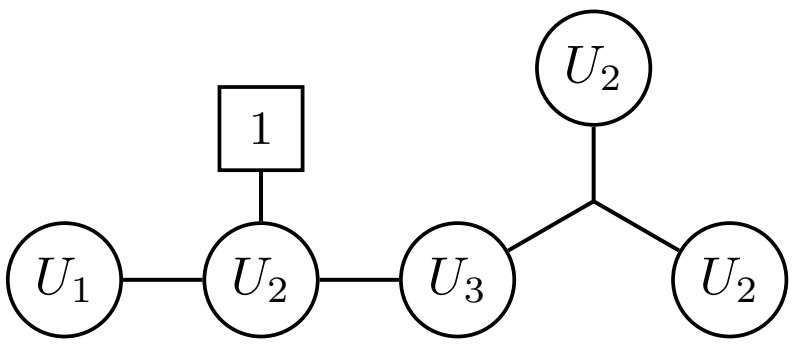
\tkrow{One flavour on each of two different tail nodes.}
{\node[tkflavour](ft1)at(0,1.0){$1$};\draw[tkedge](t1)--(ft1);
 \node[tkflavour](ft2)at(1.3,1.0){$1$};\draw[tkedge](t2)--(ft2);}
{U(1)}{eq:kernel-example:two-tail}

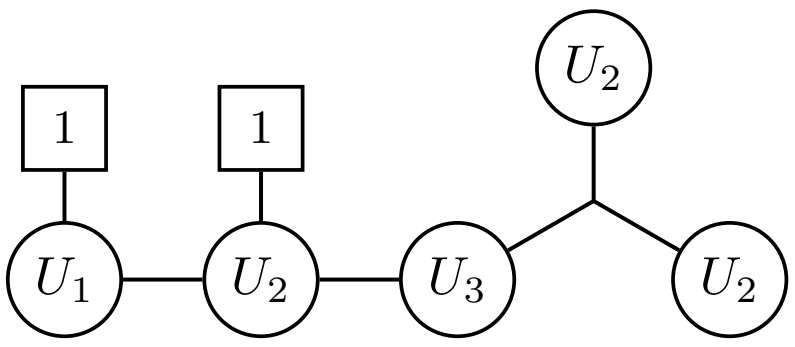
\tkrow{One flavour on $U(3)$.}
{\node[tkflavour](ft3)at(2.6,1.0){$1$};\draw[tkedge](t3)--(ft3);}
{U(1)}{eq:kernel-example:u3}

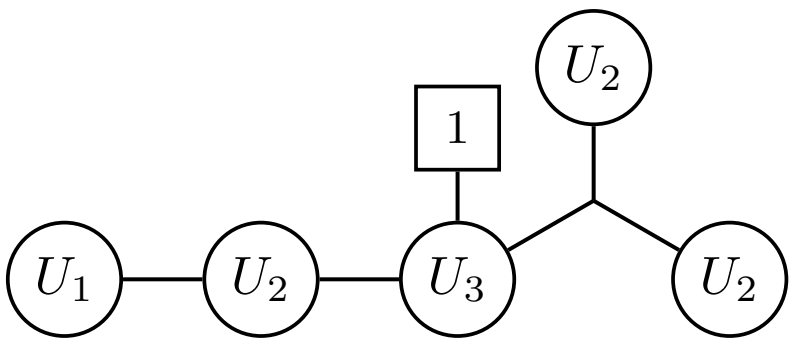
\tkrow{One flavour on the tail $U(2)$ and one on a fork $U(2)$.}
{\node[tkflavour](ft2)at(1.3,1.0){$1$};\draw[tkedge](t2)--(ft2);
 \node[tkflavour](fa)at(4.4,1.4){$1$};\draw[tkedge](a)--(fa);}
{\{1\}}{eq:kernel-example:tail-and-fork}
\endgroup
\clearpage

\phantomsection

\end{document}